\documentclass{pas}
\DeclareRobustCommand{\VAN}[3]{#2}
\let\VANthebibliography\thebibliography
\def\thebibliography{\DeclareRobustCommand{\VAN}[3]{##3}\VANthebibliography}
\usepackage{aas_macros}
\usepackage{amsmath}	
\let\lesssim\relax 
\usepackage{amssymb}	
\usepackage{array}
\usepackage{bm}
\usepackage{booktabs}
\usepackage{CJK}
\usepackage{cuted}
\usepackage{graphicx}	
\usepackage{hyperref}
\usepackage{multirow}
\usepackage{siunitx}
\usepackage{upgreek}
\usepackage[dvipsnames]{xcolor}
\usepackage{xspace}

\newcommand{\cntext}[1]{\begin{CJK}{UTF8}{gbsn}#1\end{CJK}}
\newcommand{\Planck}{\textit{Planck}\xspace}
\newcommand{\BZCAT}{\textit{Roma-BZCAT}\xspace}
\newcommand{\nebulaone}{IC~0418\xspace}
\newcommand{\nebulaoneact}{ACT-S~J0527.4$-$1241\xspace}
\newcommand{\nebulatwo}{NGC~6572\xspace}
\newcommand{\nebulatwoact}{ACT-S~J1812.1+0651\xspace}

\newcommand{\err}[1]{\ensuremath{\mathrm{d} #1}}
\newcommand{\unc}[1]{\ensuremath{u_{#1}}}
\DeclareSIUnit{\jansky}{Jy}

\newcolumntype{C}[1]{>{\centering\let\newline\\\arraybackslash\hspace{0pt}}m{#1}}

\makeatletter
    \let\jnl@style\relax
    \makeatother

\newcommand{\const}[3]{%
  \newcommand{#1}[1][]{%
    {\ensuremath{#2%
      \if\relax\detokenize{#3}\relax
        \else
        \if\relax\detokenize{##1}\relax
          \,#3%
        \fi
      \fi
    }}\xspace%
  }%
}

\const{\mapsfractionrejectedhits}{12\%}{}
\const{\mapsnumrejectedhits}{28\,194}{}
\const{\mapsnumrejectedvisualtotal}{878}{}
\const{\mapsfractionrejectedvisualtotal}{0.37\%}{}
\const{\lightcurveswithnovisualrejection}{68\%}{}
\const{\lightcurveswithvisualrejections}{32\%}{}
\const{\mapsnumrejectednoise}{79}{}
\const{\mapsnumrejectedbad}{107}{}
\const{\mapsnumrejectedweird}{19}{}
\const{\mapsnumrejecteddates}{318}{}
\const{\cmvariabilitycutoff}{30\%}{}
\const{\cmprecisionlf}{4\%}{}
\const{\cmprecisionmf}{4\%}{}
\const{\cmprecisionhf}{10\%}{}
\const{\nummaps}{233\,099}{}
\const{\commonmodeminagn}{10}{}
\const{\responsivitynumbootstrap}{2500}{}
\const{\bootstraptypicalfailure}{{\sim}2\%}{}
\const{\bootstrapmaximumfailure}{9\%}{}
\const{\numagn}{205}{}
\const{\numromabzcat}{185}{}
\const{\percentromabzcat}{90\%}{}
\const{\numbllac}{30}{}
\const{\numbllacgd}{1}{}
\const{\numfsrq}{133}{}
\const{\numunknown}{21}{}
\const{\numnonblazar}{18}{}
\const{\numplanetarynebulae}{2}{}
\const{\acttotalsynchrotronsources}{28\,000}{}
\const{\actdailylightcurve}{2000}{}
\const{\actweeklylightcurve}{5500}{}

\begin{document}

\lefttitle{A Census of ACT Radio Source Variability}
\righttitle{Ma et al.}

\jnlPage{1}{4}
\jnlDoiYr{2021}
\doival{10.1017/pasa.xxxx.xx}

\articletitt{Research Paper}

\title{The Atacama Cosmology Telescope: Multi-year Light Curves of Millimetre-Bright Variable Sources with Sub-Week Cadences}

%
\author{Xiaoyi~Ma~(\cntext{马潇依})$^{1,2}$, Adam~D.~Hincks$^{3,4}$, Erika~Hornecker$^{3}$, Allen~Foster$^{5}$, Cristian~Vargas$^{6,7}$, Rolando~D\"{u}nner$^{8}$, Mark~Devlin$^{9}$, Jo~Dunkley$^{5,10,11}$, Yilun~Guan$^{11}$, Carlos~Herv\'{i}as-Caimapo$^{8}$, Kevin~Huffenberger$^{6,7}$, Sigurd~Naess$^{12}$, Bruce~Partridge$^{13}$, Suzanne~T.~Staggs$^{5}$ and Edward~J.~Wollack$^{14}$}
\affil{
  $^{1}$Kavli Institute for Astronomy \& Astrophysics, Peking University, Beijing 100871, People's Republic of China\\
  $^{2}$Department of Astronomy, School of Physics, Peking University, Beijing 100871, People's Republic of China\\
  $^{3}$David A. Dunlap Department of Astronomy \& Astrophysics, University of Toronto, 50 St. George St., Toronto ON M5S 3H4, Canada\\
  $^{4}$Specola Vaticana (Vatican Observatory), V-00120 Vatican City State\\
  $^{5}$Joseph Henry Laboratories of Physics, Jadwin Hall, Princeton University, Princeton, NJ 08544, USA\\
  $^{6}$Department of Physics \& Astronomy, Texas A\&M University, College Station, TX 77843, USA\\
  $^{7}$Mitchell Institute for Fundamental Physics \& Astronomy, Texas A\&M University, College Station, TX 77843, USA\\
  $^{8}$Instituto de Astrof\'isica \& Centro de Astro-Ingenier\'ia, Facultad de F\'isica, Pontificia Universidad Cat\'olica de Chile, Av. Vicu\~na Mackenna 4860, 7820436 Macul, Santiago, Chile\\
  $^{9}$Department of Physics \& Astronomy, University of Pennsylvania, 209 South 33rd Street, Philadelphia, PA, 19104, USA\\
  $^{10}$Department of Astrophysical Sciences, Peyton Hall, Princeton University, Princeton, NJ 08544, USA\\
  $^{11}$Center for Computational Astrophysics, Flatiron Institute, Simons Foundation, 162 Fifth Avenue, New York, NY 10010, USA\\
  $^{12}$Institute of Theoretical Astrophysics, University of Oslo, Norway\\
  $^{13}$Department of Physics \& Astronomy, Haverford College, Haverford, PA 19041, USA\\
  $^{14}$NASA Goddard Space Flight Center, 8800 Greenbelt Road, Greenbelt, MD 20771, USA
}

\corresp{Allen Foster, Email: amfoster@princeton.edu}

\citeauth{TBD {\it Publications of the Astronomical Society of Australia} {\bf 00}, 1--$N$. https://doi.org/10.1017/pasa.xxxx.xx}

\history{(Received xx xx xxxx; revised xx xx xxxx; accepted xx xx xxxx)}

\begin{abstract}
We present multi-year millimetre light curves for 205 bright, compact sources observed by the Atacama Cosmology Telescope (ACT) between 2013 and 2022 at 95, 147 and 225\,GHz, with a minimum sampling cadence of one day. \percentromabzcat of the sources are cross-matched to the \BZCAT Multifrequency Catalogue of Blazars, and apart from two planetary nebulae, the remaining sources are all consistent with being active galactic nuclei (AGN). 
Almost all the sources exhibit substantial variability, including isolated flares, repeated outbursts, and gradual long-term changes. 
We characterise this behaviour using the fractional rms variability, $V_{\rm rms}$, the maximum flux variation, $V_{\max}$, and structure functions. 
The distributions of variability amplitude are broadly similar at 95 and 147\,GHz, while the noisier 225\,GHz measurements are interpreted with caution. 
We find a strong correlation between $V_{\max}$ and $V_{\rm rms}$, and a weaker relation between variability amplitude and structure-function slope. 
The non-blazar radio sources generally have shallower slope to their structure functions than blazars, and the two planetary nebulae show expected low variability. 
The diversity of light-curve morphologies is consistent with contributions from both intrinsic jet disturbances and geometric Doppler modulation. 
These results represent the first data release of light curves from ACT, which are being made publicly available. 
We provide a detailed analysis of the various sources of uncertainty in the light curves, which include the intrinsic detector noise, variations in the detectors' sensitivity under changing observing conditions, and calibration from incident power to flux density. 
We further compare our data to light curves from the Atacama Large Millimetre/Submillimetre Array to validate the flux density calibration. 
With this data release, we demonstrate that cosmic microwave background surveys can provide large-area, high-cadence millimetre monitoring, yielding valuable data for testing relativistic-jet models, investigating variability mechanisms in individual sources, characterizing population-wide trends among bright millimetre AGN, and selecting targets for multi-wavelength follow-up.

\end{abstract}


\maketitle

\section{Introduction}

Energy produced by accretion onto supermassive black holes (SMBH) in active galactic nuclei (AGN) is a crucial mechanism for ejecting material from galaxies via radiative winds or jets of outflowing material \citep{Fabian_2012, Harrison_2018}. 
This AGN feedback radically affects the rate of star formation in galaxies and spreads baryonic matter into the intergalactic medium \citep{Bower_2006}, but the details and precise influence of the feedback are still uncertain \citep{Harrison_2018, Veilleux_2020}. 
Relativistic jets are a significant source of uncertainty because the mechanisms governing their launching, composition, energy dissipation, and particle acceleration are not well understood \citep{Blandford_1979, Blandford_2019}. 
Radiative emission from the jets can be highly variable and may hold clues as to their physical nature. 
When the jet is aligned near the line of sight, the relativistic beaming increases the amplitude of the variability considerably and also speeds up the variability time scales relative to the rest frame of the jet.
Consequently, this class of AGN, known as blazars, provides a wealth of information about jet processes \citep{Hovatta_2019}.

Millimetre (mm) observations are particularly valuable for studying AGN jets because their lower synchrotron self-absorption optical depth allows them to probe compact regions closer to the central engine than lower-frequency radio observations \citep{Boccardi_2017}. 
As a result, mm light curves can reveal rapid flares, spectral evolution, and short-timescale structure that may be smoothed over or delayed at centimetre wavelengths \citep{Fuhrmann_2008, Fuhrmann_2014}. 
However, systematic mm monitoring over large sky areas is observationally expensive. The Fermi-GST AGN Multi-frequency Monitoring Alliance (F-GAMMA) monitored approximately 60 blazars with a nominal monthly cadence \citep{Fuhrmann_2016}, the Polarimetric Monitoring of AGN at Millimetre Wavelengths (POLAMI) monitored 37 sources with a median sampling interval of 22 days \citep{Agudo_2018}, and the Atacama Large Millimetre/Submillimetre Array (ALMA) has also monitored approximately 40 bright calibrator sources with a regular cadence \citep{fomalont14,Cortes2025ALMAHandbook}.\footnote{While ALMA has over 3,000 sources in its calibrator catalogue, only 42 have $>$100 observations between 2014 and 2024. The average cadence of these measurements is 9\,days for Band 3 (91.5~GHz).}
These programmes have therefore provided detailed multi-frequency measurements, but are limited in sample size and have cadences that are not in all cases optimised for sub-month variability

Cosmic microwave background (CMB) surveys overcome these limitations in monitoring mm variability. Observatories like the Wilkinson Microwave Anisotropy Probe (\textit{WMAP}), \textit{Planck}, the South Pole Telescope (SPT) and the Atacama Cosmology Telescope (ACT) have repeatedly observed large fractions of the mm sky, producing maps in which bright compact radio sources are detected at high significance \citep{Bennett_2003, Vieira_2010, Planck_2011, marriage/etal:2011,  Mocanu_2013, Everett_2020, aiola/etal:2020, naess/etal:2020, naess/etal:2025}. 
Although these survey instruments were designed primarily for studying cosmology, their repeated sky coverage makes them powerful instruments for measuring the flux-density variability of large samples of bright AGN. 
Early work using \textit{WMAP} and \textit{Planck} to study variability was restricted to multi-year or year-averaged timescales, but found that a substantial fraction of bright extragalactic radio sources vary at the tens-of-percent level \citep{sadler/etal:2006,Chen_2013}. 
Later studies using ACT observations established that synchrotron sources at 150 and 220\,GHz were variable at the ${\sim}40\%$ level \citep{gralla/etal:2020,vargas/etal:2026}, but again were only sensitive to ${\sim}$year time scales. 

Shorter timescales remain less explored for large samples of sources at mm wavelengths. This is important because a source that appears only moderately variable in yearly averaged maps may undergo strong flares or rapid excursions on timescales of days to weeks. For example, S5~0716$+$71 showed a correlated flux increase of up to approximately $35\%$ on a ${\sim}4$-day timescale \citep{Fuhrmann_2008}. Such rapid variability is expected when the emission originates from compact regions within relativistic jets, with the observed timescales further shortened by Doppler boosting \citep{Raiteri_2017}. Measuring variability on these short timescales therefore provides constraints on the size and evolution of the emitting regions.

\citet{rocha/etal:2023} achieved cadences down to days using a custom pipeline on \textit{Planck} data for a sample of 153 sources and found good agreement with select radio and mm observations from other observatories. More recently, the SPT collaboration released its first library of AGN light curves with down to daily cadence, taken from its SPTpol 500\,deg$^2$ survey that observed at 90 and 150\,GHz from 2012 to 2016 \citep{hood/etal:2026}. The 158 sources in that sample were selected to have a signal-to-noise ratio (SNR) of at least 10 and to be cross-matched with known radio sources. The resulting light curves had mean fluxes of 55\,mJy and 38\,mJy at 90 and 150\,GHz, respectively. The authors found a significant correlation between variability and spectral index, supporting the hypothesis that flat- vs. steep-spectra AGN represent different populations.

ACT is also well suited for high-cadence observations of AGN since it repeatedly observed the same sky regions from the ground at arcminute resolution over many observing seasons, covering ${\sim}19,000\,\mathrm{deg}^2$. 
In this work we use ACTPol and Advanced ACTPol observations from 2013 to 2022, spanning ACT Data Release 4 (DR4) and DR6, to construct mm light curves for a sample of bright compact sources. 
The data cover frequency bands centred at approximately 95, 147, and 225\,GHz in three distinct detector arrays, with repeated observations within each season and long baselines across multiple years over ${\sim}45$\% of the sky \citep{aiola/etal:2020,naess/etal:2025}. 
Figure~\ref{fig:act_timeline} shows the ACT instrument frequency coverage and array operating timeline.
The observing strategy allows us to probe variability on sub-week to multi-year timescales.

Like the SPT study \citep{hood/etal:2026}, we focus on the brightest sources in our maps. These sources are significantly brighter than those in the SPT sample because our area was considerably larger than the SPTpol 500\,deg$^2$ survey (though not as deep) and consequently included more of the rare, brightest AGN in the mm sky. 
This makes our dataset complementary to the one presented in \citet{hood/etal:2026}. Our sample, selected for sources with mean flux $> 500$\,mJy, contains 205 objects, most of which are cross-matched with known blazars in the \BZCAT Multifrequency Catalogue of Blazars \citep{massaro/etal:2009,massaro/etal:2015}. 
For each source and frequency--array combination, we generate single-night maps, measure flux densities using matched filtering, and construct light curves with explicit quality flags and uncertainty estimates. We then quantify variability using both amplitude-based and time-domain statistics, including the fractional variability index, the maximum flux excursion, and structure functions. These measurements provide a census of mm variability for bright ACT radio galaxies and blazars.

This paper is organised as follows. 
In Section~\ref{sec:data}, we describe the ACT observations, source selection, and frequency coverage. 
In Section~\ref{sec:data_reduction}, we present the map-making, matched-filter flux extraction, quality cuts, and calibration procedures used to construct the light curves. 
In Section~\ref{sec:uncertainty}, we quantify the uncertainty budget, including map noise, responsivity variations, and gain calibration. 
In Section~\ref{sec:alma_crosscorr}, we validate the absolute calibration of the ACT flux measurements by comparing fluxes with calibration sources measured by ALMA. 
In Section~\ref{sec:data_analysis}, we present the variability statistics and structure-function analysis, and we conclude in Section~\ref{sec:conclusion}.

\section{Data}
\label{sec:data}

\begin{figure*}
    \centering
    \includegraphics{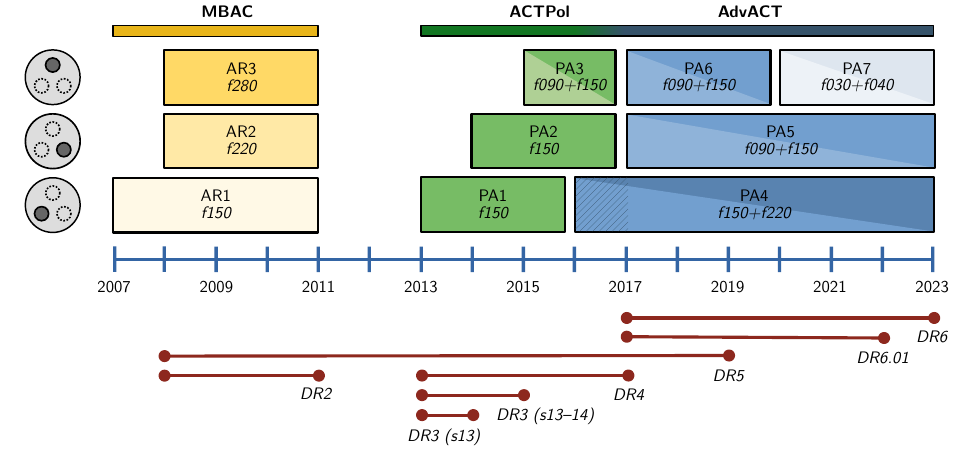}
    \caption{Timeline of the ACT receivers and detector arrays. The two receivers (MBAC and ACTPol/AdvACT) could each house three detector arrays, whose positions on the sky in horizontal coordinates (increasing azimuth to the right) are shown schematically with the circles arranged in a triangular pattern on the left side of the figure. Starting with PA1, detectors were polarisation sensitive and starting with PA3, detectors were dichroic.
    PA4 was installed in 2016 with a continuously rotating room-temperature half-wave plate, but its 2016 dataset was dropped from the analysis due to excessive optical loading, and the half-wave plate was removed for the 2017 season onward. 
    The timelines on the bottom show the time periods included in the official data releases (DRs) which are available at \href{https://lambda.gsfc.nasa.gov/product/act/index.html}{https://lambda.gsfc.nasa.gov/product/act/index.html}.
    Data from MBAC (2007--2011) are not included in this paper.}
    \label{fig:act_timeline}
\end{figure*}

The Atacama Cosmology Telescope observed the CMB from 2007 to 2022 with three generations of detectors and increasingly larger survey areas. In this paper we use data from the second and third generation instruments, ACTPol \citep{niemack/etal:2010,thornton/etal:2016} and Advanced ACTPol \citep{henderson/etal:2016}, respectively. 
They used the same cryostat that housed three `optics tubes', each terminating at the focal plane on an array of polarisation-sensitive pixels coupled to transition edge sensor (TES) bolometers. 
In ACTPol (2013--2016), these polarised arrays (PA) were denominated PA1 to PA3 and were installed one per year. 
PA1 and PA2 were sensitive to a single frequency centred at approximately 150\,GHz denoted f150, while PA3 was dichroic and had band centres at about 90\,GHz (f090) in addition to f150. 
Band centres for all arrays are given in Table~\ref{table:pa-bandcentre}, assuming a synchrotron spectrum with spectral index $-0.7$. 
Different spectral indices do not significantly change the band centre; for instance, a free--free index of $-0.1$ shifts the band centre by 0.1--0.4\,GHz, depending on the array and frequency \citep{alford/etal:2026}. 
The band centres in Table~\ref{table:pa-bandcentre} that we use in this paper are from an early analysis of our passband data that was reported in \citet{hervias-caimapo/etal:2024}. 
Recently the finalised passband analysis was completed by \citet{alford/etal:2026}, whose band centres differ from ours by ${\sim}$1--3\,Hz, which corresponds to a calibration difference of ${\sim}$1--3\%, with the exception of f090--PA3 (${\sim}7\%$); these are comparable to our uncertainty budget (Sec.~\ref{sec:uncertainty}). 
A comparison of the band centres is provided in Appendix~\ref{app:band_comparison}.

From 2013 to 2015, ACT observed a total of $\sim$4,400\,deg$^2$ in a handful of different regions (see~\citealt{aiola/etal:2020} for details). 
In 2016, the observing strategy was changed to cover the majority of the sky accessible from ACT's latitude ($-22^{\circ}57'31''$), about 18,000\,deg$^2$. Advanced ACTPol consisted of PA4--7, all dichroic, and continued the wide-survey strategy. 
Together, PA4--6 covered f090, f150, and a band centred around 220\,GHz (f220), while PA7, whose calibration is under analysis and is not used in this paper, had low frequency coverage at around 30 and 40\,GHz.
Figure~\ref{fig:act_timeline} shows the chronology of the deployment of PA1--7 and Table~\ref{tab:seasons} shows dates of the observing campaigns, called `seasons', together with the operational PAs for each season.

\begin{figure}
    \centering
    {\footnotesize\sffamily
\begingroup
  \makeatletter
  \providecommand\color[2][]{%
    \GenericError{(gnuplot) \space\space\space\@spaces}{%
      Package color not loaded in conjunction with
      terminal option `colourtext'%
    }{See the gnuplot documentation for explanation.%
    }{Either use 'blacktext' in gnuplot or load the package
      color.sty in LaTeX.}%
    \renewcommand\color[2][]{}%
  }%
  \providecommand\includegraphics[2][]{%
    \GenericError{(gnuplot) \space\space\space\@spaces}{%
      Package graphicx or graphics not loaded%
    }{See the gnuplot documentation for explanation.%
    }{The gnuplot epslatex terminal needs graphicx.sty or graphics.sty.}%
    \renewcommand\includegraphics[2][]{}%
  }%
  \providecommand\rotatebox[2]{#2}%
  \@ifundefined{ifGPcolor}{%
    \newif\ifGPcolor
    \GPcolortrue
  }{}%
  \@ifundefined{ifGPblacktext}{%
    \newif\ifGPblacktext
    \GPblacktexttrue
  }{}%
  \let\gplgaddtomacro\g@addto@macro
  \gdef\gplbacktext{}%
  \gdef\gplfronttext{}%
  \makeatother
  \ifGPblacktext
    \def\colorrgb#1{}%
    \def\colorgray#1{}%
  \else
    \ifGPcolor
      \def\colorrgb#1{\color[rgb]{#1}}%
      \def\colorgray#1{\color[gray]{#1}}%
      \expandafter\def\csname LTw\endcsname{\color{white}}%
      \expandafter\def\csname LTb\endcsname{\color{black}}%
      \expandafter\def\csname LTa\endcsname{\color{black}}%
      \expandafter\def\csname LT0\endcsname{\color[rgb]{1,0,0}}%
      \expandafter\def\csname LT1\endcsname{\color[rgb]{0,1,0}}%
      \expandafter\def\csname LT2\endcsname{\color[rgb]{0,0,1}}%
      \expandafter\def\csname LT3\endcsname{\color[rgb]{1,0,1}}%
      \expandafter\def\csname LT4\endcsname{\color[rgb]{0,1,1}}%
      \expandafter\def\csname LT5\endcsname{\color[rgb]{1,1,0}}%
      \expandafter\def\csname LT6\endcsname{\color[rgb]{0,0,0}}%
      \expandafter\def\csname LT7\endcsname{\color[rgb]{1,0.3,0}}%
      \expandafter\def\csname LT8\endcsname{\color[rgb]{0.5,0.5,0.5}}%
    \else
      \def\colorrgb#1{\color{black}}%
      \def\colorgray#1{\color[gray]{#1}}%
      \expandafter\def\csname LTw\endcsname{\color{white}}%
      \expandafter\def\csname LTb\endcsname{\color{black}}%
      \expandafter\def\csname LTa\endcsname{\color{black}}%
      \expandafter\def\csname LT0\endcsname{\color{black}}%
      \expandafter\def\csname LT1\endcsname{\color{black}}%
      \expandafter\def\csname LT2\endcsname{\color{black}}%
      \expandafter\def\csname LT3\endcsname{\color{black}}%
      \expandafter\def\csname LT4\endcsname{\color{black}}%
      \expandafter\def\csname LT5\endcsname{\color{black}}%
      \expandafter\def\csname LT6\endcsname{\color{black}}%
      \expandafter\def\csname LT7\endcsname{\color{black}}%
      \expandafter\def\csname LT8\endcsname{\color{black}}%
    \fi
  \fi
    \setlength{\unitlength}{0.0500bp}%
    \ifx\gptboxheight\undefined%
      \newlength{\gptboxheight}%
      \newlength{\gptboxwidth}%
      \newsavebox{\gptboxtext}%
    \fi%
    \setlength{\fboxrule}{0.5pt}%
    \setlength{\fboxsep}{1pt}%
    \definecolor{tbcol}{rgb}{1,1,1}%
\begin{picture}(5040.00,2880.00)%
    \gplgaddtomacro\gplbacktext{%
      \csname LTb\endcsname
      \put(692,838){\makebox(0,0)[r]{\strut{}$10^{1}$}}%
      \csname LTb\endcsname
      \put(692,1284){\makebox(0,0)[r]{\strut{}$10^{2}$}}%
      \csname LTb\endcsname
      \put(692,1729){\makebox(0,0)[r]{\strut{}$10^{3}$}}%
      \csname LTb\endcsname
      \put(692,2174){\makebox(0,0)[r]{\strut{}$10^{4}$}}%
      \csname LTb\endcsname
      \put(692,2620){\makebox(0,0)[r]{\strut{}$10^{5}$}}%
      \csname LTb\endcsname
      \put(793,371){\makebox(0,0){\strut{}$1$}}%
      \csname LTb\endcsname
      \put(1929,371){\makebox(0,0){\strut{}$10$}}%
      \csname LTb\endcsname
      \put(3065,371){\makebox(0,0){\strut{}$100$}}%
      \csname LTb\endcsname
      \put(4075,527){\makebox(0,0)[l]{\strut{}$20$}}%
      \csname LTb\endcsname
      \put(4075,1402){\makebox(0,0)[l]{\strut{}$40$}}%
      \csname LTb\endcsname
      \put(4075,1913){\makebox(0,0)[l]{\strut{}$60$}}%
      \csname LTb\endcsname
      \put(4075,2277){\makebox(0,0)[l]{\strut{}$80$}}%
      \csname LTb\endcsname
      \put(4075,2558){\makebox(0,0)[l]{\strut{}$100$}}%
    }%
    \gplgaddtomacro\gplfronttext{%
      \csname LTb\endcsname
      \put(3476,2404){\makebox(0,0)[r]{\strut{}Count}}%
      \csname LTb\endcsname
      \put(3476,2164){\makebox(0,0)[r]{\strut{}Cumulative Fraction}}%
      \csname LTb\endcsname
      \put(195,1573){\rotatebox{-270.00}{\makebox(0,0){\strut{}Count}}}%
      \csname LTb\endcsname
      \put(4597,1573){\rotatebox{-270.00}{\makebox(0,0){\strut{}Cumulative Fraction}}}%
      \csname LTb\endcsname
      \put(2384,167){\makebox(0,0){\strut{}Days Between Measurements}}%
    }%
    \gplbacktext
    \put(0,0){\includegraphics[width={252.00bp},height={144.00bp}]{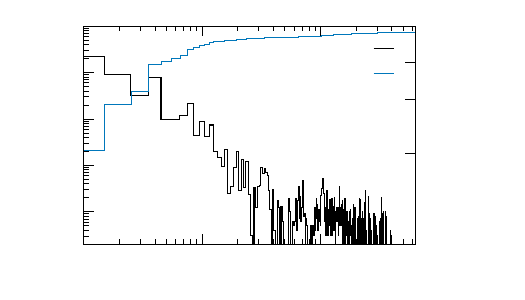}}%
    \gplfronttext
  \end{picture}%
\endgroup
}
    \caption{Cadences of observations: the thick, black histogram shows number of pairs of measurements for all AGN in the sample as a function of how many days separate them, while the thin, blue line shows the cumulative percentage of points that are observed at least as frequently as the cadence on the $x$-axis. About 41\% of pairs of points in the light curves are measured within a day of each other, and about 90\% of pairs are separated by ten days or fewer.}
    \label{fig:cadences}
\end{figure}

\begin{table}
  \centering
  \caption{Detector Array Band Centres}
  {\tablefont\begin{tabular}{ccc}
    \toprule
    Channel & Array & Band Centre (GHz)$^{\rm a}$ \\
    \hline
    f090 & PA3 & 93.2 \\
    f090 & PA5 & 96.5 \\
    f090 & PA6 & 95.3 \\
    \hline
    f150 & PA1 & 145.3 \\
    f150 & PA2 & 145.7\\
    f150 & PA3 & 144.7 \\
    f150 & PA4 & 148.3 \\
    f150 & PA5 & 149.2 \\
    f150 & PA6 & 147.8\\
    \hline
    f220 & PA4 & 225.0
    \botrule
  \end{tabular}}
  \begin{tabnote}
    Data as presented in \citet{hervias-caimapo/etal:2024}.\\
    $^{\rm a}$For a synchrotron spectrum with spectral index $-0.7$
  \end{tabnote}
  \label{table:pa-bandcentre}
\end{table}

\begin{table}
  \centering
  \caption{ACT Observing Seasons}
  {\tablefont\begin{tabular}{ccccc}
    \toprule
    Season & Start & End & Nights$^{\rm a}$ & Arrays\\
    \hline
    s13 & 2013-08-16 & 2013-12-23 & 120 & PA1 \\
    s14 & 2014-07-22 & 2014-12-30 & 123 & PA1, PA2 \\
    s15 & 2015-02-22 & 2016-02-02 & 244  & PA1, PA2, PA3 \\
    s16 & 2016-03-29 & 2016-12-27 & 182 & PA2, PA3$^{\rm b}$ \\
    s17 & 2017-05-05 & 2018-01-27 & 200 & PA4, PA5, PA6 \\
    s18 & 2018-05-02 & 2019-01-17 & 154 & PA4, PA5, PA6 \\
    s19 & 2019-02-19 & 2019-12-16 & 264 & PA4, PA5, PA6 \\
    s20 & 2020-03-22 & 2022-07-02 & 532 & PA4, PA5, PA7
    \botrule
  \end{tabular}}
  \begin{tabnote}
    $^{\rm a}$Total number of nights in the season in which at least one observation was made.\\
    $^{\rm b}$PA4 was also deployed this season with an experimental spinning half-wave plate. 
    The data quality is poor and is not used for analysis; the half-wave plate was subsequently removed.
  \end{tabnote}
  \label{tab:seasons}
\end{table}

In this paper, we consider data from 2013 to 2022, which span ACT's DR4 (2013--2016; \citealt{choi/etal:2020,aiola/etal:2020}) and DR6 (2017--2022; \citealt{naess/etal:2025}). 
We only use data taken at nighttime (defined to be between 23:00 and 11:00 Coordinated Universal Time) when the beam and calibration are the most stable. 
This means that no source in our light curves has year-round data. 
Furthermore, ACT never observed 365 nights per year due to poor weather, causing gaps of a few nights to several weeks, and to instrument upgrades and repairs, causing gaps of weeks to months. 
Consequently, all of the light curves we present have gaps of various lengths. Figure~\ref{fig:act_timeline} shows ACT's temporal coverage since 2013. 
Figure~\ref{fig:cadences} shows a histogram of the amount of time between successful points in the light curves for all the AGN in our sample (see below): 41\% of measurements are separated by a day (the minimum cadence), 91\% are separated by no more than 10 days and 95\% by no more than 22 days.

Over 31,000 point sources are detected at $>5\sigma$ in at least one frequency band in the DR6 maps (Vargas et al., in prep). 
Since this is our first analysis of a population of ACT light curves, we focus on the highest SNR sources, choosing a threshold of 500\,mJy in the coadded f090 map. 
This cut is also practical: this work began before the daily-observation maps, also known as `depth-1' maps, of ACT data included in DR6 \citep{naess/etal:2025} had been produced, and the number of objects yielded by the 500\,mJy cut is near the threshold at which making small, per-source maps is more efficient than creating depth-1 maps. 
The initial selection used a preliminary catalogue from a map containing data from 2008 to 2019. 
This map was an extension of the official DR5 release \citep{naess/etal:2020} that was used only for internal collaboration use and yielded 196 sources. 
Later, we added nine sources after applying the same 500\,mJy threshold to a preliminary DR6 map including data from 2017 to 2021. 
These additional sources appear because most of the objects are highly variable and their mean fluxes in coadded maps depends on the time span. 
At this point, when work on DR6 was still ongoing, we finalised the catalogue with these objects, rather than waiting to rationalise our list against the final DR6 maps that did not yet exist. 
Therefore, a 500\,mJy cut applied to the DR6 catalogue (Vargas et al., in prep) will not yield the exact catalogue of sources used in this paper.

\begin{table}
  \caption{Classification of Sources in this Paper}
  {\tablefont\begin{tabular}{llr}
        \hline
        Type$^{\rm a}$ & Classification$^{\rm b}$ & Count \\
        \hline
        blazar & BL Lacertae-type object (BL Lac) & \numbllac \\
        ~~~~`` & galaxy-dominated BL Lac (BL Lac GD) & \numbllacgd \\
        ~~~~`` & flat spectrum radio quasar (FSRQ) & \numfsrq \\
        ~~~~`` & uncertain blazar type (unknown) & \numunknown \\
        other AGN & --- & \numnonblazar \\
        planetary nebula & --- & \numplanetarynebulae \\
        \hline
        \multicolumn{2}{l}{\textit{Total}~\dotfill} & \numagn \\
        \hline
  \end{tabular}}
  \begin{tabnote}
    \noindent $^{\rm a}$A `blazar' type indicates that there is a cross match to \BZCAT.\\
    $^{\rm b}$Classifications for objects cross matched to \BZCAT are as listed in that catalogue. Abbreviations in parentheses are used in Table~\ref{tab:agn_table}.
  \end{tabnote}
    \label{tab:source_classification}
\end{table}

Our catalogue contains \numagn objects, listed in Table~\ref{tab:agn_table}. 
Of these, \numromabzcat, or \percentromabzcat, are cross-matched to the 5th (and most recent) edition \BZCAT Multifrequency Catalogue of Blazars \citep{massaro/etal:2015}. 
Of the remaining sources, \nebulaoneact and \nebulatwoact are cross-matched with planetary nebulae, \nebulaone (the Spirograph Nebula) and \nebulatwo, respectively, and are not expected to be variable in the mm. 
The remaining \numnonblazar sources are all consistent with being AGN as they are classified as QSO in the visible spectrum, have strong radio emission and, in most cases, exhibit jet structure in radio interferometry. 
See Appendix~\ref{app:list} for details.
Table~\ref{tab:source_classification} shows the classification of the objects in our sample; the different blazar types listed there are discussed further in Section~\ref{ssec:blazar_types}.

We include an additional source, ACT-S~J0805.0$-$0111 (PKS~J0805$-$0111), in our data release that is not part of the catalogue described above. This AGN had a mean flux below our $500\,\si{\milli\jansky}$ threshold, but it is a strong SMBH binary candidate for which we made ACT light curves, using the same pipeline described in this paper, that were analysed in \citet{hincks/etal:2026}. We therefore include it in this data release to make it publicly available. The population summaries (e.g., Tables~\ref{tab:source_classification} and \ref{tab:agn_table}) and analyses in the rest this paper do not include this source.

Finally, a notable absence from our catalogue is \mbox{ACT-S~J2253.9$-$1608} (3C~454.3), which is a well known, bright blazar---so bright, in fact, that it was deliberately masked in our early creation of point-source catalogues to avoid artifacts in the matched filtering. It was therefore mistakenly omitted from the catalogue of bright sources for this paper, and we only discovered that it was missing after all the analysis in this paper had been completed. We plan on adding its light curves to our public data repository once they have been generated.\footnote{For technical reasons associated with upgrades to the computing cluster used to generate our thumbnail maps (Section~\ref{ssec:maps}), we are unable to do this at the time of submission.}

As described in Section~\ref{ssec:maps}, ACT only had modest pointing precision, with pointing corrections relying on external catalogues of bright sources. Therefore, when making and centring our maps we adopt the source positions for our objects from the \BZCAT catalogue, if there is a cross-match; otherwise, for sources with declination $<0^{\circ}$ we use the Australia Telescope 20 GHz Survey (AT20G; \citealt{murphy/etal:2010}) and for sources with declination $>0^{\circ}$ we use the NRAO VLA Sky Survey (NVSS; \citealt{condon/etal:1998}).

\section{Data Reduction and Data Products}
\label{sec:data_reduction}

\subsection{Map-Making}
\label{ssec:maps}

Every night that a source was observed by ACT, we generate a single-night, $2{\times2}\,\si{\deg\squared}$ map centered on the source at every available frequency--array combination, with pixel resolution of $0.5'$. 
The raw ACT detector data are stored as ${\sim}10\,\si{minute}$ timestreams of time ordered data (TOD), and on some nights there might be more than one TOD per source. 
Because ACT observed by scanning in azimuth at constant elevation while the celestial sphere rotated through its field of view, in many cases the TODs will include the source both when it was rising and setting. 
All available TODs from a given night are included in the single-night map. 
We use ACT's standard maximum likelihood map-maker, \textsc{Enki} \citep{aiola/etal:2020,naess/etal:2025}, allowing it to run for ten conjugate gradient steps, which is sufficient to recover the small-scale information needed for point sources. 
To speed up the process, we downsample the TODs from 400\,Hz to 200\,Hz before map-making.

Maps are calibrated using the same procedure detailed in \citet{aiola/etal:2020} and \citet{naess/etal:2025} (see also \citealt{dunner/etal:2013}). 
To summarise, before the map is made, the TODs are scanned for detectors with unusually high noise, glitches or other issues. 
Noisy detectors are removed from the TOD, and glitches are excised from the time streams and replaced with interpolated data predicted by the map-making noise model. 
Raw detector units are converted to power using the results of periodic `bias step' calibrations, typically made at least hourly, in which the bias voltage of the TES is stepped to measure the current response; the relation between raw units and power is called \textit{responsivity}. 
The bias step also yields an estimate of the detector's time constant, modelled as an exponential decay, which is then deconvolved from the time stream. 
Next, detectors in a single array are flat-fielded using atmospheric fluctuations, whose mm emission creates a common signal in all detectors that can be solved for; month-long averages of these flat-fields, which rely on the assumption that relative gain differences between detectors are stable, are found to be more robust. 
Targetted observations of Uranus, made every few days, were used to determine calibration factors for converting from power incident on the detectors to brightness temperature. 
For each combination of observing frequency and detector array (e.g., f090--PA5), which we index with the variable $a$, a two-variable calibration model was used to account for the variable amount of precipitable water vapour (PWV) in the atmosphere that alters the atmospheric opacity \citep{aiola/etal:2020}:
\begin{equation}\label{eq:gain_model}
    g_a(w) = \bar{g}_a\,\exp\left(\tau_a w \right),
\end{equation}
where $w = \mathrm{PWV} / \sin\theta$ (i.e., scaled to account for the observing elevation, $\theta$) and $\bar{g}_a$ and $\tau_a$ are the model parameters. 
The parameters $\bar{g}_a$ and $\tau_a$ were calculated for each season of observing (see Table~\ref{tab:seasons}). 
An additional correction to the brightness temperature calibration is computed by cross-correlating the angular power spectra of the final ACT maps to those from \Planck, the latter of which are calibrated to the CMB dipole \citep{choi/etal:2020,louis/etal:2025}. 
For DR4, a separate \Planck-based calibration factor was determined for each season and observing region for each array--frequency pair, while for DR6 a single factor sufficed for each array--frequency pair.\footnote{Since the DR4 calibration factors have not been published before, we include them in Appendix~\ref{app:planck_calibration} for reference.} 
Finally, we convert brightness temperature to units of flux density using the beam and passband information. 
We assess the precision and the temporal stability of this calibration solution in Section~\ref{sec:uncertainty}, below.

ACT's nighttime pointing was stable to ${\sim}1'$, which happens to be roughly commensurate with the size of our beam. 
As described in \citet{naess/etal:2025}, we use bright point sources for a per-TOD pointing correction which reduces the uncertainty to between $0.11'$ (DR4) and $0.15'$ (DR6). 
Thus, our $2{\times}2\,\si{\deg\squared}$ maps should be centred on their sources to this precision. 

\begin{figure*}
\centering
\includegraphics[width=2.1\columnwidth]{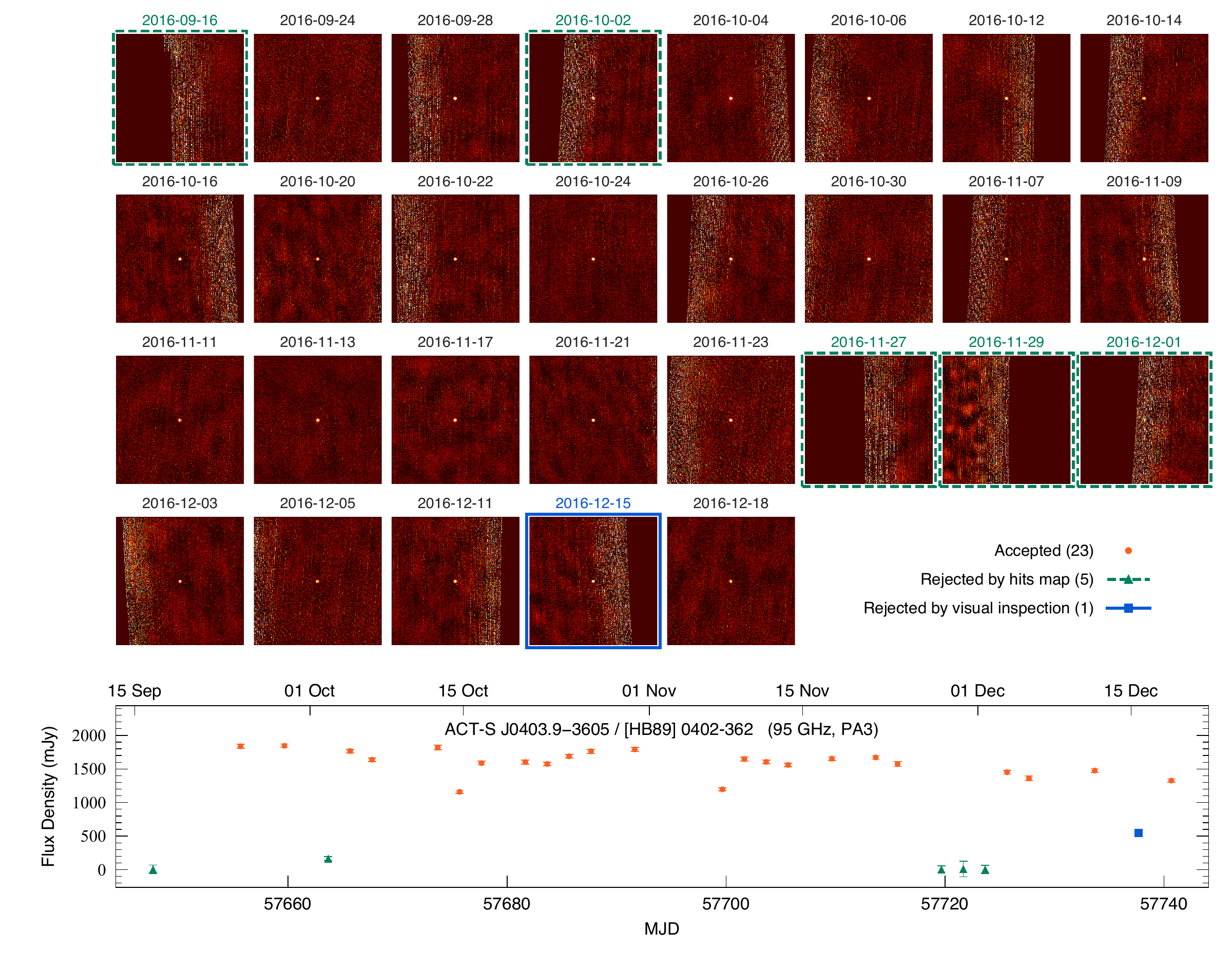}
\caption{\textit{Top:} Example of raw maps from individual observing epochs for ACT-S~J0403.9$-$3605 at 95~GHz PA3, labeled by observing date. 
All panels are displayed with the same spatial scale and intensity stretch. 
While the central source is consistently detected, the image quality varies between epochs, with some maps showing strong edge artifacts and structured background residuals. 
Green and blue outlines indicate epochs rejected by different quality-assessment criteria: green dashed-line boxes mark measurements rejected based on the hits map, as described in the body, while the blue solid-line box marks a measurement rejected by visual inspection. 
Only a small fraction of points (\mapsfractionrejectedvisualtotal) is rejected based on a visual inspection, and most light curves (\lightcurveswithnovisualrejection) do not have any visually rejected points at all. As described more fully in the body, visual rejections are applied only if a measurement is both a strong outlier in the light curve and comes from a noisy part of the map. Because of the necessarily subjective nature of this process, visual rejections are flagged separately from rejections based on the hits map so that users can decide whether to include or exclude these points in their analysis.
\textit{Bottom:} Light curve for the same source, with rejected data points shown with the same colour as for the example thumbnails.
}
\label{fig:maps-to-lightcurve}
\end{figure*}

In total, \nummaps maps were made for all of our \numagn sources. 
Examples are shown in Figure~\ref{fig:maps-to-lightcurve}.

\subsection{Rejecting Maps}\label{ssec:rejecting_maps}

\begin{figure*}
\centering
{\tablefont
\begingroup
  \makeatletter
  \providecommand\color[2][]{%
    \GenericError{(gnuplot) \space\space\space\@spaces}{%
      Package color not loaded in conjunction with
      terminal option `colourtext'%
    }{See the gnuplot documentation for explanation.%
    }{Either use 'blacktext' in gnuplot or load the package
      color.sty in LaTeX.}%
    \renewcommand\color[2][]{}%
  }%
  \providecommand\includegraphics[2][]{%
    \GenericError{(gnuplot) \space\space\space\@spaces}{%
      Package graphicx or graphics not loaded%
    }{See the gnuplot documentation for explanation.%
    }{The gnuplot epslatex terminal needs graphicx.sty or graphics.sty.}%
    \renewcommand\includegraphics[2][]{}%
  }%
  \providecommand\rotatebox[2]{#2}%
  \@ifundefined{ifGPcolor}{%
    \newif\ifGPcolor
    \GPcolortrue
  }{}%
  \@ifundefined{ifGPblacktext}{%
    \newif\ifGPblacktext
    \GPblacktexttrue
  }{}%
  \let\gplgaddtomacro\g@addto@macro
  \gdef\gplbacktext{}%
  \gdef\gplfronttext{}%
  \makeatother
  \ifGPblacktext
    \def\colorrgb#1{}%
    \def\colorgray#1{}%
  \else
    \ifGPcolor
      \def\colorrgb#1{\color[rgb]{#1}}%
      \def\colorgray#1{\color[gray]{#1}}%
      \expandafter\def\csname LTw\endcsname{\color{white}}%
      \expandafter\def\csname LTb\endcsname{\color{black}}%
      \expandafter\def\csname LTa\endcsname{\color{black}}%
      \expandafter\def\csname LT0\endcsname{\color[rgb]{1,0,0}}%
      \expandafter\def\csname LT1\endcsname{\color[rgb]{0,1,0}}%
      \expandafter\def\csname LT2\endcsname{\color[rgb]{0,0,1}}%
      \expandafter\def\csname LT3\endcsname{\color[rgb]{1,0,1}}%
      \expandafter\def\csname LT4\endcsname{\color[rgb]{0,1,1}}%
      \expandafter\def\csname LT5\endcsname{\color[rgb]{1,1,0}}%
      \expandafter\def\csname LT6\endcsname{\color[rgb]{0,0,0}}%
      \expandafter\def\csname LT7\endcsname{\color[rgb]{1,0.3,0}}%
      \expandafter\def\csname LT8\endcsname{\color[rgb]{0.5,0.5,0.5}}%
    \else
      \def\colorrgb#1{\color{black}}%
      \def\colorgray#1{\color[gray]{#1}}%
      \expandafter\def\csname LTw\endcsname{\color{white}}%
      \expandafter\def\csname LTb\endcsname{\color{black}}%
      \expandafter\def\csname LTa\endcsname{\color{black}}%
      \expandafter\def\csname LT0\endcsname{\color{black}}%
      \expandafter\def\csname LT1\endcsname{\color{black}}%
      \expandafter\def\csname LT2\endcsname{\color{black}}%
      \expandafter\def\csname LT3\endcsname{\color{black}}%
      \expandafter\def\csname LT4\endcsname{\color{black}}%
      \expandafter\def\csname LT5\endcsname{\color{black}}%
      \expandafter\def\csname LT6\endcsname{\color{black}}%
      \expandafter\def\csname LT7\endcsname{\color{black}}%
      \expandafter\def\csname LT8\endcsname{\color{black}}%
    \fi
  \fi
    \setlength{\unitlength}{0.0500bp}%
    \ifx\gptboxheight\undefined%
      \newlength{\gptboxheight}%
      \newlength{\gptboxwidth}%
      \newsavebox{\gptboxtext}%
    \fi%
    \setlength{\fboxrule}{0.5pt}%
    \setlength{\fboxsep}{1pt}%
    \definecolor{tbcol}{rgb}{1,1,1}%
\begin{picture}(10080.00,10080.00)%
    \gplgaddtomacro\gplbacktext{%
      \csname LTb\endcsname
      \put(793,8613){\makebox(0,0)[r]{\strut{}$2000$}}%
      \csname LTb\endcsname
      \put(793,9258){\makebox(0,0)[r]{\strut{}$4000$}}%
      \csname LTb\endcsname
      \put(1550,7858){\makebox(0,0){\strut{}}}%
      \csname LTb\endcsname
      \put(3192,7858){\makebox(0,0){\strut{}}}%
      \csname LTb\endcsname
      \put(4833,7858){\makebox(0,0){\strut{}}}%
      \csname LTb\endcsname
      \put(6475,7858){\makebox(0,0){\strut{}}}%
      \csname LTb\endcsname
      \put(8116,7858){\makebox(0,0){\strut{}}}%
      \csname LTb\endcsname
      \put(9757,7858){\makebox(0,0){\strut{}}}%
      \csname LTb\endcsname
      \put(1626,9700){\makebox(0,0){\strut{}2015}}%
      \csname LTb\endcsname
      \put(2824,9700){\makebox(0,0){\strut{}2016}}%
      \csname LTb\endcsname
      \put(4026,9700){\makebox(0,0){\strut{}2017}}%
      \csname LTb\endcsname
      \put(5224,9700){\makebox(0,0){\strut{}2018}}%
      \csname LTb\endcsname
      \put(6422,9700){\makebox(0,0){\strut{}2019}}%
      \csname LTb\endcsname
      \put(7620,9700){\makebox(0,0){\strut{}2020}}%
      \csname LTb\endcsname
      \put(8822,9700){\makebox(0,0){\strut{}2021}}%
    }%
    \gplgaddtomacro\gplfronttext{%
      \csname LTb\endcsname
      \put(1800,8885){\makebox(0,0)[r]{\strut{}225\,GHz}}%
      \csname LTb\endcsname
      \put(1800,9125){\makebox(0,0)[r]{\strut{}147\,GHz}}%
      \csname LTb\endcsname
      \put(1800,9364){\makebox(0,0)[r]{\strut{}95\,GHz}}%
      \csname LTb\endcsname
      \put(195,8839){\rotatebox{-270.00}{\makebox(0,0){\strut{} }}}%
      \csname LTb\endcsname
      \put(5326,9340){\makebox(0,0){\strut{}(a) ACT-S~J0403.9$-$3605 / [HB89] 0402-362}}%
    }%
    \gplgaddtomacro\gplbacktext{%
      \csname LTb\endcsname
      \put(793,6759){\makebox(0,0)[r]{\strut{}$500$}}%
      \csname LTb\endcsname
      \put(793,7153){\makebox(0,0)[r]{\strut{}$1000$}}%
      \csname LTb\endcsname
      \put(793,7546){\makebox(0,0)[r]{\strut{}$1500$}}%
      \csname LTb\endcsname
      \put(793,7940){\makebox(0,0)[r]{\strut{}$2000$}}%
      \csname LTb\endcsname
      \put(1550,6362){\makebox(0,0){\strut{}}}%
      \csname LTb\endcsname
      \put(3192,6362){\makebox(0,0){\strut{}}}%
      \csname LTb\endcsname
      \put(4833,6362){\makebox(0,0){\strut{}}}%
      \csname LTb\endcsname
      \put(6475,6362){\makebox(0,0){\strut{}}}%
      \csname LTb\endcsname
      \put(8116,6362){\makebox(0,0){\strut{}}}%
      \csname LTb\endcsname
      \put(9757,6362){\makebox(0,0){\strut{}}}%
    }%
    \gplgaddtomacro\gplfronttext{%
      \csname LTb\endcsname
      \put(195,7350){\rotatebox{-270.00}{\makebox(0,0){\strut{} }}}%
      \csname LTb\endcsname
      \put(5326,7858){\makebox(0,0){\strut{}(b) ACT-S~J0455.8$-$4615 / [HB89] 0454-463}}%
    }%
    \gplgaddtomacro\gplbacktext{%
      \csname LTb\endcsname
      \put(793,5213){\makebox(0,0)[r]{\strut{}$2000$}}%
      \csname LTb\endcsname
      \put(793,5692){\makebox(0,0)[r]{\strut{}$4000$}}%
      \csname LTb\endcsname
      \put(793,6170){\makebox(0,0)[r]{\strut{}$6000$}}%
      \csname LTb\endcsname
      \put(1550,4865){\makebox(0,0){\strut{}}}%
      \csname LTb\endcsname
      \put(3192,4865){\makebox(0,0){\strut{}}}%
      \csname LTb\endcsname
      \put(4833,4865){\makebox(0,0){\strut{}}}%
      \csname LTb\endcsname
      \put(6475,4865){\makebox(0,0){\strut{}}}%
      \csname LTb\endcsname
      \put(8116,4865){\makebox(0,0){\strut{}}}%
      \csname LTb\endcsname
      \put(9757,4865){\makebox(0,0){\strut{}}}%
    }%
    \gplgaddtomacro\gplfronttext{%
      \csname LTb\endcsname
      \put(195,5853){\rotatebox{-270.00}{\makebox(0,0){\strut{}Flux Density (mJy)}}}%
      \csname LTb\endcsname
      \put(5326,6362){\makebox(0,0){\strut{}(c) ACT-S~J0854.8$+$2006 / OJ +287}}%
    }%
    \gplgaddtomacro\gplbacktext{%
      \csname LTb\endcsname
      \put(793,3869){\makebox(0,0)[r]{\strut{}$2000$}}%
      \csname LTb\endcsname
      \put(793,4303){\makebox(0,0)[r]{\strut{}$4000$}}%
      \csname LTb\endcsname
      \put(793,4736){\makebox(0,0)[r]{\strut{}$6000$}}%
      \csname LTb\endcsname
      \put(1550,3369){\makebox(0,0){\strut{}}}%
      \csname LTb\endcsname
      \put(3192,3369){\makebox(0,0){\strut{}}}%
      \csname LTb\endcsname
      \put(4833,3369){\makebox(0,0){\strut{}}}%
      \csname LTb\endcsname
      \put(6475,3369){\makebox(0,0){\strut{}}}%
      \csname LTb\endcsname
      \put(8116,3369){\makebox(0,0){\strut{}}}%
      \csname LTb\endcsname
      \put(9757,3369){\makebox(0,0){\strut{}}}%
    }%
    \gplgaddtomacro\gplfronttext{%
      \csname LTb\endcsname
      \put(195,4357){\rotatebox{-270.00}{\makebox(0,0){\strut{} }}}%
      \csname LTb\endcsname
      \put(5326,4865){\makebox(0,0){\strut{}(d) ACT-S~J0210.7$-$5100 / [HB89] 0208-512}}%
    }%
    \gplgaddtomacro\gplbacktext{%
      \csname LTb\endcsname
      \put(793,2484){\makebox(0,0)[r]{\strut{}$4000$}}%
      \csname LTb\endcsname
      \put(793,2865){\makebox(0,0)[r]{\strut{}$6000$}}%
      \csname LTb\endcsname
      \put(793,3246){\makebox(0,0)[r]{\strut{}$8000$}}%
      \csname LTb\endcsname
      \put(1550,1872){\makebox(0,0){\strut{}}}%
      \csname LTb\endcsname
      \put(3192,1872){\makebox(0,0){\strut{}}}%
      \csname LTb\endcsname
      \put(4833,1872){\makebox(0,0){\strut{}}}%
      \csname LTb\endcsname
      \put(6475,1872){\makebox(0,0){\strut{}}}%
      \csname LTb\endcsname
      \put(8116,1872){\makebox(0,0){\strut{}}}%
      \csname LTb\endcsname
      \put(9757,1872){\makebox(0,0){\strut{}}}%
    }%
    \gplgaddtomacro\gplfronttext{%
      \csname LTb\endcsname
      \put(195,2860){\rotatebox{-270.00}{\makebox(0,0){\strut{} }}}%
      \csname LTb\endcsname
      \put(5326,3369){\makebox(0,0){\strut{}(e) ACT-S~J1230.8$+$1223 / M87}}%
    }%
    \gplgaddtomacro\gplbacktext{%
      \csname LTb\endcsname
      \put(793,647){\makebox(0,0)[r]{\strut{}$400$}}%
      \csname LTb\endcsname
      \put(793,843){\makebox(0,0)[r]{\strut{}$600$}}%
      \csname LTb\endcsname
      \put(793,1040){\makebox(0,0)[r]{\strut{}$800$}}%
      \csname LTb\endcsname
      \put(793,1237){\makebox(0,0)[r]{\strut{}$1000$}}%
      \csname LTb\endcsname
      \put(793,1433){\makebox(0,0)[r]{\strut{}$1200$}}%
      \csname LTb\endcsname
      \put(793,1630){\makebox(0,0)[r]{\strut{}$1400$}}%
      \csname LTb\endcsname
      \put(793,1827){\makebox(0,0)[r]{\strut{}$1600$}}%
      \csname LTb\endcsname
      \put(793,2024){\makebox(0,0)[r]{\strut{}$1800$}}%
      \csname LTb\endcsname
      \put(1550,467){\makebox(0,0){\strut{}57000}}%
      \csname LTb\endcsname
      \put(3192,467){\makebox(0,0){\strut{}57500}}%
      \csname LTb\endcsname
      \put(4833,467){\makebox(0,0){\strut{}58000}}%
      \csname LTb\endcsname
      \put(6475,467){\makebox(0,0){\strut{}58500}}%
      \csname LTb\endcsname
      \put(8116,467){\makebox(0,0){\strut{}59000}}%
      \csname LTb\endcsname
      \put(9757,467){\makebox(0,0){\strut{}59500}}%
    }%
    \gplgaddtomacro\gplfronttext{%
      \csname LTb\endcsname
      \put(195,1379){\rotatebox{-270.00}{\makebox(0,0){\strut{} }}}%
      \csname LTb\endcsname
      \put(5326,167){\makebox(0,0){\strut{}MJD}}%
      \csname LTb\endcsname
      \put(5326,1872){\makebox(0,0){\strut{}(f) \nebulaoneact / \nebulaone}}%
    }%
    \gplbacktext
    \put(0,0){\includegraphics[width={504.00bp},height={504.00bp}]{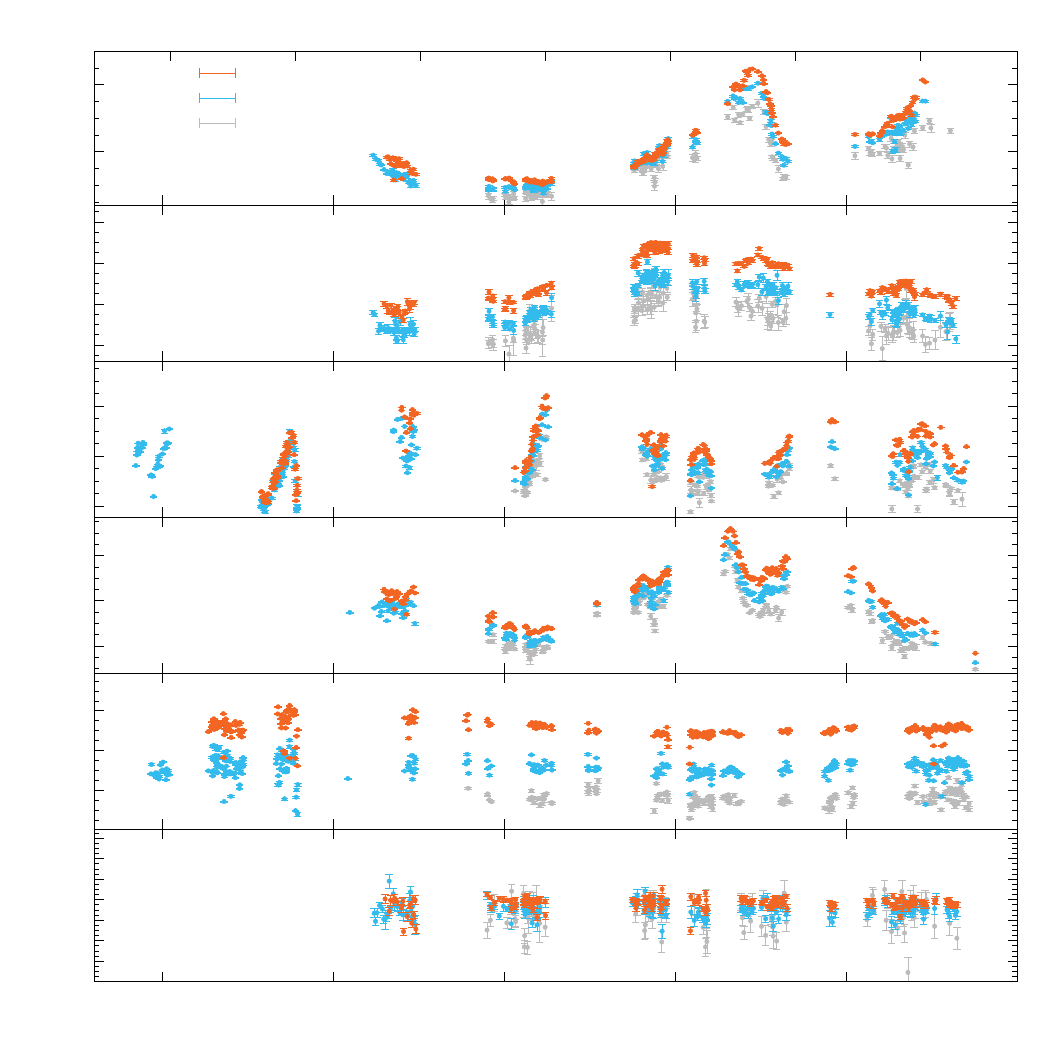}}%
    \gplfronttext
  \end{picture}%
\endgroup
}
\caption{Light curves of five selected ACT sources at 95\,GHz (orange), 147\,GHz (blue) and 225\,GHz (grey). 
Data have been taken from single arrays (rather than showing points from all arrays), starting with PA6, and if data at a given period are unavailable, descending to PA5, PA4 and so on to PA1. 
Error bars are the map-based measurement uncertainties (see Section~\ref{sec:uncertainty}) and flagged observations have been omitted.
The presence of the remaining outlying points that appear in some of these light curves is addressed in Sec.~\ref{sec:uncertainty}.
The sources were chosen to highlight the diversity of variability behaviours in our sample, including strongly variable ones with flares and repeated variation (panels a--d), and more stable ones like M87 (panel e). 
The bottom panel (f) shows one of the two planetary nebulae in our sample that is expected to be non-variable and which we use as a calibrator in our analysis.}
\label{fig:light_curve}
\end{figure*}

A minority of one-night maps have poor coverage, unusual noise properties, or other defects that can  bias the flux measurement of the source and should be excluded from the light curves. 
In this section, we describe our procedure for identifying and rejecting these maps.

The vast majority of defective maps are automatically detected using their corresponding `hits maps', which record the effective number of times each pixel in the map (which has dimensions $0.5'\times0.5'$) was sampled by a detector. 
A low number of hits can be due to the source being near the edge of the observing region where coverage is thin, or to poor observing conditions that caused large numbers of detectors to be cut from the analysis.
We reject maps when any of the following criteria apply:
\begin{enumerate}
  \item the hits count of the central pixel (i.e., at the source location) is less than or equal to 10;
  \item there are 30 or more pixels with hits counts less than or equal to 10 in the central $10\times10$ pixel ($5\times5$\,arcmin$^{2}$) region around the source;
  \item there are 800 or more pixels with hits count lower than or equal to 10 in the central $40\times40$ pixel region ($20\times20$\,arcmin$^{2}$) around the source.
\end{enumerate}
The above recipe was created through an empirical process after trying different parameters and choosing the ones that automatically rejected maps that tended to produce obvious outliers in the light curves and maps that were obviously noisy by eye. 
Figure~\ref{fig:maps-to-lightcurve} shows some examples of such maps.
The first two criteria in the rejection algorithm are good at detecting maps where coverage is normal over most of the thumbnail map but happens to be poor at the source location, while the third is good at detecting instances where the source is too close to the map edge. 
In total, \mapsnumrejectedhits (\mapsfractionrejectedhits) are rejected due to these criteria.

In a small fraction of cases, there are obvious outliers in the light curves even after this automated procedure. 
We follow these up with a visual inspection of their maps and rejected a total of \mapsnumrejectedvisualtotal maps (\mapsfractionrejectedvisualtotal) based upon such inspections. 
The small percentage of the visually rejected maps compared to the automatically rejected maps reassures us that there is minimal human bias in identifying outliers. 
Visual rejections were implemented for three broad reasons:
\begin{enumerate}
  \item maps with noisy stripes that do not pass directly through the source but still make the map of poor overall quality and significantly increase the flux uncertainty;
  \item maps not flagged automatically by the hit-map criteria listed above, but in which the source is still near the map edge or in a region with stripy noise;
  \item maps with other types of strange noise patterns.
\end{enumerate}
An example of a map rejected based on visual inspection are shown in Figure~\ref{fig:maps-to-lightcurve}. 
Because of the necessarily subjective nature of these rejections, they are flagged separately from the hits-map-based rejections (see Sec.~\ref{ssec:light_curves}) so that users of the data can decide whether to include them or not in their analyses.
We reiterate that the number of these rejections is small, and most light curves (\lightcurveswithnovisualrejection) do not have any visually rejected points at all.

Finally, there were two nights, 2017 August 10 and 2017 August 11, during which sources are absent from all the maps at their expected locations (\mapsnumrejecteddates maps) due to a clock error in the data that led to a bad pointing solution. 
Data from this period are flagged as rejected.

\subsection{Matched Filtering}
\label{ssec:matched_filtering}

We measure the source's flux in each map after applying a matched filter. 
Most generally, given a map of the CMB temperature fluctuations, $\Delta T(\bm{x})$, where $x$ is a position on the sky, the matched-filtered map is:
\begin{eqnarray}
    \Delta\widetilde{T}(\bm{x}) &=& \frac{\int\mathrm{d}\bm{x}'' B(\bm{x}'', \bm{x})\int\mathrm{d}\bm{x}'\mathcal{N}^{-1}(\bm{x}'', \bm{x}')\Delta T(\bm{x}')}
    {\int\mathrm{d}\bm{x}'' B(\bm{x}'', \bm{x})\int\mathrm{d}\bm{x}'\mathcal{N}^{-1}(\bm{x}'', \bm{x}')B(\bm{x}', \bm{x})} \label{eq:general_filter}\\
    &\equiv& \frac{\rho({\bm{x}})}{\kappa({\bm{x}})},
\end{eqnarray}
where $B(\bm{x}, \bm{x}')$ is the telescope beam response, $\mathcal{N}(\bm{x}, \bm{x}')$ is the noise covariance, and we have adopted the `$\rho$--$\kappa$' formalism introduced by \citet{hervias-caimapo/etal:2024} and used in \citet{naess/etal:2025}, though here in integral rather than matrix form. 
In this formalism, the uncertainty of the matched-filtered map is simply:
\begin{equation}
    \sigma_{\Delta\widetilde{T}}(\bm{x}) = \frac{1}{\sqrt{\kappa(\bm{x})}}.
\end{equation}
In full generality, the computation of $\rho$ and $\kappa$ is expensive even for small maps, so we make approximations to diagonalise $B$ and $\mathcal{N}$. 
First, we use the standard assumption, which is well-motivated for ACT, that the beam is symmetric and stationary:  $B(\bm{x}, \bm{x}') = B(|\bm{x} - \bm{x}'|)$. 
This turns the first integrals in the numerator and denominator of Equation~\ref{eq:general_filter} into convolutions that can be efficiently calculated as a multiplication in Fourier space (by the convolution theorem). Second, we adopt the noise model of \citet{naess/etal:2025} and factor the noise covariance into a white noise component, $v(\bm{x})$, that has diagonal covariance in map space, and an anisotropic, stationary component $C(\bm{x} - \bm{x}')$, that has diagonal covariance in Fourier space:
\begin{equation}\label{eq:filter_noise_approx}
    \mathcal{N}(\bm{x}, \bm{x}')= \int\mathrm{d}x''\sqrt{C(\bm{x} - \bm{x}'')} v(\bm{x}'') \sqrt{C(\bm{x}' - \bm{x}'')},
\end{equation}
where $C$ is estimated from the map itself: masking bright point sources with a $5'{\times}5'$ box tapered with a $3.5'$ cosine produces $\Delta T_{\mathrm{mask}}(\bm{x})$, which we then weight by the inverse variance and convert to Fourier space:
\begin{equation}\label{eq:filter_cov_approx}
    C(\bm{k}) = \left|\mathcal{F}\left(\frac{\Delta T_{\mathrm{mask}}(\bm{x})}{\sqrt{v(\bm{x}})}\right)\right|^2,
\end{equation}
where $\mathcal{F}$ is the Fourier transform operator and $\bm{k}$ is the Fourier frequency. 
In practice, in the computation of Equations~\ref{eq:filter_cov_approx} and \ref{eq:filter_noise_approx} we used the inverse hits map rather than a variance map since, to a good approximation, $v(\bm{x}) \propto 1/h(\bm{x})$ for our small maps. 
Before taking the Fourier transform of $\Delta T$ or $\Delta T_{\mathrm{mask}}$, we also apodise the edges of the map with a $10'$ cosine, where `edges' include places where the map hits go to zero due to being at the edge of telescope scans (see, e.g., the 2016-09-28 map in Figure~\ref{fig:maps-to-lightcurve}). 
In sum, the approximation of the noise covariance of Equation~\ref{eq:filter_noise_approx} captures the anisotropic noise structures in the map while also accounting for the non-uniform depth coverage due to the scanning strategy, which principally manifests as stripiness in the maps (see Figure~\ref{fig:maps-to-lightcurve}).\footnote{
  This filtering scheme is implemented in the Pixell Python library with the \texttt{analysis.matched\_filter\_constcorr\_dual()} method.
}

By design, the source is at the centre of each map, so we read the central value of the match-filtered map, $\Delta\widetilde{T}$, to obtain the measured source amplitude, $\Delta T_{\mathrm{src}}\,\Omega_A$. 
Note that the beam solid angle $\Omega_A$ appears here because the matched filter performs a beam deconvolution. 
We then convert this to flux density using the derivative of the Planck function:
\begin{equation}
S_{\nu} = \frac{2 h^2 \nu^4}{k_{\mathrm{B}} c^2 T_{\mathrm{CMB}}^2} \frac{1}{4\,\mathrm{sinh}^2(h\nu/2k_{\mathrm{B}} T_{\mathrm{CMB}})} \Delta T_{\mathrm{src}}\,\Omega_A,
\end{equation}
where $h$ is Planck's constant, $k$ is Boltzmann's constant, $\nu$ is observed frequency and $T_{\mathrm{CMB}} = 2.72548\,\si{\kelvin}$ is the temperature of the CMB \citep{fixen:2009}. 
The uncertainty on $S_{\nu}$ is obtained by reading off the central value of the uncertainty map, $\sigma_{\Delta\widetilde{T}}(\bm{x})$, and converting to flux density in the same way.

\subsection{Light Curves}\label{ssec:light_curves}

Our light curve data products are made per array--frequency using the steps described in the subsections above. 
Rather than excluding maps rejected by the criteria described in Section~\ref{ssec:rejecting_maps}, we run them through the matched filter and include their fluxes in the light curve files, but include a flag to indicate which points we think should be excluded and provide it to the data consumer to decide how to handle these points.

Light curve files include the following columns:
\begin{enumerate}
    \item UNIX time --- The precision is one day; the exact time of the observation is not recorded since when there are multiple observations in a night they are combined into a single flux.
    \item Flux density (mJy)
    \item Flux density uncertainty (mJy) --- This is the uncertainty based on the noise model in the matched filter (see Section~\ref{ssec:matched_filtering}) and does not include uncertainty in the gain calibrations (see Section~\ref{sec:uncertainty}).
    \item Automatic map rejection flag --- False if the map was rejected by the automated criteria (Section~\ref{ssec:rejecting_maps}); true otherwise. We recommend excluding points with a value of False from analysis.
    \item Visual map rejection flag --- False if the map was rejected by a visual inspection; true otherwise. We recommend excluding points with a value of False from analysis.
    \item \Planck-based calibration flag --- True if the final calibration correction using the \Planck power spectrum was applied (see Section~\ref{ssec:maps}); false otherwise. We recommend ignoring this flag, since the correction is small within the error budget, and is not available at all for f150-pa4.
\end{enumerate}

A selection of light curves is shown in Figure~\ref{fig:light_curve}. 

\section{Uncertainty Analysis}
\label{sec:uncertainty}

\begin{table}
  \caption{Summary of uncertainties in light curve data.}
  {\tablefont\begin{tabular}{c|cccc}
  \toprule
  & Map [mJy] & Resp.$^{\rm a}$ & Gain & \Planck \\
  & $\unc{f_{\mathrm{map}}}$ & $\epsilon_R$ & $\epsilon_{\bar{g}}$ & $\epsilon_{\eta}$ \\
  \hline
  f090--PA3 & $27$ & $0.05$ & $0.02$ & $  0.02$ \\
  f090--PA5 & $20$ & $0.02$ & $0.02$ & $0.0008$ \\
  f090--PA6 & $21$ & $0.02$ & $0.02$ & $0.0009$ \\
  \hline
  f150--PA1 & $30$ & $0.06$ & $0.03$ & $  0.02$ \\
  f150--PA2 & $25$ & $0.03$ & $0.03$ & $  0.02$ \\
  f150--PA3 & $47$ & $ 0.1$ & $0.03$ & $  0.03$ \\
  f150--PA4 & $38$ & $0.06$ & $0.03$ & $     0$$^{\rm b}$ \\
  f150--PA5 & $27$ & $0.03$ & $0.03$ & $ 0.001$ \\
  f150--PA6 & $28$ & $0.03$ & $0.03$ & $ 0.001$ \\
  \hline
  f220--PA4 & $70$ & $0.09$ & N/A$^{\rm c}$ & $ 0.006$
\end{tabular}
}
  \begin{tabnote}
    \noindent The symbol $u_z$ denotes the uncertainty of measurement $z$, while $\epsilon_z \equiv u_z / z$ is its fractional uncertainty.\\
    \noindent$^{\rm a}$ The responsivity uncertainties are not normally distributed. Here we give the distribution width for the equivalent normal distribution; see Appendix~\ref{app:uranus_responsivity} for all the parameters of the best-fit skewed distribution of the responsivity uncertatinties. \\
    $^{\rm b}$ f150--PA4 has no \Planck-based calibration. See Appendix~\ref{app:planck_calibration} for details. \\
    $^{\rm c}$ No gain uncertainty estimate is available for f220--PA4, since our method requires comparing the same frequency observed in different arrays. See Appendix~\ref{app:gain_array_comparison}.
  \end{tabnote}
    \label{tab:error_summary}
\end{table}

The flux densities in our light curves have three sources of measurement uncertainty: detector readout noise, detector responsivity uncertainties and gain calibration uncertainties.
Our light curve products include the first of these uncertainties, but in some analyses the other ones may need to be accounted for as well.
Therefore, in this section we provide formalism and numerical values for computing these additional uncertainties.

Based on the calibration procedure detailed in Section~\ref{ssec:maps}, above, we model our light curves as:
\begin{equation}\label{eq:flux_model}
    f_{ai} = (\eta_{ai} + \err{\eta_{ai}})(g_{ai} + \err{g_{ai}})(R_{ai} + \err{R_{ai}})(x_{ai} + \err{x_{ai}}),
\end{equation}
where $f_{ai}$ is the flux density measured by frequency--array $a$ at time index $i$; $x_{ai}$ is the power of the source incident on the focal plane, recorded in raw data acquisition units, with measurement error $\err{x_{ai}}$; $R_{ai}$ is the responsitivity of the array, i.e., the conversion from raw units of power to physical units of power (typically pW), with error $\err{R_{ai}}$;\footnote{In reality, each detector in the array has a slightly different responsivity; here we have accounted for the fact that the array is flat-fielded to correct for these variations before the map-making process, so that we can treat the responsivity as a single effective value. See \citet{aiola/etal:2020} for details.} $g_{ai}$ is the gain, i.e., the conversion from power to flux density, with error $\err{g_{ai}}$; and $\eta_{ai}$ is the further gain correction derived from \Planck with error $\err{\eta_{ai}}$. Expanding Equation~\ref{eq:flux_model}, keeping only linear terms in the error terms, and making other reasonable approximations about the uncertainties, we can write its covariance as \citep[c.f.,][]{hervias-caimapo/etal:2024}:
\begin{eqnarray}
    \mathrm{Cov}(f_{ai}, f_{aj}) &=& \left[\epsilon_{R,a}^2\delta_{ij} + \left(\epsilon_{\eta,a}^2 + \epsilon_{\bar{g}, a}^2\right)\delta_{S_iS_j}\right] f_{ai}f_{aj} + \nonumber\\
    && \unc{f_{\mathrm{map},ai}}^2\delta_{ij},
\end{eqnarray}
where $u_z$ denotes the uncertainty of measurement $z$, $\epsilon_z \equiv \unc{z}/z$ denotes a fractional uncertainty, $S_i$ denotes the season during which observation $i$ was made,  $\delta_{yz}$ is the Kronecker delta symbol. 
The uncertainty $\unc{f_{\mathrm{map}, ai}} \equiv \eta_{ai}g_{ai}R_{ai}\unc{x_{ai}}$ can be interpreted as the flux uncertainty due to noise in the matched-filtered map.
The details of this derivation are in Appendix~\ref{app:covariance}, but briefly: We have assumed that the fractional errors in the responsivity are independent and are drawn from a normal distribution $\epsilon_{R,a}$ for each array--frequency. 
In reality, the assumption of the independence and normally distributed responsivity noise is only approximately correct, as discussed in Section~\ref{ssec:responsivity_err}, but for many analyses should be sufficient. 
For the gain and \Planck-based corrections, we have made use of the fact that they are determined per-season and therefore are fully covariant within a single season but independent from season to season. 
For the gain uncertainty, we consider only the dominant source of uncertainty, namely $\unc{\bar{g}}$ (i.e., the uncertainty of the PWV scaling parameter $\tau_a$ is ignored; see Equation~\ref{eq:gain_model}). 
Finally, for each of the \Planck-based correction and the gain we assume that their fractional errors are drawn from Gaussian distributions with widths $\epsilon_{\eta,a}$ and $\epsilon_{\bar{g},a}$, respectively.

Our light curve data products explicitly include the map noise uncertainty, $\unc{f_{\mathrm{map}, ai}}$, but for bright point sources other uncertainties can dominate. 
Table~\ref{tab:error_summary} summarises the uncertainty budget, which is described in more detail in Sections~\ref{ssec:map_noise_uncertainty}--\ref{ssec:planck_uncertainty}, below. 
The map-noise terms reported in the table, $\unc{f_{\mathrm{map}}}$, are the median values across all measurements and are provided here so that the different array noise properties can be compared; in practice, users should use the per-flux-measurement uncertainties included in the data files. 
On the other hand, the estimates of the responsivity, gain and the \Planck correction uncertainties that are listed in table ($\epsilon_R$, $\epsilon_{\bar{g}}$ and $\epsilon_{\eta}$, respectively) can be used directly, as per Equation~\ref{eq:flux_covariance}, if an estimate of the noise covariance is required. 
We note that for the dimmer sources in our catalogue ($f \sim 500\,\si{\milli\jansky}$), the uncertainty coming from the responsivity is comparable in magnitude to the map uncertainty: e.g., for f090--PA3, $(500\,\si{\milli\jansky})\times\epsilon_{\mathrm{R}} \approx 25\,\si{\milli\jansky}$, which is similar to the median $\unc{f_{\mathrm{map}}} = 27\,\si{\milli\jansky}$. 
For our brightest sources ($f \sim 10\,\si{\jansky}$), the responsivity uncertainty dominates.

Our uncertainty analysis does not necessarily capture systematic errors in the light curves. 
For example, the prominent and rapid drop in the flux density of ACT-S~J0854.8+2006 (OJ~+287) between approximately MJD 57377 and 57395 (2015 December 21 -- 2016 January 8; see panel (c) of Figure~\ref{fig:light_curve}) coincides with similar drops in other light curves at the same time, indicating that there was a systematic calibration error during that period. 
Since our cross-calibration analysis with ALMA finds excellent consistency between the light curves from the two observatories (Section~\ref{sec:alma_crosscorr}, below), systematic mis-calibrations must not affect large fractions of our data. 
Further cross-checks, beyond the scope of this paper, are possible and may be worthwhile for any detailed scientific analysis using our data.

The following sections provide details on the sources of uncertainty listed in Table~\ref{tab:error_summary}.

\subsection{Map Noise Uncertainty ($\unc{f_{\mathrm{map}, ai}}$)}\label{ssec:map_noise_uncertainty}

\begin{figure}
    \centering
    {\footnotesize\sffamily
\begingroup
  \makeatletter
  \providecommand\color[2][]{%
    \GenericError{(gnuplot) \space\space\space\@spaces}{%
      Package color not loaded in conjunction with
      terminal option `colourtext'%
    }{See the gnuplot documentation for explanation.%
    }{Either use 'blacktext' in gnuplot or load the package
      color.sty in LaTeX.}%
    \renewcommand\color[2][]{}%
  }%
  \providecommand\includegraphics[2][]{%
    \GenericError{(gnuplot) \space\space\space\@spaces}{%
      Package graphicx or graphics not loaded%
    }{See the gnuplot documentation for explanation.%
    }{The gnuplot epslatex terminal needs graphicx.sty or graphics.sty.}%
    \renewcommand\includegraphics[2][]{}%
  }%
  \providecommand\rotatebox[2]{#2}%
  \@ifundefined{ifGPcolor}{%
    \newif\ifGPcolor
    \GPcolortrue
  }{}%
  \@ifundefined{ifGPblacktext}{%
    \newif\ifGPblacktext
    \GPblacktexttrue
  }{}%
  \let\gplgaddtomacro\g@addto@macro
  \gdef\gplbacktext{}%
  \gdef\gplfronttext{}%
  \makeatother
  \ifGPblacktext
    \def\colorrgb#1{}%
    \def\colorgray#1{}%
  \else
    \ifGPcolor
      \def\colorrgb#1{\color[rgb]{#1}}%
      \def\colorgray#1{\color[gray]{#1}}%
      \expandafter\def\csname LTw\endcsname{\color{white}}%
      \expandafter\def\csname LTb\endcsname{\color{black}}%
      \expandafter\def\csname LTa\endcsname{\color{black}}%
      \expandafter\def\csname LT0\endcsname{\color[rgb]{1,0,0}}%
      \expandafter\def\csname LT1\endcsname{\color[rgb]{0,1,0}}%
      \expandafter\def\csname LT2\endcsname{\color[rgb]{0,0,1}}%
      \expandafter\def\csname LT3\endcsname{\color[rgb]{1,0,1}}%
      \expandafter\def\csname LT4\endcsname{\color[rgb]{0,1,1}}%
      \expandafter\def\csname LT5\endcsname{\color[rgb]{1,1,0}}%
      \expandafter\def\csname LT6\endcsname{\color[rgb]{0,0,0}}%
      \expandafter\def\csname LT7\endcsname{\color[rgb]{1,0.3,0}}%
      \expandafter\def\csname LT8\endcsname{\color[rgb]{0.5,0.5,0.5}}%
    \else
      \def\colorrgb#1{\color{black}}%
      \def\colorgray#1{\color[gray]{#1}}%
      \expandafter\def\csname LTw\endcsname{\color{white}}%
      \expandafter\def\csname LTb\endcsname{\color{black}}%
      \expandafter\def\csname LTa\endcsname{\color{black}}%
      \expandafter\def\csname LT0\endcsname{\color{black}}%
      \expandafter\def\csname LT1\endcsname{\color{black}}%
      \expandafter\def\csname LT2\endcsname{\color{black}}%
      \expandafter\def\csname LT3\endcsname{\color{black}}%
      \expandafter\def\csname LT4\endcsname{\color{black}}%
      \expandafter\def\csname LT5\endcsname{\color{black}}%
      \expandafter\def\csname LT6\endcsname{\color{black}}%
      \expandafter\def\csname LT7\endcsname{\color{black}}%
      \expandafter\def\csname LT8\endcsname{\color{black}}%
    \fi
  \fi
    \setlength{\unitlength}{0.0500bp}%
    \ifx\gptboxheight\undefined%
      \newlength{\gptboxheight}%
      \newlength{\gptboxwidth}%
      \newsavebox{\gptboxtext}%
    \fi%
    \setlength{\fboxrule}{0.5pt}%
    \setlength{\fboxsep}{1pt}%
    \definecolor{tbcol}{rgb}{1,1,1}%
\begin{picture}(5040.00,4680.00)%
    \gplgaddtomacro\gplbacktext{%
      \csname LTb\endcsname
      \put(491,3144){\makebox(0,0){\strut{}}}%
      \csname LTb\endcsname
      \put(1167,3144){\makebox(0,0){\strut{}}}%
      \csname LTb\endcsname
      \put(1843,3144){\makebox(0,0){\strut{}}}%
      \csname LTb\endcsname
      \put(2520,3144){\makebox(0,0){\strut{}}}%
      \csname LTb\endcsname
      \put(3196,3144){\makebox(0,0){\strut{}}}%
      \csname LTb\endcsname
      \put(3872,3144){\makebox(0,0){\strut{}}}%
      \csname LTb\endcsname
      \put(4548,3144){\makebox(0,0){\strut{}}}%
    }%
    \gplgaddtomacro\gplfronttext{%
      \csname LTb\endcsname
      \put(3317,4444){\makebox(0,0)[r]{\strut{}PA1}}%
      \csname LTb\endcsname
      \put(3317,4204){\makebox(0,0)[r]{\strut{}PA2}}%
      \csname LTb\endcsname
      \put(3317,3964){\makebox(0,0)[r]{\strut{}PA3}}%
      \csname LTb\endcsname
      \put(4118,4444){\makebox(0,0)[r]{\strut{}PA4}}%
      \csname LTb\endcsname
      \put(4118,4204){\makebox(0,0)[r]{\strut{}PA5}}%
      \csname LTb\endcsname
      \put(4118,3964){\makebox(0,0)[r]{\strut{}PA6}}%
      \csname LTb\endcsname
      \put(195,3991){\rotatebox{-270.00}{\makebox(0,0){\strut{} }}}%
      \csname LTb\endcsname
      \put(2604,3012){\makebox(0,0){\strut{}}}%
      \csname LTb\endcsname
      \put(2604,4444){\makebox(0,0){\strut{}f090}}%
    }%
    \gplgaddtomacro\gplbacktext{%
      \csname LTb\endcsname
      \put(491,1808){\makebox(0,0){\strut{}}}%
      \csname LTb\endcsname
      \put(1167,1808){\makebox(0,0){\strut{}}}%
      \csname LTb\endcsname
      \put(1843,1808){\makebox(0,0){\strut{}}}%
      \csname LTb\endcsname
      \put(2520,1808){\makebox(0,0){\strut{}}}%
      \csname LTb\endcsname
      \put(3196,1808){\makebox(0,0){\strut{}}}%
      \csname LTb\endcsname
      \put(3872,1808){\makebox(0,0){\strut{}}}%
      \csname LTb\endcsname
      \put(4548,1808){\makebox(0,0){\strut{}}}%
    }%
    \gplgaddtomacro\gplfronttext{%
      \csname LTb\endcsname
      \put(195,2655){\rotatebox{-270.00}{\makebox(0,0){\strut{}Normalised Count}}}%
      \csname LTb\endcsname
      \put(2604,1676){\makebox(0,0){\strut{}}}%
      \csname LTb\endcsname
      \put(2604,3084){\makebox(0,0){\strut{}f150}}%
    }%
    \gplgaddtomacro\gplbacktext{%
      \csname LTb\endcsname
      \put(491,347){\makebox(0,0){\strut{}0}}%
      \csname LTb\endcsname
      \put(1167,347){\makebox(0,0){\strut{}20}}%
      \csname LTb\endcsname
      \put(1843,347){\makebox(0,0){\strut{}40}}%
      \csname LTb\endcsname
      \put(2520,347){\makebox(0,0){\strut{}60}}%
      \csname LTb\endcsname
      \put(3196,347){\makebox(0,0){\strut{}80}}%
      \csname LTb\endcsname
      \put(3872,347){\makebox(0,0){\strut{}100}}%
      \csname LTb\endcsname
      \put(4548,347){\makebox(0,0){\strut{}120}}%
    }%
    \gplgaddtomacro\gplfronttext{%
      \csname LTb\endcsname
      \put(195,1257){\rotatebox{-270.00}{\makebox(0,0){\strut{} }}}%
      \csname LTb\endcsname
      \put(2604,167){\makebox(0,0){\strut{}Map Flux Uncertainty, $\err{f_{\mathrm{map}, i}}$ (mJy)}}%
      \csname LTb\endcsname
      \put(2604,1748){\makebox(0,0){\strut{}f220}}%
    }%
    \gplbacktext
    \put(0,0){\includegraphics[width={252.00bp},height={234.00bp}]{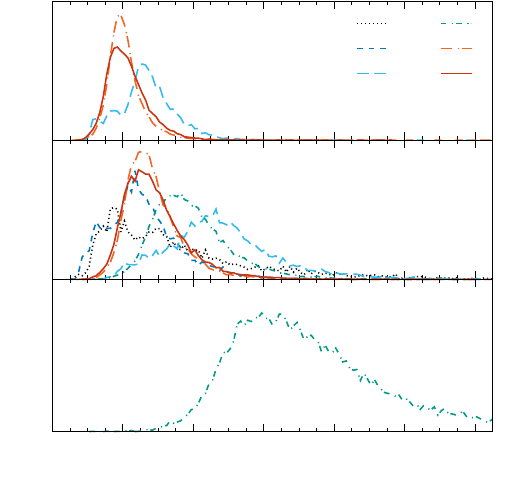}}%
    \gplfronttext
  \end{picture}%
\endgroup
}
    \caption{Histograms of map noise uncertainty, $\unc{f_{\mathrm{map}, ai}}$, in mJy. Colours denote detector arrays, with the top panel displaying f090, middle f150 and bottom f220.}
    \label{fig:map_err}
\end{figure}

Figure~\ref{fig:map_err} shows the distributions of the uncertainty in the matched-filtered maps, $\unc{f_{\mathrm{map}, ai}}$ (Equation~\ref{eq:flux_model}), for each frequency--array pair, taken from all the light curves. 
The least noisy arrays are clearly PA5 and PA6; the earlier arrays PA1 and PA2 are often comparable in quality to PA5 and PA6, but have many more noisy measurements. 
PA3 and PA4 are the noisiest. 
The precise shapes of the distribution depend on the scanning pattern, which determines the exposure time per-observation, as well as the observing conditions via the amount of PWV, since elevated emission from atmospheric water vapour increases the average power loading on the detectors, which increases their noise. 
In Table~\ref{tab:error_summary} we report the medians of these distributions.

\subsection{Responsivity Uncertainty ($\epsilon_R$)}\label{ssec:responsivity_err}

\begin{figure}
    \centering
    {\footnotesize\sffamily
\begingroup
  \makeatletter
  \providecommand\color[2][]{%
    \GenericError{(gnuplot) \space\space\space\@spaces}{%
      Package color not loaded in conjunction with
      terminal option `colourtext'%
    }{See the gnuplot documentation for explanation.%
    }{Either use 'blacktext' in gnuplot or load the package
      color.sty in LaTeX.}%
    \renewcommand\color[2][]{}%
  }%
  \providecommand\includegraphics[2][]{%
    \GenericError{(gnuplot) \space\space\space\@spaces}{%
      Package graphicx or graphics not loaded%
    }{See the gnuplot documentation for explanation.%
    }{The gnuplot epslatex terminal needs graphicx.sty or graphics.sty.}%
    \renewcommand\includegraphics[2][]{}%
  }%
  \providecommand\rotatebox[2]{#2}%
  \@ifundefined{ifGPcolor}{%
    \newif\ifGPcolor
    \GPcolortrue
  }{}%
  \@ifundefined{ifGPblacktext}{%
    \newif\ifGPblacktext
    \GPblacktexttrue
  }{}%
  \let\gplgaddtomacro\g@addto@macro
  \gdef\gplbacktext{}%
  \gdef\gplfronttext{}%
  \makeatother
  \ifGPblacktext
    \def\colorrgb#1{}%
    \def\colorgray#1{}%
  \else
    \ifGPcolor
      \def\colorrgb#1{\color[rgb]{#1}}%
      \def\colorgray#1{\color[gray]{#1}}%
      \expandafter\def\csname LTw\endcsname{\color{white}}%
      \expandafter\def\csname LTb\endcsname{\color{black}}%
      \expandafter\def\csname LTa\endcsname{\color{black}}%
      \expandafter\def\csname LT0\endcsname{\color[rgb]{1,0,0}}%
      \expandafter\def\csname LT1\endcsname{\color[rgb]{0,1,0}}%
      \expandafter\def\csname LT2\endcsname{\color[rgb]{0,0,1}}%
      \expandafter\def\csname LT3\endcsname{\color[rgb]{1,0,1}}%
      \expandafter\def\csname LT4\endcsname{\color[rgb]{0,1,1}}%
      \expandafter\def\csname LT5\endcsname{\color[rgb]{1,1,0}}%
      \expandafter\def\csname LT6\endcsname{\color[rgb]{0,0,0}}%
      \expandafter\def\csname LT7\endcsname{\color[rgb]{1,0.3,0}}%
      \expandafter\def\csname LT8\endcsname{\color[rgb]{0.5,0.5,0.5}}%
    \else
      \def\colorrgb#1{\color{black}}%
      \def\colorgray#1{\color[gray]{#1}}%
      \expandafter\def\csname LTw\endcsname{\color{white}}%
      \expandafter\def\csname LTb\endcsname{\color{black}}%
      \expandafter\def\csname LTa\endcsname{\color{black}}%
      \expandafter\def\csname LT0\endcsname{\color{black}}%
      \expandafter\def\csname LT1\endcsname{\color{black}}%
      \expandafter\def\csname LT2\endcsname{\color{black}}%
      \expandafter\def\csname LT3\endcsname{\color{black}}%
      \expandafter\def\csname LT4\endcsname{\color{black}}%
      \expandafter\def\csname LT5\endcsname{\color{black}}%
      \expandafter\def\csname LT6\endcsname{\color{black}}%
      \expandafter\def\csname LT7\endcsname{\color{black}}%
      \expandafter\def\csname LT8\endcsname{\color{black}}%
    \fi
  \fi
    \setlength{\unitlength}{0.0500bp}%
    \ifx\gptboxheight\undefined%
      \newlength{\gptboxheight}%
      \newlength{\gptboxwidth}%
      \newsavebox{\gptboxtext}%
    \fi%
    \setlength{\fboxrule}{0.5pt}%
    \setlength{\fboxsep}{1pt}%
    \definecolor{tbcol}{rgb}{1,1,1}%
\begin{picture}(5040.00,3600.00)%
    \gplgaddtomacro\gplbacktext{%
      \csname LTb\endcsname
      \put(894,2169){\makebox(0,0)[r]{\strut{} 8000}}%
      \csname LTb\endcsname
      \put(894,2785){\makebox(0,0)[r]{\strut{} 9000}}%
      \csname LTb\endcsname
      \put(1620,3460){\makebox(0,0){\strut{}2018}}%
      \csname LTb\endcsname
      \put(2335,3460){\makebox(0,0){\strut{}2019}}%
      \csname LTb\endcsname
      \put(3050,3460){\makebox(0,0){\strut{}2020}}%
      \csname LTb\endcsname
      \put(3767,3460){\makebox(0,0){\strut{}2021}}%
      \csname LTb\endcsname
      \put(4482,3460){\makebox(0,0){\strut{}2022}}%
    }%
    \gplgaddtomacro\gplfronttext{%
      \csname LTb\endcsname
      \put(195,1881){\rotatebox{-270.00}{\makebox(0,0){\strut{}Flux (mJy)}}}%
      \csname LTb\endcsname
      \put(2856,1789){\makebox(0,0){\strut{}}}%
      \csname LTb\endcsname
      \put(4366,3160){\makebox(0,0){\strut{}95\,GHz}}%
    }%
    \gplgaddtomacro\gplbacktext{%
      \csname LTb\endcsname
      \put(894,941){\makebox(0,0)[r]{\strut{}16000}}%
      \csname LTb\endcsname
      \put(894,1413){\makebox(0,0)[r]{\strut{}18000}}%
      \csname LTb\endcsname
      \put(1386,407){\makebox(0,0){\strut{}58000}}%
      \csname LTb\endcsname
      \put(2366,407){\makebox(0,0){\strut{}58500}}%
      \csname LTb\endcsname
      \put(3346,407){\makebox(0,0){\strut{}59000}}%
      \csname LTb\endcsname
      \put(4325,407){\makebox(0,0){\strut{}59500}}%
    }%
    \gplgaddtomacro\gplfronttext{%
      \csname LTb\endcsname
      \put(195,505){\rotatebox{-270.00}{\makebox(0,0){\strut{} }}}%
      \csname LTb\endcsname
      \put(2856,167){\makebox(0,0){\strut{}MJD}}%
      \csname LTb\endcsname
      \put(4366,1681){\makebox(0,0){\strut{}147\,GHz}}%
    }%
    \gplbacktext
    \put(0,0){\includegraphics[width={252.00bp},height={180.00bp}]{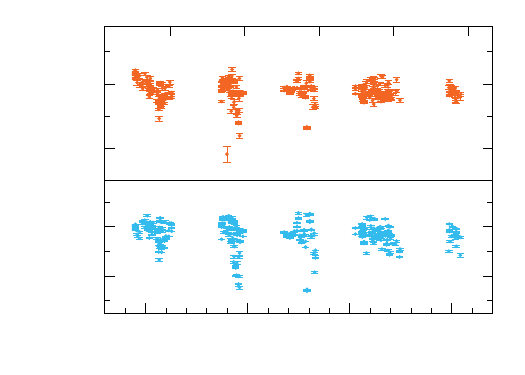}}%
    \gplfronttext
  \end{picture}%
\endgroup

\begingroup
  \makeatletter
  \providecommand\color[2][]{%
    \GenericError{(gnuplot) \space\space\space\@spaces}{%
      Package color not loaded in conjunction with
      terminal option `colourtext'%
    }{See the gnuplot documentation for explanation.%
    }{Either use 'blacktext' in gnuplot or load the package
      color.sty in LaTeX.}%
    \renewcommand\color[2][]{}%
  }%
  \providecommand\includegraphics[2][]{%
    \GenericError{(gnuplot) \space\space\space\@spaces}{%
      Package graphicx or graphics not loaded%
    }{See the gnuplot documentation for explanation.%
    }{The gnuplot epslatex terminal needs graphicx.sty or graphics.sty.}%
    \renewcommand\includegraphics[2][]{}%
  }%
  \providecommand\rotatebox[2]{#2}%
  \@ifundefined{ifGPcolor}{%
    \newif\ifGPcolor
    \GPcolortrue
  }{}%
  \@ifundefined{ifGPblacktext}{%
    \newif\ifGPblacktext
    \GPblacktexttrue
  }{}%
  \let\gplgaddtomacro\g@addto@macro
  \gdef\gplbacktext{}%
  \gdef\gplfronttext{}%
  \makeatother
  \ifGPblacktext
    \def\colorrgb#1{}%
    \def\colorgray#1{}%
  \else
    \ifGPcolor
      \def\colorrgb#1{\color[rgb]{#1}}%
      \def\colorgray#1{\color[gray]{#1}}%
      \expandafter\def\csname LTw\endcsname{\color{white}}%
      \expandafter\def\csname LTb\endcsname{\color{black}}%
      \expandafter\def\csname LTa\endcsname{\color{black}}%
      \expandafter\def\csname LT0\endcsname{\color[rgb]{1,0,0}}%
      \expandafter\def\csname LT1\endcsname{\color[rgb]{0,1,0}}%
      \expandafter\def\csname LT2\endcsname{\color[rgb]{0,0,1}}%
      \expandafter\def\csname LT3\endcsname{\color[rgb]{1,0,1}}%
      \expandafter\def\csname LT4\endcsname{\color[rgb]{0,1,1}}%
      \expandafter\def\csname LT5\endcsname{\color[rgb]{1,1,0}}%
      \expandafter\def\csname LT6\endcsname{\color[rgb]{0,0,0}}%
      \expandafter\def\csname LT7\endcsname{\color[rgb]{1,0.3,0}}%
      \expandafter\def\csname LT8\endcsname{\color[rgb]{0.5,0.5,0.5}}%
    \else
      \def\colorrgb#1{\color{black}}%
      \def\colorgray#1{\color[gray]{#1}}%
      \expandafter\def\csname LTw\endcsname{\color{white}}%
      \expandafter\def\csname LTb\endcsname{\color{black}}%
      \expandafter\def\csname LTa\endcsname{\color{black}}%
      \expandafter\def\csname LT0\endcsname{\color{black}}%
      \expandafter\def\csname LT1\endcsname{\color{black}}%
      \expandafter\def\csname LT2\endcsname{\color{black}}%
      \expandafter\def\csname LT3\endcsname{\color{black}}%
      \expandafter\def\csname LT4\endcsname{\color{black}}%
      \expandafter\def\csname LT5\endcsname{\color{black}}%
      \expandafter\def\csname LT6\endcsname{\color{black}}%
      \expandafter\def\csname LT7\endcsname{\color{black}}%
      \expandafter\def\csname LT8\endcsname{\color{black}}%
    \fi
  \fi
    \setlength{\unitlength}{0.0500bp}%
    \ifx\gptboxheight\undefined%
      \newlength{\gptboxheight}%
      \newlength{\gptboxwidth}%
      \newsavebox{\gptboxtext}%
    \fi%
    \setlength{\fboxrule}{0.5pt}%
    \setlength{\fboxsep}{1pt}%
    \definecolor{tbcol}{rgb}{1,1,1}%
\begin{picture}(5040.00,3600.00)%
    \gplgaddtomacro\gplbacktext{%
      \csname LTb\endcsname
      \put(592,587){\makebox(0,0)[r]{\strut{}0}}%
      \csname LTb\endcsname
      \put(592,1385){\makebox(0,0)[r]{\strut{}20}}%
      \csname LTb\endcsname
      \put(592,2183){\makebox(0,0)[r]{\strut{}40}}%
      \csname LTb\endcsname
      \put(592,2980){\makebox(0,0)[r]{\strut{}60}}%
      \csname LTb\endcsname
      \put(965,407){\makebox(0,0){\strut{}0.9}}%
      \csname LTb\endcsname
      \put(1419,407){\makebox(0,0){\strut{}0.95}}%
      \csname LTb\endcsname
      \put(1873,407){\makebox(0,0){\strut{}1}}%
      \csname LTb\endcsname
      \put(2328,407){\makebox(0,0){\strut{}1.05}}%
    }%
    \gplgaddtomacro\gplfronttext{%
      \csname LTb\endcsname
      \put(195,1903){\rotatebox{-270.00}{\makebox(0,0){\strut{}Count}}}%
      \csname LTb\endcsname
      \put(1601,167){\makebox(0,0){\strut{} }}%
      \csname LTb\endcsname
      \put(1601,3400){\makebox(0,0){\strut{}95\,GHz}}%
    }%
    \gplgaddtomacro\gplbacktext{%
      \csname LTb\endcsname
      \put(2409,587){\makebox(0,0)[r]{\strut{}}}%
      \csname LTb\endcsname
      \put(2409,1385){\makebox(0,0)[r]{\strut{}}}%
      \csname LTb\endcsname
      \put(2409,2183){\makebox(0,0)[r]{\strut{}}}%
      \csname LTb\endcsname
      \put(2409,2980){\makebox(0,0)[r]{\strut{}}}%
      \csname LTb\endcsname
      \put(2841,407){\makebox(0,0){\strut{}0.9}}%
      \csname LTb\endcsname
      \put(3393,407){\makebox(0,0){\strut{}0.95}}%
      \csname LTb\endcsname
      \put(3945,407){\makebox(0,0){\strut{}1}}%
      \csname LTb\endcsname
      \put(4497,407){\makebox(0,0){\strut{}1.05}}%
    }%
    \gplgaddtomacro\gplfronttext{%
      \csname LTb\endcsname
      \put(2333,1903){\rotatebox{-270.00}{\makebox(0,0){\strut{}}}}%
      \csname LTb\endcsname
      \put(2606,167){\makebox(0,0){\strut{}Mean-Normalised Flux}}%
      \csname LTb\endcsname
      \put(3613,3400){\makebox(0,0){\strut{}147\,GHz}}%
    }%
    \gplbacktext
    \put(0,0){\includegraphics[width={252.00bp},height={180.00bp}]{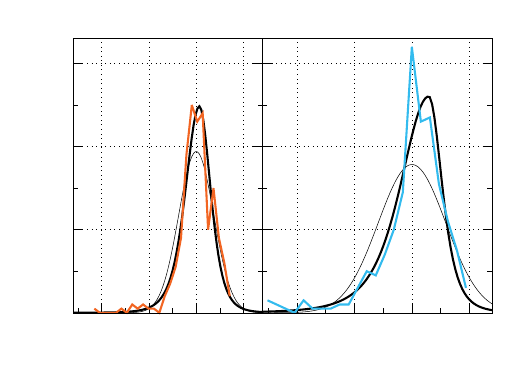}}%
    \gplfronttext
  \end{picture}%
\endgroup
}
    \caption{\textit{Top:} Light curves of Uranus observations by PA5, normalised to an effective distance of 19\,AU to account for the varying Earth--Uranus distance. 
    \textit{Bottom:} Histograms of the Uranus fluxes from PA5, normalised by the mean flux of the light curve. 
    The thick, continuous black line is the best-fitting Hansen skewed $t$ distribution, and the thin black line is the best-fitting normal distribution.
    The widths of these distributions are used for our estimates of the responsivity uncertainty, $\epsilon_R$, listed in Table~\ref{tab:error_summary}, as described in detail in Appendix~\ref{app:uranus_responsivity}.
    }
    \label{fig:uranus_lightcurve}
\end{figure}

The uncertainty of the responsivity calibration can be estimated from the scatter in measurements of a source with an intrinsically constant flux density. 
The only such sources in the ACT data bright enough to provide sufficient SNR are Uranus and the planetary nebulae \nebulaone and \nebulatwo. 
Thermally-emitting, dusty galaxies are also constant sources, but none provides enough SNR.\footnote{As found by \citet{datta/etal:2019} and \citet{vargas/etal:2026}, extragalactic thermal sources are all $\lesssim 50$\,mJy at 150\,GHz.} 
Uranus is about an order of magnitude brighter than the planetary nebulae, so we use it as the primary calibrator for determining $\epsilon_R$, following a similar procedure as \citet{hervias-caimapo/etal:2024}, though we also analyse \nebulaone for comparison.
We produce light curves of Uranus for each frequency--pair array using a map-maker appropriate for bright planets, as described in Appendix~\ref{app:uranus_responsivity}.
Each point in the light curves been normalised by the squared Uranus--Earth distance to an effective distance of 19\,AU to remove the approximately annual modulation of the brightness.
The top panel of Figure~\ref{fig:uranus_lightcurve} shows the light curves of Uranus from PA5, where it is evident that the scatter in the measurements is significantly larger than the error bars on the points, indicating that the error in the responsivity calibrations dominates the error budget. 
The bottom panel of the figure shows the flux distribution normalised by the mean flux, which we use to estimate $\epsilon_R$.

In all of the frequency--arrays, the distribution is measurably non-normal and in most cases skews to lower fluxes; these properties are evident in Figure~\ref{fig:uranus_lightcurve}. 
We consequently fit the skewed Student's $t$ distribution from \citet{hansen/etal:1994} to the data from each frequency--array, the full form of which we provide in Appendix~\ref{app:uranus_responsivity}. 
In addition to a mean, $\mu_s$, and a width, $\sigma_s$, the distribution is parameterised by $\eta_s$ and $\nu_s$, characterising the strength of the tails and the degree of asymmetry (or skewness), respectively. 
For $\nu_s = 0$, it reduces to the Student's $t$ distribution, and if, additionally, $\eta_s\rightarrow\infty$, it reduces to a normal distribution.
This distribution is convenient because the width, $\sigma_s$, is essentially the same as the width of the best-fitting normal width, $\sigma_n$ (see Appendix~\ref{app:uranus_responsivity}). 
Therefore, unless the light curve uncertainties need to be modelled with particular care, one can approximate the responsivity errors as normally distributed with width $\sigma_s$, at the cost of not fully accounting for outliers in the tail of the distribution.

Table~\ref{tab:error_summary} lists the best-fitting distribution width for each frequency--array under the $\epsilon_R$ column; we provide the best-fitting values for $\eta_s$ and $\nu_s$, estimates of the uncertainty of all the distribution parameters and comparisons to fits of the normal distribution in Appendix~\ref{app:uranus_responsivity}.
In the same Appendix, we also show uncertainty results from the planetary nebula \nebulaone.
The responsivity uncertainties $\epsilon_R$ show a similar trend to the median map noise uncertainties: PA2, PA5 and PA6 are the best-behaved, and PA3 and PA4 have the largest responsivity noise.

\subsection{Gain Calibration ($\unc{\bar{g}}$)}\label{ssec:gain_uncertainty}

Naively, one would expect that the gain uncertainty must be much smaller than that of the responsivity: the gain is essentially determined by averaging over many Uranus measurements, each of which has a measurement error determined by the map noise uncertainty and the responsivity uncertainty, and the error on a mean with $N$ measurements is ${\sim}\sqrt{N}$ times smaller than the error on the individual points. 
In reality, this is not the case because uncertainties in the frequency passband and the beam shape also affect the gain, so a precise determination of a gain from the Uranus observations does not mean that the gain has commensurate accuracy.

To estimate the gain error, we compared measurements of the same AGN at the same nominal frequency by different detector arrays. 
After colour correcting for the measured band centres, we see few-percent discrepancies which we attribute to gain uncertainty. 
Details of this analysis are in Appendix~\ref{app:gain_array_comparison}. 
This technique is limited by the available array-frequency combinations. 
The f220 channel is only available in PA4 so it is not possible to estimate its gain uncertainty; similarly f090-PA3 never overlapped with f090-PA5 and f090-PA6, so its gain uncertainty can only be inferred by assuming it is similar to f090-PA5 and f090-PA6. 
Therefore, the results shown in Table~\ref{tab:error_summary} are only approximate. 
Our cross-correlation with ALMA (Section~\ref{sec:alma_crosscorr}) provides similar information, but only in the f090 channels are there sufficient overlap in observations between ACT and ALMA to obtain a reasonable precision. 
In this case, the inferred uncertainty is consistent with our internal cross-calibration.

\subsection{\Planck-Based Gain Correction ($\unc{\eta}$)}\label{ssec:planck_uncertainty}

The uncertainties on absolute calibration determined at the power spectrum level from the cross-correlation of ACT and \Planck maps are taken from previous work done for the ACT DR4 \citep{choi/etal:2020} and DR6 \citep{louis/etal:2025} releases. 
In the case of DR4, which used PA1--3, the calibrations were applied to the publicly released maps, but the actual values have never been published, so we include them in Table~\ref{tab:planck_calibration} for reference. 
The DR4 survey consisted of several sky regions (see Section~\ref{sec:data}), and a different \Planck-based gain calibration factor was calculated for each frequency--array combination, each region and each season of observation.
These are all listed in Table~\ref{tab:planck_calibration}, and in Table~\ref{tab:error_summary} we give the mean value of $\unc{\eta}/\eta$ from all regions and all seasons for each frequency--array combination. 
Although individual values of $\unc{\eta}$ could be used from Table~\ref{tab:planck_calibration} depending on the sky region of the AGN and the season in which it was observed, in practice the uncertainty based on \Planck is subdominant to other sources of uncertainty, so we list the per-array-frequency averages in Table~\ref{tab:error_summary}.

\section{ALMA Cross-Calibration}\label{sec:alma_crosscorr}
The absolute calibration of the ACT flux measurements can be externally validated by comparing with measurements from the ALMA Calibrator Source Catalogue,\footnote{Accessed from \url{https://almascience.nrao.edu/alma-data/calibrator-catalogue}} a database of measurements of calibrator sources, mostly bright quasars, that are observed semi-regularly. 
Because of the mismatch in angular resolution between the ACT and ALMA VLBI modes, only objects labelled `point-sources' by ALMA are included in our crossmatch.
Although ALMA has much higher instantaneous sensitivity than ACT, absolute flux uncertainties in ALMA measurements are limited by uncertainty in the thermal modelling of Uranus which is at the level of 5\% \citep{Cortes2025ALMAHandbook}.
A similar cross-calibration was performed in \citet{farren/etal:2021} by comparing catalogued point source fluxes between ACT, Planck, and ALMA (Band 3) determining that these three instruments are consistent to within $\sim$2\%. 
In our case, with the $\sim$daily cadence of our light curves of bright blazars, we can cross-calibrate with ALMA on a similar timescale and greatly reduce the scatter induced by source variability.

Of the 205 ACT sources, 184 have ALMA calibrator counterparts. 
For each of these, we search for ALMA observations made within specified time windows, defined below, of ACT observations.
Matched observations are then colour-corrected to the ALMA band centre using the median spectral index, $-0.53$, as calculated from ALMA Band 3 observations with simultaneous 91.5~GHz and 103.5~GHz measurements.

\begin{figure}
\includegraphics[width=\columnwidth]{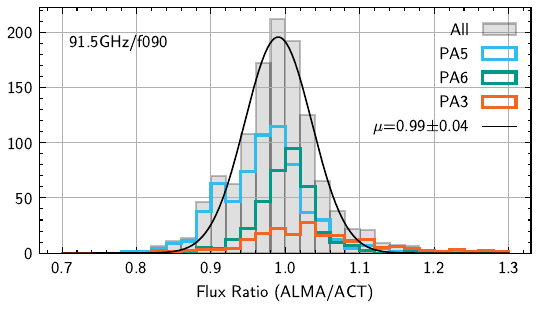}
\caption{
Histograms of the ratio of ALMA 91.5~GHz flux to ACT f090 flux from observations on the same day. 
The ACT data have been colour-corrected to the ALMA band-centre assuming a spectral index of $-0.53$ (the median of the ALMA band 3 measurements). 
The black line indicates a best-fit Gaussian to the overall distribution.
}

\label{fig:almacal}

\end{figure}

ALMA Band 3 observations are the most numerous, and many of the calibrator sources have good temporal coverage in this band, allowing us to use a time window of 1\,day for comparing ALMA and ACT measurements.
Figure \ref{fig:almacal} shows the ratio of ALMA to ACT fluxes for these measurements, for which ACT has been colour-corrected per array to ALMA Band 3 at 91.5~GHz.
The median ratios of ALMA to ACT flux densities are in good agreement, well within the expected 5\% uncertainty. 
We also observe that individual ACT arrays have measurably different ratios with ALMA, indicating that the ACT calibration has systematic errors of order 2--3\%. 
This is consistent with our direct comparison of measurements between ACT arrays (Section~\ref{ssec:gain_uncertainty} and Appendix~\ref{app:gain_array_comparison}).

Band 6 (233~GHz) and particularly Band 4 (155~GHz) have much sparser coverage and therefore the time window for crossmatching these bands is expanded to 7\,days and 360\,days, respectively, to allow for a statistically informative number of observations to cross-calibrate the ACT f150 and f220 bands.

Table~\ref{tab:alma_calibration} shows the ACT/ALMA flux ratios for $N$ unique observations within $dt$ days given as mean ($\mu$), standard deviation ($\sigma$), and error on the mean (s.e.).
The mean here is calculated by ignoring values outside of 3$\sigma$ from the raw mean and recalculating.

\begin{table}
    \centering
    \caption{Relative flux calibration with ALMA Bands 3, 4, and 6 for individual ACT frequency-array combinations.}
    {\tablefont\begin{tabular}{c|c|c|l}
        \multicolumn{1}{c|}{Freq--Array} & \multicolumn{1}{c|}{$N$} & \multicolumn{1}{c|}{$dt$~[day]} & \multicolumn{1}{c}{$\mu\pm\sigma$~(s.e.)} \\
        \hline
        f090--PA3 & 202 & 1 & 1.03 $\pm$ 0.08 (0.005) \\
        f090--PA5 & 650 & 1 & 0.97 $\pm$ 0.05 (0.002) \\
        f090--PA6 & 363 & 1 & 1.00 $\pm$ 0.04 (0.002) \\
        \hline
        f150--PA4 & 27 & 360 & 1.01 $\pm$ 0.11 (0.02)       \\
        f150--PA5 & 147 & 360 & 1.01 $\pm$ 0.32 (0.03) \\
        f150--PA6 & 8 & 360 & 1.01 $\pm$ 0.16 (0.06) \\
        \hline
        f220--PA4 & 362 & 7  & 0.94 $\pm$ 0.14 (0.01) \\
    \end{tabular}}
    \label{tab:alma_calibration}
\end{table}

\section{Variability Analysis}\label{sec:data_analysis}

In this section we provide a basic analysis of the variability properties of the AGN population in our sample: first, we present three different measurements of the variability (Section~\ref{ssec:variability_measurements}). Then, we compare these measurement types (Section~\ref{ssec:variability_comparison}), discuss their physical implications (Section~\ref{ssec:variability_interpretation}), and investigate how they correlate with AGN type (Section~\ref{ssec:blazar_types}).

\subsection{Variability Measurements}\label{ssec:variability_measurements}

We characterise the variability of our dataset with three metrics: (1) the \textit{variability index}, which measures variability of light curves on all time scales, (2) the \textit{maximum variation}, which is sensitive to the overall range of the light curve, and (3) the \textit{structure function}, which can probe the spectrum of variability and whether there are critical time scales.

For the variability analysis, we construct one light curve per source per frequency band by averaging measurements from different arrays at identical timestamps, using an unweighted arithmetic mean and adding the propagated measurement uncertainty and inter-array scatter in quadrature, while retaining measurements at non-overlapping timestamps.

\subsubsection{Variability Index and Maximum Variation}\label{ssec:var_ind_max_var}

The debiased variability index, $V_\mathrm{rms}$---which we refer to simply as the variability index for brevity---is a measure of the rms of the light curve that is corrected against bias from measurement uncertainties \citep[e.g.,][]{barvainis/etal:2005,sadler/etal:2006}. 
In the following, we use the specific definition of $V_\mathrm{rms}$ presented by \citet{Chen_2013} that is appropriate for small sample sizes and non-uniform uncertainties. 
Consider the chi-squared value of the light curve with respect to a constant flux density:
\begin{equation}
    \chi^2=\sum_i^N\frac{(f_i - \langle f \rangle_w)^2}{\sigma_{f,i}^2},
\end{equation}
where $f_i$ and $N$ are the flux densities and length, respectively, of the light curve. The uncertainties, $\sigma_{f,i}$, are the map-noise uncertainty ($df_{\mathrm{map}, i}$) and responsivity uncertainty ($\epsilon_R f_i$) added in quadrature, since these are the sources of uncertainty that vary on short time scales (whereas the gain uncertainties are stable on long time scales; see Section~\ref{sec:uncertainty}).  $\langle f \rangle_w$ is the weighted mean of the flux densities:
\begin{equation}
    \langle f \rangle_w=\frac{\sum_i f_i/\sigma_{f,i}^2}{\sum_i 1/\sigma_{f,i}^2}.
\end{equation}
After computing the mean flux density uncertainty,
\begin{equation}
    \langle\sigma_f\rangle_w= \sqrt{\frac{N}{\sum_i 1/\sigma_{f,i}^2}}
\end{equation}  
the variability index is defined as:
\begin{equation}\label{eq:vrms}
    V_\mathrm{rms}=\frac{\langle\sigma_f\rangle_w}{\langle f \rangle_w}\sqrt{\frac{\chi^2}{N - 1} - 1}~.
\end{equation}
When $\chi^2<N-1$, the source is considered non-variable and is assigned $V_{\mathrm{rms}} = 0$.

\begin{figure}
    \centering
    \includegraphics[width=\linewidth]{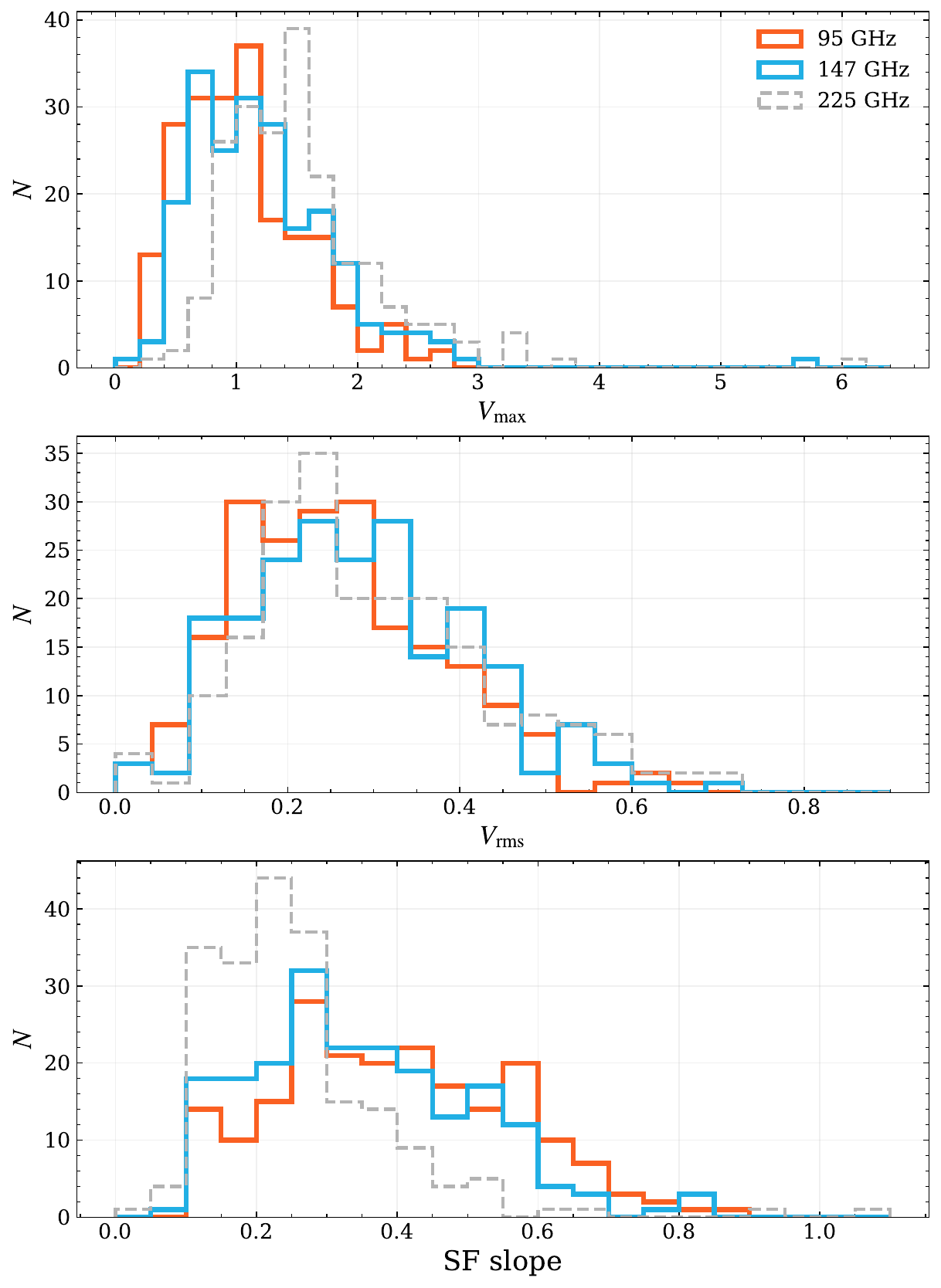}
    \caption{Histograms of the maximum variability index $V_{\max}$ (top), the variability index $V_{\rm rms}$ (middle), and the structure function (SF) slope estimate (bottom), for the 95\,GHz (blue), 147\,GHz (orange), and 225\,GHz (gray dashed) light curves. 
    The 225\,GHz measurements are significantly noisier and may overestimate the intrinsic variability.}
    \label{fig:var_params}
\end{figure}

Alongside the variability index, peak-to-trough measures are commonly used in radio-variability studies \citep{Aller_1992}. 
We define the related, mean-normalised statistic $V_{\max}$ as:
\begin{equation}
V_{\max}
=
\frac{
\operatorname{median}\!\left(f_{>95\%}\right)
-
\operatorname{median}\!\left(f_{<5\%}\right)
}{
\langle f \rangle_w
}.
\end{equation}
where $f_{>95\%}$ and $f_{<5\%}$ denote the upper and lower 5\% of the flux densities, respectively. 
Unlike conventional peak-to-trough indices, which use individual maximum and minimum measurements and may incorporate their uncertainties \citep{Aller_1992}, $V_{\max}$ uses percentile medians and normalises their difference by the weighted mean flux density. 
It is therefore less sensitive to outliers. 
Unlike $V_{\rm rms}$, which measures the overall scatter about the mean and is sensitive to persistent variability, $V_{\max}$ emphasises extreme flux excursions and is therefore more sensitive to flares.
As described in Sec.~\ref{ssec:rejecting_maps}, a minority of light curves (\lightcurveswithvisualrejections) have at least one point rejected based on visual inspection.
In some cases, including these large outliers, rather than removing them as we have done, will affect the variability measurements; in future studies, particularly when individual light curves are being assessed in depth, it might be advisable to consider more carefully how to handle such outliers.

The top and middle panel in Figure~\ref{fig:var_params} show the distributions of the maximum variability index $V_{\max}$ and the fractional variability $V_{\rm rms}$ for the 95, 147 and 225\,GHz light curves. 
The Kolmogorov-Smirnov (KS) test \citep[e.g.,][]{stephens:1974} confirms that the 95 and 147\,GHz bands exhibit broadly similar variability distributions, indicating consistent variability properties across these two frequencies. In contrast, the 225\,GHz distributions extend to systematically larger variability values. However, the 225\,GHz light curve has substantially larger measurement uncertainties and lower SNR, which can bias both $V_{\max}$ and $V_{\rm rms}$ toward higher values through noise-driven fluctuations. We therefore interpret the 225\,GHz variability measurements with caution and focus our discussion on the more robust results at 95 and 147\,GHz.

\subsubsection{Structure Function}\label{ssec:sf}

The structure function is a tool to quantify the variation of brightness between points at different timescales and is useful for extracting information from inhomogeneous time series \citep{Hawkins_2002}.
It is defined as the root mean square of the difference in brightness between two points of a given light curve separated by a time lag $\tau$:
\begin{equation}
    SF(\tau)=\sqrt{\frac{\sum_i[S(t_i+\tau)-S(t_i)]^2}{N(\tau)}}
\end{equation}
where $N(\tau)$ is the number of pairs in the sum. 
For each light curve, the structure function is computed in 5-day time lag ($\tau$) bins, with the longest time lag set to one third of the total duration of the light curve to mitigate the increasing scarcity of points at larger $\tau$.\par

As shown in Figure~\ref{fig:light_curve}, there are large gaps between the measurements for each season since ACT does not observe year-round. 
The presence of gaps in the light curves can introduce features in the structure function. 
To quantify the scatter in the structure function introduced by the sampling, we generate artificial light curves with the \texttt{lcsim}\footnote{https://github.com/skiehl/lcsim} python package, using the power spectral densities of the real light curves. 
For each light curve in our catalogue, we generate a set of 1,000 artificial light curves with daily measurements, called the ``full'' light curves, then resample them using the observational cadence of our data, called the ``gappy'' light curves.
The structure function is computed for both sets of simulated light curves. 
At each $\tau$, we calculate the standard deviation of the difference between the computed structure functions of the full and gappy light curves. 
The standard deviation of this difference characterises the scatter introduced by the specific sampling pattern of the target light curve. 
We adopt this value as our uncertainty estimates for the observed structure function.
Note that because the input PSDs for the artificial light curves are themselves measured from the gappy light curves, they may be biased.
We estimate that this affects the fitted SF slopes, which we discuss next, at the $\lesssim1\%$ level.\footnote{
  The simulations are only used to estimate the uncertainties on the SF, not on the slopes themselves, so the bias enters the measured slopes through the weights in the fit and do not affect our SF measurements.
  To quantify this, we perturbed the PSD spectral index used to generate the artificial light curves, and repeated the analysis for a well sampled and sparsely sampled light curve.
  The recovered SF slopes changed by ${\sim}0.1\%$ and ${\sim}1\%$ respectively, which is at (or below) the precision with which we report slopes.
}

\begin{figure}
\centering
\includegraphics[width=\columnwidth]{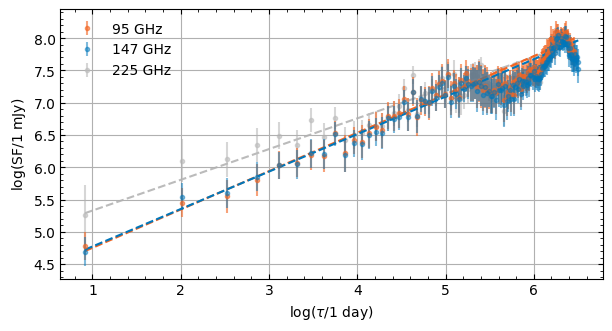}
\caption{Structure functions for ACT-S~J0210.7$-$5100, whose light curves are shown in panel (d) of Figure~\ref{fig:light_curve}, across three ACT frequency bands. 
The dotted line is the result of fitting a line as described in equation \ref{eq:sf_log_space}. For this structure function, the slopes are $a=0.59$, $0.58$ and $0.48$ for 95, 147 and 225\,GHz, respectively; these are all consistent with a red noise process. The critical timescales are 112, 112 and 232\,days for 95, 147 and 225\,GHz, respectively. Note that the data points are highly correlated.}
\label{fig:SF}
\end{figure}
The structure function is expected to obey a power law, of the form
\begin{equation}
    \mathrm{SF}(\tau) = \mathrm{SF}_0\left(\frac{\tau}{\tau_0}\right)^a
\end{equation}
where $\mathrm{SF}_0$ is the amplitude of the structure function at a fixed timescale $\tau_0$ \citep{kozlowski_2016}. 
It is therefore linear in log space; expressed in terms of the natural logarithm:
\begin{equation}\label{eq:sf_log_space}
    \log[\mathrm{SF}(\tau)] = a\log(\tau)+C,
\end{equation}
where for the purpose of this paper we are only interested in the slope $a$, which provides information on the underlying stochastic process. 
A slope of $a\sim 0.5$ is typically considered to be in the `red noise' regime \citep[e.g.,][]{kozlowski_2016} since the corresponding power spectral density goes as $\sim\nu^{-2}$, while $a \sim 0$ is characteristic of a white noise process. 
Thus, the timescale in the structure function where it transitions from red to white noise, or the timescale where the structure function bends before flattening, is called the decorrelation, or `critical', timescale. 

While optical studies of AGN can provide critical timescales that are correlated with properties such as black hole mass and Eddington ratio \citep{kozlowski_2016}, or disk properties such as the accretion rate or the bolometric luminosity (related to disk thermal timescale; \citealt{decicco_2022}), mm emission is jet-dominated as it traces synchrotron emission. 
This means that any critical timescale extracted from a mm light curve is expected to describe jet-related properties, such as typical flare duration and shock timescales, or cadence limits. 
The most robust quantity we can extract from the mm structure function is the slope $a$, which characterises the underlying stochastic variability process of the jet. 
We fit the slope of the structure function for timescales shorter than the critical timescale. 
In our case, we determine the critical timescale by finding the first three consecutive points in the structure function with a negative derivative, and then define the first point in that sequence as the critical timescale. 
Although a more sophisticated approach, e.g., involving Monte Carlo simulations, could be adopted, we deem our method to be sufficient for our goal of providing a preliminary characterisation of the population. 
Along these lines, we note that structure functions are subject to a number of caveats discussed in \cite{emmanoulopoulos}, including biases due to finite light curve length and irregular sampling. 
Our results should therefore be interpreted with caution. To mitigate the sampling bias, we estimated uncertainties on the structure function using simulations that reproduce our observational cadence, as discussed above. 
We report the measured slopes in Table~\ref{tab:agn_table}. 

The distributions of SF slopes for the three frequency bands are plotted in the bottom panel of Figure \ref{fig:var_params}. 
Although the 95 and 147\,GHz histograms appear similar, the KS test mildly disfavours the hypothesis that they are drawn from the same distribution ($p$-value~$= 0.02$).
In the histogram of Figure~\ref{fig:var_params}, this appears to be due to slightly larger SF slopes at 95\,GHz compared to 147\,GHz.
We discuss this further in Sec.~\ref{ssec:variability_interpretation}.


\subsection{Comparison of Variability Measurements}\label{ssec:variability_comparison}

\begin{figure}
  \begin{center}
  \includegraphics[width=\columnwidth]{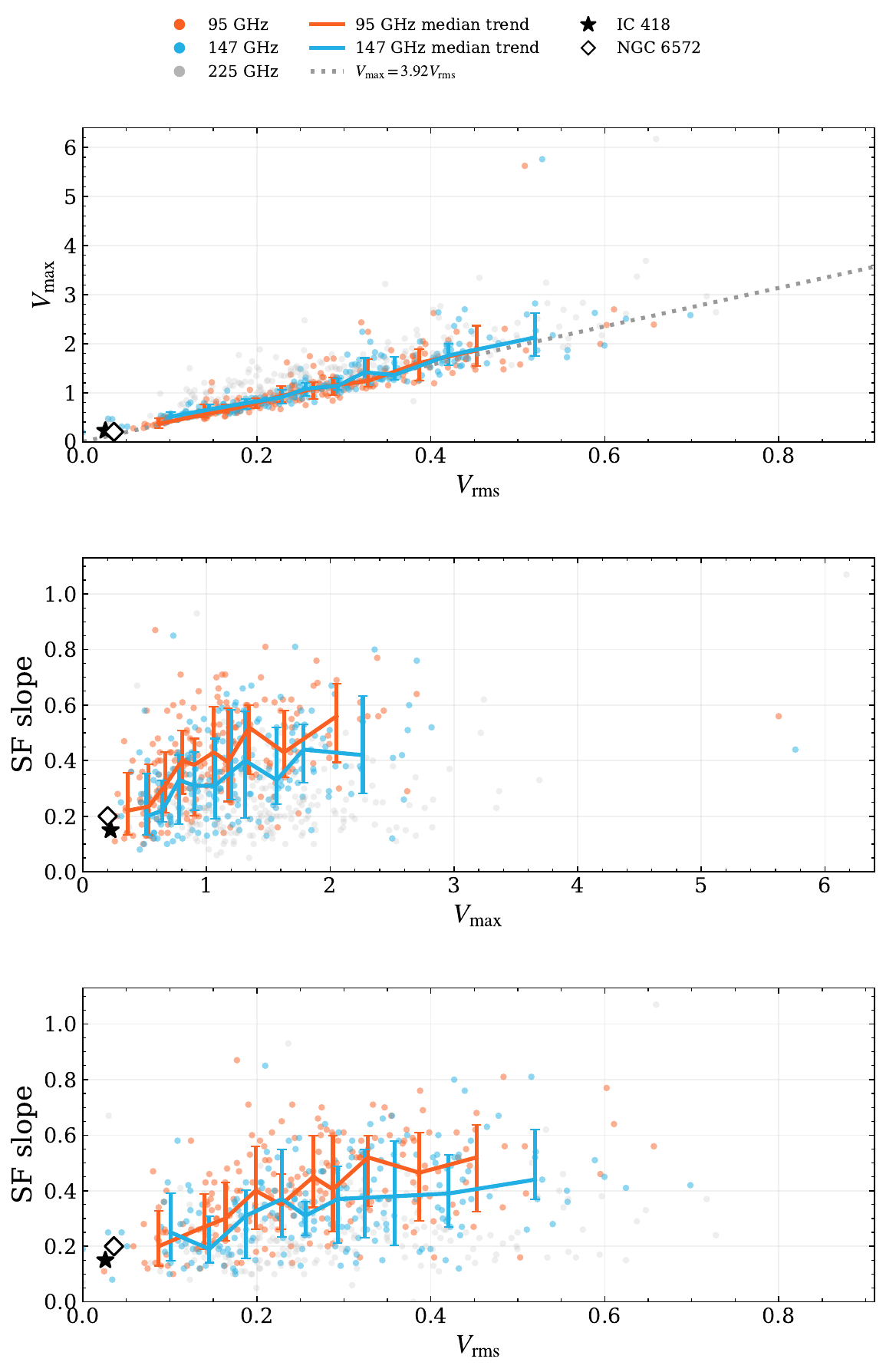}
  \caption{Variability diagnostics for the ACT sources at 95, 147, and 225\,GHz. 
  The top panel compares the maximum variation, $V_{\max}$, with the fractional rms variability, $V_{\rm rms}$. 
  The orange solid and blue dashed curves show the binned median trends at 95 and 147\,GHz, respectively, with error bars indicating the 16th--84th percentile range in each bin. 
  The grey dotted line shows the approximate expectation $V_{\max}=3.92V_{\rm rms}$ for a Gaussian flux-density distribution.
  The middle and bottom panels compare the structure-function slope with $V_{\max}$ and $V_{\rm rms}$, respectively. 
  The planetary nebulae \nebulaone and \nebulatwo are marked with a black star and diamond respectively; both lie in the low-variability region of the diagnostic planes. 
  The outlying point at $V_{\max}>6$ corresponds to a strong-flaring AGN of ACT-S J1957.9$-$3845.}
  \label{fig:vrms_scat}
\end{center}
\end{figure}

We examined the relationships among the maximum variation, $V_{\max}$, the fractional rms variability, $V_{\rm rms}$, and the structure-function slope, as shown in Figure~\ref{fig:vrms_scat}.

We find a strong positive correlation between $V_{\max}$ and $V_{\rm rms}$, indicating that sources with larger typical flux variations also tend to exhibit larger extreme flux excursions. 
This correlation is expected because both quantities characterise the amplitude of the underlying flux-density distribution. 
The quantity $V_{\rm rms}$ measures the overall intrinsic scatter about the mean flux density, whereas $V_{\max}$ measures the robust difference between the brightest and faintest flux states. 
For a Gaussian distribution, the medians of the upper and lower $5\%$ subsets provide robust estimates of the centers of the two tails, approximately corresponding to the 97.5th and 2.5th percentiles in the large-sample limit, giving
\begin{equation}
S_{97.5}-S_{2.5}\simeq 3.92\sigma,
\end{equation}
and therefore
\begin{equation}
V_{\max}\simeq 3.92V_{\rm rms}.
\end{equation}
The sources broadly follow this positive trend, although the binned median relations lie somewhat below the Gaussian expectation, particularly at larger variability amplitudes. 
This difference may arise from non-Gaussian light-curve shapes or uneven temporal sampling. 

The scatter about the relation also contains information about light-curve morphology: in the top panel of Figure \ref{fig:vrms_scat}, sources lying above the median trend contain unusually strong or isolated flux excursions, whereas sources below it have more continuously distributed variability without an exceptionally large bright-to-faint change.

The structure-function slope also shows a general tendency to increase with both $V_{\max}$ and $V_{\rm rms}$. 
A larger structure-function slope indicates that the characteristic flux difference grows more rapidly with increasing time lag, implying a greater relative contribution from variability on longer timescales. 
The positive trends therefore suggest that sources with larger variability amplitudes also tend to show more strongly time-correlated variability. 
This behaviour is clearer in the 95 GHz binned medians, while the 147 GHz relations are weaker and show larger fluctuations between bins. 
This difference could be due to the relatively larger noise fluctuations at 147\,GHz compared to 95\,GHz, as described in Section~\ref{ssec:sf}.

Overall, the correlations indicate that variability amplitude and temporal structure are related, but the broad scatter shows that the structure-function slope contains information about the light-curve timescale dependence that is not captured by either $V_{\max}$ or $V_{\rm rms}$ alone.

The two planetary nebulae, \nebulaone and \nebulatwo, provide a useful comparison with the AGN population. 
Their millimetre emission is expected to be dominated by thermal free--free radiation and should therefore vary much less than the synchrotron emission from relativistic AGN jets. 
They have low structure function slopes, indicating that their millimetre flux variations are temporally uncorrelated on the timescales probed by ACT; additionally, they have low values of $V_{\max}$ and $V_{\rm rms}$, placing them near the lower-left region of the diagnostic planes in Figure~\ref{fig:vrms_scat}, 
These all indicate that they are indeed less variable than the AGN population.
For completely non-variable sources, the $\chi^2$ values, used to compute $V_{\rm rms}$ (Equation \ref{eq:vrms}), should be consistent with the null hypothesis.
This is the case for the 147\,GHz light curve of \nebulaone and the 225\,GHz light curve of \nebulatwo, but the $p$-values for the other frequencies are $\ll 1$.\footnote{
  The $\chi^2/\mathrm{dof}$ are 315.0/176, 176.5/184, 124.6/89 and 186.0/68, 131.5/72, 54.1/51 for \nebulaone and \nebulatwo, respectively, at 95, 147 and 225\,GHz, respectively.
}
This seems more likely to arise from the non-Gaussian distribution of the responsivity uncertainties (see Section~\ref{ssec:responsivity_err}), whose heavy tails will elevate $\chi^2$, than from intrinsic variability in the sources, and illustrates the complex nature of our uncertainties.
Overall, though, the low variability and shallow structure-function slopes of the planetary nebulae compared to the rest of the population indicates that the variability in our AGN light curves is mostly intrinsic to the sources rather than being an artefact of the ACT data or of our analysis procedures.

\subsection{Physical Interpretation of Variability}\label{ssec:variability_interpretation}

The variability statistics in Figure~\ref{fig:var_params} and \ref{fig:vrms_scat}, and the diversity of the light curves in Figure~\ref{fig:light_curve} suggest that no single physical mechanism is likely to account for all sources in our sample.

The example light curves in Figure~\ref{fig:light_curve} are chosen to illustrate the wide range of variability morphologies present in the ACT sample. 
Despite noise and the differences in amplitude, the variations are generally coherent across 95, 147, and 225 GHz. 
This suggests that the emission in the three bands is produced by physically connected regions of the jet or responds to the same underlying disturbance.
Now, it was reported in Sec.~\ref{ssec:sf} that the SF slopes tend to be slightly steeper at 95\,GHz compared to 147\,GHz. 
This could be because higher-frequency emission originates from a more compact region of the jet whereas lower-frequency emission traces a region further out in the jet where variations are smoothed over larger spatial scales, which would cause rapidly evolving jet components with short timescale fluctuations to be better resolved at 147\,GHz than at 95\,GHz, thereby flattening the SF slope from the 147\,GHz light curves relative to those from the 95\,GHz light curves in which these fluctuations are more averaged out.
This picture, where emission at different frequencies originates from spatially distinct regions of the jet, alongside the coherent variations across bands noted above, would favour the view that the same underlying disturbance is seen at different locations by the different frequencies.
However, another possibility is that the difference in SF slopes is a noise artefact: the 147\,GHz light curves tend to have lower fluxes than 95\,GHz, so the size of noise fluctuations compared to the signal will be larger at 147\,GHz (see Figure~\ref{fig:light_curve}), artificially increasing the high frequency jitter and flattening the SF slope---this would certainly explain the much shallower SF slopes at 220\,GHz compared to the other two frequencies. 
Of course, both mechanisms might be present.

Our ensemble of sources exhibits a variety of features: isolated outbursts, broad rises and declines, transitions between flux states, and lower-amplitude fluctuations. 
These differences indicate that a single simple model is unlikely to describe the entire sample \citep{Chen_2013}.

For example, ACT-S~J0403.9$-$3605 and ACT-S~J0210.7$-$5100 (Figure~\ref{fig:light_curve}, panel a and panel d, respectively) show the clearest flare-like morphologies, with broad rises followed by comparatively rapid declines. 
ACT-S~J0403.9$-$3605 exhibits a major outburst near MJD~58700, while ACT-S~J0210.7$-$5100 shows an extended brightening and decline across several observing seasons. 
Their large flux excursions contribute to relatively high values of both $V_{\max}$ and $V_{\rm rms}$, placing them in the more variable part of the $V_{\max}$--$V_{\rm rms}$ relation.
This morphology is qualitatively consistent with an evolving disturbance propagating through the jet. 
In a shock-in-jet model, compression of the plasma strengthens the magnetic field and accelerates relativistic particles, causing the synchrotron emission to brighten before fading through radiative and adiabatic losses \citep{Marscher_1985, Turler_2000, Turler_2011}. 
However, the observed slow-rise, fast-decay profile differs from the canonical fast-rise, slow-decay shape of a simple impulsive flare \citep{Turler_2000}, suggesting that the disturbance may involve prolonged particle injection, opacity evolution, or changing Doppler boosting \citep{Potter_2017,  Raiteri_2017}. 
The light curves are therefore compatible with a shock-in-jet scenario, but do not uniquely identify it.

ACT-S J0854.8$+$2006 (Figure~\ref{fig:light_curve}, panel c) shows repeated, broadly coherent flux variations across frequencies rather than a single isolated event. 
This behaviour may arise from overlapping jet disturbances or from the geometric lighthouse effect. In the rotating-jet picture, emitting plasma follows a curved or helical trajectory, causing its viewing angle and Doppler factor to vary. 
The flux is enhanced when the plasma velocity points closest to the observer, so small orientation changes can produce large, brightness variations \citep{Camenzind_1992}. 
The observed morphology may therefore reflect a combination of intrinsic disturbances and geometric Doppler modulation.

Other mechanisms may also contribute to AGN variability, such as turbulence within magnetic reconnection, which can produce irregular fluctuations and multiple overlapping flares \citep{Christie_2018}. The current data cannot uniquely identify the dominant mechanism, but the observed light-curve morphologies are consistent with several plausible scenarios. Our light curves at 95, 147, and 225 GHz provide a basis for investigating these mechanisms through comparisons with observations at other wavelengths.

Complementary observations already exist for several sources illustrated in Fig.~4. For example, PKS~0402$-$362 (ACT-S~J0403.9$-$3605) has published optical/near-infrared and sparsely sampled X-ray light curves \citep{Das_2023}, while PKS~0208$-$512 (ACT-S~J0210.7$-$5100) has optical/near-infrared monitoring that has revealed outbursts with contrasting behaviour at $\gamma$-ray energies \citep{Chatterjee_2013}. OJ~287 (ACT-S~J0854.8+2006) has extensive radio, optical/UV, and X-ray monitoring through the MOMO programme \citep{Komossa_2021,Komossa_2022}. Where the temporal coverage overlaps, combining these observations with the ACT light curves could constrain interband correlations, time delays, and spectral evolution, providing further tests of the proposed variability mechanisms. Coordinated monitoring at approximately daily cadence during active periods would help resolve the evolution of individual events, with the required sampling depending on their variability timescales and the interband delays of interest.

\subsection{Comparison of Blazar Types}\label{ssec:blazar_types}

Blazars are traditionally categorised based on their optical properties, as either flat spectrum radio quasars (FSRQ), which have strong emission lines, or BL Lacertae-like (BL Lac) objects, which have relatively featureless spectra \citep{urry/padovani:1995}. 
The distinction between the two classes is not always clear-cut \citep[see, e.g.,][for a review]{raiteri:2025}, but it may have an underlying physical basis, such as FSRQ having relatively higher accretion onto the central SMBH than BL Lac objects \citep{ghisellini/etal:2001}. 
\citet{richards/etal:2014} found that BL Lac objects are more variable in the radio than FSRQ, and \cite{liodakis/etal:2017} showed that the difference is due to BL Lac objects having more intense flaring periods than FSRQ, whereas the two classes have similar variability during their quiescent periods.

\begin{figure}
    \centering
    {\footnotesize\sffamily
\begingroup
  \makeatletter
  \providecommand\color[2][]{%
    \GenericError{(gnuplot) \space\space\space\@spaces}{%
      Package color not loaded in conjunction with
      terminal option `colourtext'%
    }{See the gnuplot documentation for explanation.%
    }{Either use 'blacktext' in gnuplot or load the package
      color.sty in LaTeX.}%
    \renewcommand\color[2][]{}%
  }%
  \providecommand\includegraphics[2][]{%
    \GenericError{(gnuplot) \space\space\space\@spaces}{%
      Package graphicx or graphics not loaded%
    }{See the gnuplot documentation for explanation.%
    }{The gnuplot epslatex terminal needs graphicx.sty or graphics.sty.}%
    \renewcommand\includegraphics[2][]{}%
  }%
  \providecommand\rotatebox[2]{#2}%
  \@ifundefined{ifGPcolor}{%
    \newif\ifGPcolor
    \GPcolortrue
  }{}%
  \@ifundefined{ifGPblacktext}{%
    \newif\ifGPblacktext
    \GPblacktexttrue
  }{}%
  \let\gplgaddtomacro\g@addto@macro
  \gdef\gplbacktext{}%
  \gdef\gplfronttext{}%
  \makeatother
  \ifGPblacktext
    \def\colorrgb#1{}%
    \def\colorgray#1{}%
  \else
    \ifGPcolor
      \def\colorrgb#1{\color[rgb]{#1}}%
      \def\colorgray#1{\color[gray]{#1}}%
      \expandafter\def\csname LTw\endcsname{\color{white}}%
      \expandafter\def\csname LTb\endcsname{\color{black}}%
      \expandafter\def\csname LTa\endcsname{\color{black}}%
      \expandafter\def\csname LT0\endcsname{\color[rgb]{1,0,0}}%
      \expandafter\def\csname LT1\endcsname{\color[rgb]{0,1,0}}%
      \expandafter\def\csname LT2\endcsname{\color[rgb]{0,0,1}}%
      \expandafter\def\csname LT3\endcsname{\color[rgb]{1,0,1}}%
      \expandafter\def\csname LT4\endcsname{\color[rgb]{0,1,1}}%
      \expandafter\def\csname LT5\endcsname{\color[rgb]{1,1,0}}%
      \expandafter\def\csname LT6\endcsname{\color[rgb]{0,0,0}}%
      \expandafter\def\csname LT7\endcsname{\color[rgb]{1,0.3,0}}%
      \expandafter\def\csname LT8\endcsname{\color[rgb]{0.5,0.5,0.5}}%
    \else
      \def\colorrgb#1{\color{black}}%
      \def\colorgray#1{\color[gray]{#1}}%
      \expandafter\def\csname LTw\endcsname{\color{white}}%
      \expandafter\def\csname LTb\endcsname{\color{black}}%
      \expandafter\def\csname LTa\endcsname{\color{black}}%
      \expandafter\def\csname LT0\endcsname{\color{black}}%
      \expandafter\def\csname LT1\endcsname{\color{black}}%
      \expandafter\def\csname LT2\endcsname{\color{black}}%
      \expandafter\def\csname LT3\endcsname{\color{black}}%
      \expandafter\def\csname LT4\endcsname{\color{black}}%
      \expandafter\def\csname LT5\endcsname{\color{black}}%
      \expandafter\def\csname LT6\endcsname{\color{black}}%
      \expandafter\def\csname LT7\endcsname{\color{black}}%
      \expandafter\def\csname LT8\endcsname{\color{black}}%
    \fi
  \fi
    \setlength{\unitlength}{0.0500bp}%
    \ifx\gptboxheight\undefined%
      \newlength{\gptboxheight}%
      \newlength{\gptboxwidth}%
      \newsavebox{\gptboxtext}%
    \fi%
    \setlength{\fboxrule}{0.5pt}%
    \setlength{\fboxsep}{1pt}%
    \definecolor{tbcol}{rgb}{1,1,1}%
\begin{picture}(5040.00,2880.00)%
    \gplgaddtomacro\gplbacktext{%
      \csname LTb\endcsname
      \put(503,479){\makebox(0,0)[r]{\strut{}$0$}}%
      \csname LTb\endcsname
      \put(503,841){\makebox(0,0)[r]{\strut{}$0.2$}}%
      \csname LTb\endcsname
      \put(503,1203){\makebox(0,0)[r]{\strut{}$0.4$}}%
      \csname LTb\endcsname
      \put(503,1565){\makebox(0,0)[r]{\strut{}$0.6$}}%
      \csname LTb\endcsname
      \put(503,1927){\makebox(0,0)[r]{\strut{}$0.8$}}%
      \csname LTb\endcsname
      \put(503,2290){\makebox(0,0)[r]{\strut{}$1$}}%
      \csname LTb\endcsname
      \put(989,359){\makebox(0,0){\strut{}0.2}}%
      \csname LTb\endcsname
      \put(1502,359){\makebox(0,0){\strut{}0.4}}%
      \csname LTb\endcsname
      \put(2016,359){\makebox(0,0){\strut{}0.6}}%
      \csname LTb\endcsname
      \put(2529,359){\makebox(0,0){\strut{}0.8}}%
    }%
    \gplgaddtomacro\gplfronttext{%
      \csname LTb\endcsname
      \put(106,1429){\rotatebox{-270.00}{\makebox(0,0){\strut{}Cumulative Fraction}}}%
      \csname LTb\endcsname
      \put(2689,0){\makebox(0,0){\strut{}SF Slope (day$^{-1}$)}}%
      \csname LTb\endcsname
      \put(1682,2500){\makebox(0,0){\strut{}95\,GHz}}%
    }%
    \gplgaddtomacro\gplbacktext{%
      \csname LTb\endcsname
      \put(2660,479){\makebox(0,0)[r]{\strut{}}}%
      \csname LTb\endcsname
      \put(2660,841){\makebox(0,0)[r]{\strut{}}}%
      \csname LTb\endcsname
      \put(2660,1203){\makebox(0,0)[r]{\strut{}}}%
      \csname LTb\endcsname
      \put(2660,1565){\makebox(0,0)[r]{\strut{}}}%
      \csname LTb\endcsname
      \put(2660,1927){\makebox(0,0)[r]{\strut{}}}%
      \csname LTb\endcsname
      \put(2660,2290){\makebox(0,0)[r]{\strut{}}}%
      \csname LTb\endcsname
      \put(3146,359){\makebox(0,0){\strut{}0.2}}%
      \csname LTb\endcsname
      \put(3660,359){\makebox(0,0){\strut{}0.4}}%
      \csname LTb\endcsname
      \put(4174,359){\makebox(0,0){\strut{}0.6}}%
      \csname LTb\endcsname
      \put(4688,359){\makebox(0,0){\strut{}0.8}}%
    }%
    \gplgaddtomacro\gplfronttext{%
      \csname LTb\endcsname
      \put(4420,695){\makebox(0,0)[r]{\strut{}Non-Blazars (18)}}%
      \csname LTb\endcsname
      \put(4420,934){\makebox(0,0)[r]{\strut{}Unknown (21)}}%
      \csname LTb\endcsname
      \put(4420,1174){\makebox(0,0)[r]{\strut{}BL Lac (30)}}%
      \csname LTb\endcsname
      \put(4420,1414){\makebox(0,0)[r]{\strut{}FSRQ (133)}}%
      \csname LTb\endcsname
      \put(2565,1429){\rotatebox{-270.00}{\makebox(0,0){\strut{} }}}%
      \csname LTb\endcsname
      \put(4847,0){\makebox(0,0){\strut{} }}%
      \csname LTb\endcsname
      \put(3840,2500){\makebox(0,0){\strut{}147\,GHz}}%
    }%
    \gplbacktext
    \put(0,0){\includegraphics[width={252.00bp},height={144.00bp}]{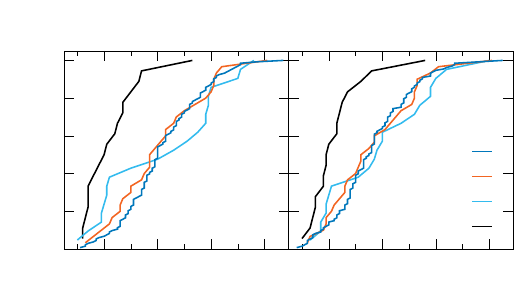}}%
    \gplfronttext
  \end{picture}%
\endgroup
}
    \caption{Cumulative distributions of the SF slope for different AGN classes, with the number of objects in each class shown in brackets in the plot legend (see Table \ref{tab:source_classification}). 
    The non-blazar population exhibits smaller SF slopes than the blazar populations, indicating that their variability is less correlated across times. 
    The distributions of the different classes of blazars are not significantly different from each other.}
    \label{fig:sf_cdf_by_type}
\end{figure}

We assess whether we can also detect different variability distributions between the different classes of AGN in our sample (see Table~\ref{tab:source_classification}); we exclude the two planetary nebulae and the single galaxy-dominated BL Lac object (i.e., its spectrum is dominated by the host galaxy). Note that the `unknown' category is for objects deemed by the compilers of \BZCAT to have an uncertain type (e.g., due to variability in the presence of broad lines). Using the KS test, we find:
\begin{enumerate}
    \item There is no evidence that the variability properties of BL Lac objects and of FSRQs differ for any of our three variability metrics nor do we find a difference between either BL Lac or FSRQ and blazars with an unknown classification ($p$-value $\ge 0.02$). 
    Although this result disagrees with previous findings at 15\,GHz \citep{richards/etal:2014,liodakis/etal:2017}, there are a number of plausible explanations. 
    Our sample size may be too small. 
    The physical mechanism (if any) causing the difference could be absent at our higher frequencies. 
    Our light curves may also be too short: the flares that dominate the population differences in \citet{liodakis/etal:2017} are several years long, so the variability of these AGN would be underestimated when using a shorter time span, a source of bias stressed by \citet{richards/etal:2014}.
    \item At 95\,GHz and 150\,GHz, the radio sources in our sample with no counterparts in \BZCAT exhibit a significantly different distribution of SF slopes compared to the blazars of any classification ($p$-value $\le 0.007$). 
    Figure~\ref{fig:sf_cdf_by_type} shows the cumulative distribution of the SF slopes for the different classifications. 
    The difference is obvious: the SF slope tends to be shallower for non-blazars, i.e., their variability is less correlated. 
    A possible explanation for this is that Doppler boosting shortens time scales so that, all else being equal, the blazar populations should vary more quickly than non-blazar population. 
    Given the limited time span of our observations, the latter would therefore have less correlated variability across their light curves.
    \item At 95\,GHz, there is mild evidence ($p \le 0.03$) for stronger variability of FSRQ and BL Lac blazars compared to non-blazars, using both the $V_{\mathrm{rms}}$ and $V_{\mathrm{max}}$ metrics. 
    Again, it makes physical sense for blazars to exhibit more mm variability than non-blazars because of the relativistic beaming. 
    On the other hand, at 147\,GHz the evidence is not convincing ($p \le 0.06$), nor is there evidence for a difference in variability between the unclassified blazars and the non-blazars at either frequency.
\end{enumerate}


\section{Conclusions}\label{sec:conclusion}

We have presented light curves for 205 bright, compact sources observed by ACT at 95, 147 and 225\,GHz from 2013 to 2022, with sampling intervals as short as one day. 
The flux scale is consistent with ALMA calibrator measurements within the calibration uncertainties. 
We provided a detailed error analysis to assist future studies using these data, distinguishing uncertainties due to instrumental noise, detector responsivity, and detector gains. 
We gave estimates of all sources of uncertainty and showed that the responsivity and gain uncertainties are at the ${\sim}2$--6\% level (${\sim}10\%$ at 225\,GHz), which dominate over flux uncertainties from instrument noise for most of these bright sources.

To characterise the sample, we performed some simple variability analyses, measuring the variability index, $V_{\rm rms}$, and the maximum variation, $V_{\max}$, and we showed that the two are strongly correlated in our dataset. 
The structure-function slope contains additional information about the temporal character of the variability and tends to increase with variability amplitude. 
The 95\,GHz structure functions extend to larger slopes than those at 147\,GHz, suggesting a larger contribution from slowly evolving emission at lower frequency.
Non-blazar radio sources generally show shallower structure functions than blazars, while the two planetary nebulae exhibit no significant variability. 
The observed light curves include isolated flares, gradual rises and declines, repeated smooth variations, and relatively stable states. 
These morphologies are consistent with several jet processes, including shocks, opacity evolution, geometric Doppler modulation, turbulence, and magnetic reconnection. 
Although our data do not uniquely identify the dominant mechanism, they demonstrate that cosmic microwave background surveys can provide large-area, high-cadence millimetre monitoring.

Two papers have already made use of this dataset. 
\citet{icecube/act:2026} cross-correlated the variability of the ACT light curves with neutrino events from the IceCube South Pole Neutrino Observatory and found no global evidence for neutrino production from this population of mm-selected bright AGN, indicating that the mechanisms producing synchrotron flares are not as a rule associated with hadronic high-energy in this population, though the physics may vary from jet to jet. 
\citet{hincks/etal:2026} used the ACT light curves of PKS 2131$-$021 (ACT-S~J2134.1$-$0153) and PKS~J0805$-$0111\footnote{This source is not part of the sample presented in this paper, as it is slightly dimmer than the threshold for inclusion. 
However, we include it in our data release (see below).} to corroborate recent evidence that these objects are compelling candidates for being SMBH binary systems, and argued that a large library of mm light curves has the potential to discover dozens of other candidates.

Many more studies can be performed with this dataset, such as in-depth statistical investigations of population-wide trends, tests of relativistic-jet models, probes of variability mechanisms in individual sources, explorations of the relationship between spectral index and flaring, and cross-correlation variability in the mm with other portions of the electromagnetic spectrum. 
To enable the broadest possible use of the data presented in this paper, light curves have been made publicly available. 
Information on how to access the data is provided in the Data Availability section (below).

The full ACT survey contains over \acttotalsynchrotronsources synchrotron sources (Vargas et al., in prep), of which ${\sim}\actdailylightcurve$ have a mean flux density $> 60$\,mJy at 95\,GHz, which gives a signal-to-noise of about 3 in daily maps (see Table~\ref{tab:error_summary}); averaging six days together for a $\sim$weekly cadence would yield ${\sim}\actweeklylightcurve$ light curves. 
Furthermore, recent work by the ACT collaboration on improving our knowledge of the telescope beam during daylight hours may allow for the inclusion of daytime data, reducing the large gaps in the light curves. 
Finally, the ACT data were polarisation sensitive, so we can provide the Q and U Stokes parameters for the light curves in addition to the total intensity, to which the data in this current paper have been restricted. 
We are exploring the feasibility of a larger data release including some or all of these improvements.

Looking further ahead, the Simons Observatory \citep{so_collaboration:2019} is now operational. 
Its Large Aperture Telescope (LAT) is significantly more sensitive than ACT, will have six bands covering a decade in frequency, from $\sim$30 to 300\,GHz, and will be capable of producing daily light curves of ${\sim}$7,500 AGN, or ${\sim}$20,000 by combining six observations \citep{so_collaboration:2025}. 
Our data release, together with the recent light curve data release from SPT \citep{hood/etal:2026}, represents the tip of the iceberg of information on AGN variability in CMB surveys. 

\section*{Acknowledgements}

The authors thank Sofia Kankkunen for useful input during the preparation of this paper and Josh Borrow and Jeremy Myers for preparing the interactive data-access interface (see Data Availability, below).

This work was supported by the U.S. National Science Foundation through awards AST-0408698, AST-0965625, and AST-1440226 for the ACT project, as well as awards PHY-0355328, PHY-0855887, and PHY-1214379. Funding was also provided by Princeton University, the University of Pennsylvania, and a Canada Foundation for Innovation (CFI) award to UBC.
ACT operated in the Parque Astron\'omico Atacama in northern Chile under the auspices of the Agencia Nacional de Investigaci\'on y Desarrollo (ANID; formerly Comisi\'on Nacional de Investigaci\'on Cient\'ifica y Tecnol\'ogica de Chile, or CONICYT). We thank the Republic of Chile for hosting ACT in the northern Atacama, and the local indigenous Licanantay communities whom we follow in observing and learning from the night sky.
The development of multichroic detectors and lenses for ACT was supported by NASA grants NNX13AE56G and NNX14AB58G. Detector research at NIST was supported by the NIST Innovations in Measurement Science program. Computing for ACT was performed using the Princeton Research Computing resources at Princeton University, the National Energy Research Scientific Computing Center (NERSC), and the Niagara supercomputer at the SciNet HPC Consortium. SciNet is funded by the CFI under the auspices of Compute Canada, the Government of Ontario, the Ontario Research Fund--Research Excellence, and the University of Toronto.
Colleagues at AstroNorte and RadioSky provided logistical support for ACT and kept operations in Chile running smoothly. We also thank the Mishrahi Fund and the Wilkinson Fund for their generous support of the project.

ADH acknowledges support from the Sutton Family Chair in Science, Christianity and Cultures, from the Faculty of Arts and Science, University of Toronto and from the Natural Sciences and Engineering Research Council of Canada (NSERC) [RGPIN-2023-05014, DGECR-2023-00180]. ADH additionally acknowledges that this publication was made possible through the support of Grant 63583 from the John
Templeton Foundation. The opinions expressed in this publication are those of the authors and do not necessarily reflect the views of the John Templeton Foundation.
KMH and CV acknowledge NSF award 2533575.
RD thanks ANID for grants BASAL CATA FB210003, QUIMAL-240004 and FONDECYT-1262583.
This work was supported by a grant from the Simons Foundation (CCA 918271, PBL).
The Flatiron Institute is a division of the Simons Foundation.

This research has made use of the NASA/IPAC Extragalactic Database (NED), which is funded by the National Aeronautics and Space Administration and operated by the California Institute of Technology.

During the preparation of this manuscript, the authors used OpenAI ChatGPT (GPT-5.4 t-mini, GPT-5.5, GPT-5.5 Thinking, GPT-5.6, GPT-6.0 Astra, GPT-6.1 Sol and GPT-6.3 Astra), accessed through the ChatGPT web interface between May and December 2026, to assist with language editing, literature searches and to assist with the refinement of the plotting code.
All AI-assisted content was critically reviewed, revised where necessary, and independently verified by the authors.
OpenAI ChatGPT also assisted in identifying noise model fitting techniques, coding approaches and for generating scripts for some basic computations (GPT-5.1--GPT-5.5, including Thinking variants, and GPT-5 t-mini, December 2025 -- December 2026). 
All code was verified by authors and all data analysis was performed by the authors.

The following software was used in the analysis and preparation of the manuscript: 
\textsc{arch} \citep{sheppard/etal:2025},
\textsc{Astropy} \citep{Astropy2018},
\textsc{Astroquery} \citep{Astroquery2019},
\textsc{DS9} \citep{Joye_Mandel2003}
\textsc{lcsim} \citep{lcsim},
\textsc{Matplotlib} \citep{matplotlib},
\textsc{Pixell} \citep{Naess_2021}.
\textsc{Python} \citep{python},
\textsc{SciPy} \citep{scipy},
\textsc{TOPCAT} \citep{Taylor2005}.

\section*{Data Availability}

Light curves are available via an interactive web-browser interface at \url{https://lightcurves.actcmb.org/} and will be available on the Legacy Archive for Microwave Background Data Analysis (LAMBDA). 

\bibliographystyle{paslike_etal}
\bibliography{act_agn}

\begin{appendix}
\renewcommand{\thefigure}{\thesection.\arabic{figure}}
\renewcommand{\thetable}{\thesection.\arabic{table}}

\section[]{Band Centre Comparisons}\label{app:band_comparison}

Table~\ref{tab:band_comparison} shows a comparison of the band centres used in this paper with the recently finalised passband analysis of \citet{alford/etal:2026}. For PA1--3, the impact on the calibration is $\lesssim 3\%$, except for f090--PA3 where it is $6.6\%$, and for PA4--6 the impact on the calibration is $\lesssim 1\%$.

\begin{table}
    \caption{Comparison of band centres used in this paper to the analysis of \citet{alford/etal:2026}}
    {\tablefont\begin{tabular}{ccccc}
  \toprule
  Freq--Array & \multicolumn{2}{c}{Band Centre (GHz)} & \multirow{2}{3em}{\centering Shift (GHz)} & \multirow{2}{5em}{\centering Calib. Shift (\%)} \\
  & This Paper & Alford et al. & & \\
  \hline
  f090-PA3 & $ 93.2$ & $ 97.4\pm1.7$ & $ 4.2$ & $ 6.6$ \\
  f090-PA5 & $ 96.5$ & $ 95.9\pm0.9$ & $-0.6$ & $-1.0$ \\
  f090-PA6 & $ 95.3$ & $ 94.6\pm1.1$ & $-0.7$ & $-1.2$ \\
  f150-PA1 & $145.3$ & $149.7\pm2.4$ & $ 4.4$ & $ 2.9$ \\
  f150-PA2 & $145.7$ & $150.0\pm2.4$ & $ 4.3$ & $ 2.8$ \\
  f150-PA3 & $144.7$ & $147.7\pm2.4$ & $ 3.0$ & $ 2.0$ \\
  f150-PA4 & $148.3$ & $147.6\pm1.1$ & $-0.7$ & $-0.5$ \\
  f150-PA5 & $149.2$ & $148.6\pm1.3$ & $-0.6$ & $-0.4$ \\
  f150-PA6 & $147.8$ & $147.0\pm0.9$ & $-0.8$ & $-0.5$ \\
  f220-PA4 & $225.0$ & $223.3\pm3.5$ & $-1.7$ & $ 0.1$ \\
\end{tabular}
}
    \begin{tabnote}
      Synchrotron band centres (spectral index $-0.7$) are adopted. 
      The uncertainties of the \citet{alford/etal:2026} band centres are from the central frequency, and do not include uncertainties in the beam profile used for the effective synchrotron frequencies for point sources listed here. 
      The calibration shift row reports how the conversion from brightness temperature (`CMB temperature units') to flux density (Jy) for a point source changes between the two band centres, using the beam solid angles provided in \cite{alford/etal:2026}.
    \end{tabnote}
    \label{tab:band_comparison}
\end{table}

\section[]{\Planck-based Gain Calibrations}\label{app:planck_calibration}

Table~\ref{tab:planck_calibration} lists the values of the absolute flux calibration correction obtained by cross-correlating ACT and \Planck power spectra. 
These corrections leverage the precise measurement of the CMB dipole made by \Planck \citep{planck:2020}. 
The values for the 2013--2016 seasons were used for DR4 \citet{choi/etal:2020}, but have not been published before which motivates us to include them here. 
A separate calibration correction is given for each of the main observed fields for each of these seasons. 
The values for the 2017--2022 seasons are taken from table 8 of \citet{louis/etal:2017}.

\begin{table}
    \caption{Absolute calibration corrections, $\eta$ from \Planck-based analysis with uncertainties $\unc{\eta}$. See text for details.}
    {\tablefont\begin{tabular}{ccccc}
        \toprule
        Freq--Array & Region & Season & $\eta$ & $\unc{\eta}$ \\
        \hline
        f150--PA1 & Deep1      & 2013       & 0.974  & 0.022 \\
        f150--PA1 & Deep5      & 2013       & 1.114  & 0.018 \\
        f150--PA1 & Deep6      & 2013       & 0.942  & 0.034 \\
        f150--PA1 & Deep56     & 2014       & 0.998  & 0.014 \\
        f150--PA1 & Deep56     & 2015       & 0.987  & 0.012 \\
        f150--PA1 & Deep8      & 2015       & 1.023  & 0.030 \\
        f150--PA1 & BOSS North & 2015       & 1.070  & 0.026 \\
        \hline
        f150--PA2 & Deep56     & 2014       & 0.979  & 0.012 \\
        f150--PA2 & Deep56     & 2015       & 0.958  & 0.012 \\
        f150--PA2 & Deep8      & 2015       & 1.100  & 0.026 \\
        f150--PA2 & BOSS North & 2015       & 1.063  & 0.020 \\
        f150--PA2 & Wide       & 2016       & 0.951  & 0.019 \\
        \hline
        f090--PA3 & Deep56     & 2015       & 1.060  & 0.016 \\
        f090--PA3 & Deep8      & 2015       & 1.110  & 0.029 \\
        f090--PA3 & BOSS North & 2015       & 1.126  & 0.011 \\
        f090--PA3 & Wide       & 2016      & 1.136  & 0.013 \\
        \hline
        f150--PA3 & Deep56     & 2015       & 1.093  & 0.015 \\
        f150--PA3 & Deep8      & 2015       & 1.221  & 0.036 \\
        f150--PA3 & BOSS North & 2015       & 1.220  & 0.023 \\
        f150--PA3 & Wide       & 2016       & 1.960  & 0.111 \\
        \hline
        f150--PA4$^{\rm a}$ & Wide       & 2017--2022 & 1      & 0 \\
        \hline
        f220--PA4 & Wide       & 2017--2022 & 1.0435 & 0.0065\\
        \hline
        f090--PA5 & Wide       & 2017--2022 & 1.0111 & 0.0008\\
        \hline
        f150--PA5 & Wide       & 2017--2022 & 0.9861 & 0.0010\\
        \hline
        f090--PA6 & Wide       & 2017--2022 & 1.0086 & 0.0009\\
        \hline
        f090--PA6 & Wide       & 2017--2022 & 0.9702 & 0.0012
        \botrule
    \end{tabular}}
    \begin{tabnote}
      $^{\rm a}$There is no \Planck-based correction for f150--PA4. See text for details.
    \end{tabnote}
    \label{tab:planck_calibration}
\end{table}

\section[]{Covariance Calculation}\label{app:covariance}

In the flux model of Equation~\ref{eq:flux_model}, the map uncertainties, $\unc{f_{\mathrm{map}, ai}}$, should be independent, but the same is not true of all the other terms in Equation~\ref{eq:flux_model}. 
The \Planck-based correction $\eta$ is calculated per-season, so its uncertainty term is fully covariant between any measurements in a given season; i.e., $\mathrm{Cov}(\unc{\eta_{ai}}, \unc{\eta_{a'j}}) = \unc{\eta_{aS_i}}^2\delta_{aa'}\delta_{S_iS_j}$, where $\delta_{xy}$ is the Kronecker delta function and $S_i$ denotes the season in which measurement $i$ occurred. 
The gain $g_{ai}$ does vary from observation to observation due to the changing PWV, but the model parameters $\bar{g}_{aS_i}$ and $\tau_{aS_i}$ are calculated per-season. 
Referring to Equation~\ref{eq:gain_model}, the covariance between gain uncertainties is:
\begin{equation}\label{eq:gain_cov}
    \mathrm{Cov}(\unc{g_{ai}}, \unc{g_{a'j}}) = g_{ai}g_{a'j}\delta_{aa'}\delta_{S_iS_j}\left(\frac{\unc{\bar{g}_{aS_i}}^2}{\bar{g}_{aS_i}^2} + w_i w_j \unc{\tau_{aS_i}}^2 + \tau_{aS_i}^2\unc{w_i}^2\delta_{ij}\right),
\end{equation}
where $\unc{\bar{g}_a}$, $\unc{\tau_a}$ and $\unc{w_i}$ are the uncertainties of $\bar{g}_a$, $\tau$ and $w_i$, respectively; we have assumed that the uncertainties in the PWV measurements, $w_i$, are independent, that there is no covariance between the different sources of uncertainty and that there is no covariance between the gain model parameters for different frequency--arrays $a$. 
In reality, Equation~\ref{eq:gain_cov} is dominated by its first term because the correction for the PWV, $\exp(\tau_{aS_i} w_i)$, is subdominant to the overall scaling term $\bar{g}_{aS_i}$.\footnote{More explicitly, the PWV is of order $w \sim 1\,\si{\milli\metre}$ and in practice $\tau \sim 0.01\,\si{\per\milli\metre}$, so assuming that their fractional uncertainties are not large, the second and third terms of Equation~\ref{eq:gain_cov} are small ($\ll 10^{-4}$) and the covariance, which is $\sim 10^{-2}$---as we shall see below---is therefore dominated by the first term.} 
Thus, we can ignore all but the first term and treat the covariance of the gain uncertainties within an observing season as a constant, namely:
\begin{equation}\label{eq:gain_cov_approx}
    \mathrm{Cov}(\unc{g_{ai}}, \unc{g_{a'j}}) \approx \unc{\bar{g}_{aS_i}}^2\delta_{aa'}\delta_{S_iS_j}.
\end{equation}
Finally, the responsivity, $R_{ai}$, depends on how the TES detectors are tuned, which in turn depends on how much `loading' is on the detectors, i.e., how much average incident power they are receiving; the loading is largely determined by the PWV level in the atmosphere.\footnote{
  Changes in the loading can also cause alter the detector time constants and thereby introduce error in the time-constant deconvolution step from the time streams during map making (Section~\ref{ssec:maps}).
  In practice, the error this induces into the measured incident power can be accounted as part of the error in the responsivity calibration.
}
Therefore, the responsivity should smoothly change as the atmospheric loading varies, until the detectors are retuned, at which point it should change discontinuously. 
While in principle this means that the responsivity should be quite correlated on shorter time scales, from night to night it is reasonable to treat $R_{ai}$ as independent. 
If we furthermore assume that the uncertainty of the responsivity, $\unc{R_a}$, is more or less constant from night to night, the covariance of the responsivity uncertainties within a single frequency--array is simply $\mathrm{Cov}(\unc{R_{ai}}, \unc{R_{aj}}) = \unc{R_a}^2$. 
Because the atmospheric loading on different frequency--arrays is practically identical at any given time, there is expected to be inter-frequency--array covariance, i.e., $\mathrm{Cov}(\unc{R_{ai}}, \unc{R_{a'i}})$ is not diagonal. 
We do not attempt to estimate the inter-frequency--array covariance here, since we do not anticipate that this will be needed for most analyses of our light curves, and so in the following consider the covariance for light curves from a single frequency--array.

Combining all of the above, and assuming that $\unc{R_a}$, $\unc{\eta_{aS_i}}$ and $\unc{\bar{g}_{aS_i}}$ are independent, the covariance of our flux measurements can be written as:
\begin{eqnarray*}\label{eq:flux_covariance}
    \mathrm{Cov}(f_{ai}, f_{aj}) &\;=\;& \left[ g_{ai}g_{aj}\eta_{aS_i}^2\unc{R_a}^2\delta_{ij} + g_{ai}g_{aj}R_{ai}R_{aj}\unc{\eta_{aS_i}}^2\delta_{S_iS_j} + \right. \\
    && \;\;\left. \eta_{aS_i}^2R_{ai}R_{aj}\left(g_{ai}g_{aj}\frac{\unc{\bar{g}_{aS_i}}^2}{\bar{g}_{aS_i}^2}\right)\delta_{S_iS_j}\right]x_{ai} x_{aj} +
                                           \unc{f_{\mathrm{map}, ai}}^2 \delta_{ij} \nonumber\\
                           &\;=\;& \left\lbrace\left(\frac{\unc{R_a}}{R_a}\right)^2\delta_{ij} + \left[\left(\frac{\unc{\eta_a}}{\eta_a}\right)^2 + \left(\frac{\unc{\bar{g}_a}^2}{\bar{g}_a}\right)^2\delta_{S_iS_j}\right]\right\rbrace f_{ai} f_{aj} \\
                           && \;\;+ \unc{f_{\mathrm{map}, i}}^2 \delta_{ij},
\end{eqnarray*}
where in the second equality we have made the approximation that the intrinsic flux of the source is equal to the measured flux, i.e., $R_{ai} g_{ai} \eta_{ai} x_{ai} = f_{ai}$, which is justified here since we are discarding higher order uncertainty terms. 
We have also assumed in the second equality that the $\unc{R_a}^2 / R_{ai}R_{aj}$ can be approximated by a single fractional error $\unc{R_a}^2/R_a^2$; similarly, we have assumed that the fractional errors of the \Planck-based correction and of the gain are close enough to each other from season to season that we have dropped the $S_i$ subscript from these terms and treat them as a constant for each frequency--array $a$. 
Denoting a fractional uncertainty as $\epsilon_z \equiv \unc{z}/z$, we have:
\begin{equation}
    \mathrm{Cov}(f_{ai}, f_{aj}) = \left[\epsilon_{R,a}^2\delta_{ij} + \left(\epsilon_{\eta,a}^2 + \epsilon_{\bar{g}, a}^2\right)\delta_{S_iS_j}\right] f_{ai}f_{aj} + \unc{f_{\mathrm{map},i}}^2\delta_{ij}.
\end{equation}
This is the result we use in Section~\ref{sec:uncertainty}.

\section[]{Details on the Uncertainty Estimates}\label{app:responsivity}

\begin{figure*}
    {\footnotesize\sffamily
\begingroup
  \makeatletter
  \providecommand\color[2][]{%
    \GenericError{(gnuplot) \space\space\space\@spaces}{%
      Package color not loaded in conjunction with
      terminal option `colourtext'%
    }{See the gnuplot documentation for explanation.%
    }{Either use 'blacktext' in gnuplot or load the package
      color.sty in LaTeX.}%
    \renewcommand\color[2][]{}%
  }%
  \providecommand\includegraphics[2][]{%
    \GenericError{(gnuplot) \space\space\space\@spaces}{%
      Package graphicx or graphics not loaded%
    }{See the gnuplot documentation for explanation.%
    }{The gnuplot epslatex terminal needs graphicx.sty or graphics.sty.}%
    \renewcommand\includegraphics[2][]{}%
  }%
  \providecommand\rotatebox[2]{#2}%
  \@ifundefined{ifGPcolor}{%
    \newif\ifGPcolor
    \GPcolortrue
  }{}%
  \@ifundefined{ifGPblacktext}{%
    \newif\ifGPblacktext
    \GPblacktexttrue
  }{}%
  \let\gplgaddtomacro\g@addto@macro
  \gdef\gplbacktext{}%
  \gdef\gplfronttext{}%
  \makeatother
  \ifGPblacktext
    \def\colorrgb#1{}%
    \def\colorgray#1{}%
  \else
    \ifGPcolor
      \def\colorrgb#1{\color[rgb]{#1}}%
      \def\colorgray#1{\color[gray]{#1}}%
      \expandafter\def\csname LTw\endcsname{\color{white}}%
      \expandafter\def\csname LTb\endcsname{\color{black}}%
      \expandafter\def\csname LTa\endcsname{\color{black}}%
      \expandafter\def\csname LT0\endcsname{\color[rgb]{1,0,0}}%
      \expandafter\def\csname LT1\endcsname{\color[rgb]{0,1,0}}%
      \expandafter\def\csname LT2\endcsname{\color[rgb]{0,0,1}}%
      \expandafter\def\csname LT3\endcsname{\color[rgb]{1,0,1}}%
      \expandafter\def\csname LT4\endcsname{\color[rgb]{0,1,1}}%
      \expandafter\def\csname LT5\endcsname{\color[rgb]{1,1,0}}%
      \expandafter\def\csname LT6\endcsname{\color[rgb]{0,0,0}}%
      \expandafter\def\csname LT7\endcsname{\color[rgb]{1,0.3,0}}%
      \expandafter\def\csname LT8\endcsname{\color[rgb]{0.5,0.5,0.5}}%
    \else
      \def\colorrgb#1{\color{black}}%
      \def\colorgray#1{\color[gray]{#1}}%
      \expandafter\def\csname LTw\endcsname{\color{white}}%
      \expandafter\def\csname LTb\endcsname{\color{black}}%
      \expandafter\def\csname LTa\endcsname{\color{black}}%
      \expandafter\def\csname LT0\endcsname{\color{black}}%
      \expandafter\def\csname LT1\endcsname{\color{black}}%
      \expandafter\def\csname LT2\endcsname{\color{black}}%
      \expandafter\def\csname LT3\endcsname{\color{black}}%
      \expandafter\def\csname LT4\endcsname{\color{black}}%
      \expandafter\def\csname LT5\endcsname{\color{black}}%
      \expandafter\def\csname LT6\endcsname{\color{black}}%
      \expandafter\def\csname LT7\endcsname{\color{black}}%
      \expandafter\def\csname LT8\endcsname{\color{black}}%
    \fi
  \fi
    \setlength{\unitlength}{0.0500bp}%
    \ifx\gptboxheight\undefined%
      \newlength{\gptboxheight}%
      \newlength{\gptboxwidth}%
      \newsavebox{\gptboxtext}%
    \fi%
    \setlength{\fboxrule}{0.5pt}%
    \setlength{\fboxsep}{1pt}%
    \definecolor{tbcol}{rgb}{1,1,1}%
\begin{picture}(10220.00,4320.00)%
    \gplgaddtomacro\gplbacktext{%
      \csname LTb\endcsname
      \put(302,2365){\makebox(0,0)[r]{\strut{}0}}%
      \csname LTb\endcsname
      \put(302,2780){\makebox(0,0)[r]{\strut{}20}}%
      \csname LTb\endcsname
      \put(302,3196){\makebox(0,0)[r]{\strut{}40}}%
      \csname LTb\endcsname
      \put(302,3612){\makebox(0,0)[r]{\strut{}60}}%
      \csname LTb\endcsname
      \put(678,2125){\makebox(0,0){\strut{} }}%
      \csname LTb\endcsname
      \put(1023,2125){\makebox(0,0){\strut{} }}%
      \csname LTb\endcsname
      \put(1368,2125){\makebox(0,0){\strut{} }}%
      \csname LTb\endcsname
      \put(1713,2125){\makebox(0,0){\strut{} }}%
      \csname LTb\endcsname
      \put(2057,2125){\makebox(0,0){\strut{} }}%
    }%
    \gplgaddtomacro\gplfronttext{%
      \csname LTb\endcsname
      \put(6,3092){\rotatebox{-270.00}{\makebox(0,0){\strut{}$N$}}}%
      \csname LTb\endcsname
      \put(1368,1765){\makebox(0,0){\strut{} }}%
      \csname LTb\endcsname
      \put(814,3580){\makebox(0,0){\strut{}f150-PA1}}%
    }%
    \gplgaddtomacro\gplbacktext{%
      \csname LTb\endcsname
      \put(302,767){\makebox(0,0)[r]{\strut{}0}}%
      \csname LTb\endcsname
      \put(302,1223){\makebox(0,0)[r]{\strut{}20}}%
      \csname LTb\endcsname
      \put(302,1680){\makebox(0,0)[r]{\strut{}40}}%
      \csname LTb\endcsname
      \put(302,2136){\makebox(0,0)[r]{\strut{}60}}%
      \csname LTb\endcsname
      \put(678,527){\makebox(0,0){\strut{}0.9}}%
      \csname LTb\endcsname
      \put(1023,527){\makebox(0,0){\strut{}0.95}}%
      \csname LTb\endcsname
      \put(1368,527){\makebox(0,0){\strut{}1}}%
      \csname LTb\endcsname
      \put(1713,527){\makebox(0,0){\strut{}1.05}}%
      \csname LTb\endcsname
      \put(2057,527){\makebox(0,0){\strut{}1.1}}%
    }%
    \gplgaddtomacro\gplfronttext{%
      \csname LTb\endcsname
      \put(6,1565){\rotatebox{-270.00}{\makebox(0,0){\strut{}$N$}}}%
      \csname LTb\endcsname
      \put(1368,167){\makebox(0,0){\strut{} }}%
      \csname LTb\endcsname
      \put(814,2125){\makebox(0,0){\strut{}f150-PA2}}%
    }%
    \gplgaddtomacro\gplbacktext{%
      \csname LTb\endcsname
      \put(2233,2365){\makebox(0,0)[r]{\strut{} }}%
      \csname LTb\endcsname
      \put(2233,2780){\makebox(0,0)[r]{\strut{} }}%
      \csname LTb\endcsname
      \put(2233,3196){\makebox(0,0)[r]{\strut{} }}%
      \csname LTb\endcsname
      \put(2233,3612){\makebox(0,0)[r]{\strut{} }}%
      \csname LTb\endcsname
      \put(2614,2125){\makebox(0,0){\strut{} }}%
      \csname LTb\endcsname
      \put(2965,2125){\makebox(0,0){\strut{} }}%
      \csname LTb\endcsname
      \put(3317,2125){\makebox(0,0){\strut{} }}%
      \csname LTb\endcsname
      \put(3668,2125){\makebox(0,0){\strut{} }}%
      \csname LTb\endcsname
      \put(4019,2125){\makebox(0,0){\strut{} }}%
    }%
    \gplgaddtomacro\gplfronttext{%
      \csname LTb\endcsname
      \put(2157,3092){\rotatebox{-270.00}{\makebox(0,0){\strut{}}}}%
      \csname LTb\endcsname
      \put(3316,1765){\makebox(0,0){\strut{} }}%
      \csname LTb\endcsname
      \put(2763,3580){\makebox(0,0){\strut{}f090-PA3}}%
    }%
    \gplgaddtomacro\gplbacktext{%
      \csname LTb\endcsname
      \put(2233,767){\makebox(0,0)[r]{\strut{} }}%
      \csname LTb\endcsname
      \put(2233,1223){\makebox(0,0)[r]{\strut{} }}%
      \csname LTb\endcsname
      \put(2233,1680){\makebox(0,0)[r]{\strut{} }}%
      \csname LTb\endcsname
      \put(2233,2136){\makebox(0,0)[r]{\strut{} }}%
      \csname LTb\endcsname
      \put(2614,527){\makebox(0,0){\strut{}0.9}}%
      \csname LTb\endcsname
      \put(2965,527){\makebox(0,0){\strut{}0.95}}%
      \csname LTb\endcsname
      \put(3317,527){\makebox(0,0){\strut{}1}}%
      \csname LTb\endcsname
      \put(3668,527){\makebox(0,0){\strut{}1.05}}%
      \csname LTb\endcsname
      \put(4019,527){\makebox(0,0){\strut{}1.1}}%
    }%
    \gplgaddtomacro\gplfronttext{%
      \csname LTb\endcsname
      \put(2157,1565){\rotatebox{-270.00}{\makebox(0,0){\strut{}}}}%
      \csname LTb\endcsname
      \put(3316,167){\makebox(0,0){\strut{} }}%
      \csname LTb\endcsname
      \put(2763,2125){\makebox(0,0){\strut{}f150-PA3}}%
    }%
    \gplgaddtomacro\gplbacktext{%
      \csname LTb\endcsname
      \put(4199,2365){\makebox(0,0)[r]{\strut{} }}%
      \csname LTb\endcsname
      \put(4199,2780){\makebox(0,0)[r]{\strut{} }}%
      \csname LTb\endcsname
      \put(4199,3196){\makebox(0,0)[r]{\strut{} }}%
      \csname LTb\endcsname
      \put(4199,3612){\makebox(0,0)[r]{\strut{} }}%
      \csname LTb\endcsname
      \put(4581,2125){\makebox(0,0){\strut{} }}%
      \csname LTb\endcsname
      \put(4932,2125){\makebox(0,0){\strut{} }}%
      \csname LTb\endcsname
      \put(5283,2125){\makebox(0,0){\strut{} }}%
      \csname LTb\endcsname
      \put(5634,2125){\makebox(0,0){\strut{} }}%
      \csname LTb\endcsname
      \put(5985,2125){\makebox(0,0){\strut{} }}%
    }%
    \gplgaddtomacro\gplfronttext{%
      \csname LTb\endcsname
      \put(4124,3092){\rotatebox{-270.00}{\makebox(0,0){\strut{}}}}%
      \csname LTb\endcsname
      \put(5283,1765){\makebox(0,0){\strut{} }}%
      \csname LTb\endcsname
      \put(4729,3580){\makebox(0,0){\strut{}f150-PA4}}%
    }%
    \gplgaddtomacro\gplbacktext{%
      \csname LTb\endcsname
      \put(4199,767){\makebox(0,0)[r]{\strut{} }}%
      \csname LTb\endcsname
      \put(4199,1223){\makebox(0,0)[r]{\strut{} }}%
      \csname LTb\endcsname
      \put(4199,1680){\makebox(0,0)[r]{\strut{} }}%
      \csname LTb\endcsname
      \put(4199,2136){\makebox(0,0)[r]{\strut{} }}%
      \csname LTb\endcsname
      \put(4581,527){\makebox(0,0){\strut{}0.9}}%
      \csname LTb\endcsname
      \put(4932,527){\makebox(0,0){\strut{}0.95}}%
      \csname LTb\endcsname
      \put(5283,527){\makebox(0,0){\strut{}1}}%
      \csname LTb\endcsname
      \put(5634,527){\makebox(0,0){\strut{}1.05}}%
      \csname LTb\endcsname
      \put(5985,527){\makebox(0,0){\strut{}1.1}}%
    }%
    \gplgaddtomacro\gplfronttext{%
      \csname LTb\endcsname
      \put(4124,1565){\rotatebox{-270.00}{\makebox(0,0){\strut{}}}}%
      \csname LTb\endcsname
      \put(5283,167){\makebox(0,0){\strut{}Normalised Flux Density}}%
      \csname LTb\endcsname
      \put(4729,2125){\makebox(0,0){\strut{}f220-PA4}}%
    }%
    \gplgaddtomacro\gplbacktext{%
      \csname LTb\endcsname
      \put(6166,2365){\makebox(0,0)[r]{\strut{} }}%
      \csname LTb\endcsname
      \put(6166,2780){\makebox(0,0)[r]{\strut{} }}%
      \csname LTb\endcsname
      \put(6166,3196){\makebox(0,0)[r]{\strut{} }}%
      \csname LTb\endcsname
      \put(6166,3612){\makebox(0,0)[r]{\strut{} }}%
      \csname LTb\endcsname
      \put(6547,2125){\makebox(0,0){\strut{} }}%
      \csname LTb\endcsname
      \put(6898,2125){\makebox(0,0){\strut{} }}%
      \csname LTb\endcsname
      \put(7250,2125){\makebox(0,0){\strut{} }}%
      \csname LTb\endcsname
      \put(7601,2125){\makebox(0,0){\strut{} }}%
      \csname LTb\endcsname
      \put(7952,2125){\makebox(0,0){\strut{} }}%
    }%
    \gplgaddtomacro\gplfronttext{%
      \csname LTb\endcsname
      \put(6090,3092){\rotatebox{-270.00}{\makebox(0,0){\strut{}}}}%
      \csname LTb\endcsname
      \put(7250,1765){\makebox(0,0){\strut{} }}%
      \csname LTb\endcsname
      \put(6696,3580){\makebox(0,0){\strut{}f090-PA5}}%
    }%
    \gplgaddtomacro\gplbacktext{%
      \csname LTb\endcsname
      \put(6166,767){\makebox(0,0)[r]{\strut{} }}%
      \csname LTb\endcsname
      \put(6166,1223){\makebox(0,0)[r]{\strut{} }}%
      \csname LTb\endcsname
      \put(6166,1680){\makebox(0,0)[r]{\strut{} }}%
      \csname LTb\endcsname
      \put(6166,2136){\makebox(0,0)[r]{\strut{} }}%
      \csname LTb\endcsname
      \put(6547,527){\makebox(0,0){\strut{}0.9}}%
      \csname LTb\endcsname
      \put(6898,527){\makebox(0,0){\strut{}0.95}}%
      \csname LTb\endcsname
      \put(7250,527){\makebox(0,0){\strut{}1}}%
      \csname LTb\endcsname
      \put(7601,527){\makebox(0,0){\strut{}1.05}}%
      \csname LTb\endcsname
      \put(7952,527){\makebox(0,0){\strut{}1.1}}%
    }%
    \gplgaddtomacro\gplfronttext{%
      \csname LTb\endcsname
      \put(6090,1565){\rotatebox{-270.00}{\makebox(0,0){\strut{}}}}%
      \csname LTb\endcsname
      \put(7250,167){\makebox(0,0){\strut{} }}%
      \csname LTb\endcsname
      \put(6696,2125){\makebox(0,0){\strut{}f150-PA5}}%
    }%
    \gplgaddtomacro\gplbacktext{%
      \csname LTb\endcsname
      \put(8132,2365){\makebox(0,0)[r]{\strut{} }}%
      \csname LTb\endcsname
      \put(8132,2780){\makebox(0,0)[r]{\strut{} }}%
      \csname LTb\endcsname
      \put(8132,3196){\makebox(0,0)[r]{\strut{} }}%
      \csname LTb\endcsname
      \put(8132,3612){\makebox(0,0)[r]{\strut{} }}%
      \csname LTb\endcsname
      \put(8514,2125){\makebox(0,0){\strut{} }}%
      \csname LTb\endcsname
      \put(8865,2125){\makebox(0,0){\strut{} }}%
      \csname LTb\endcsname
      \put(9216,2125){\makebox(0,0){\strut{} }}%
      \csname LTb\endcsname
      \put(9567,2125){\makebox(0,0){\strut{} }}%
      \csname LTb\endcsname
      \put(9919,2125){\makebox(0,0){\strut{} }}%
    }%
    \gplgaddtomacro\gplfronttext{%
      \csname LTb\endcsname
      \put(8057,3092){\rotatebox{-270.00}{\makebox(0,0){\strut{}}}}%
      \csname LTb\endcsname
      \put(9216,1765){\makebox(0,0){\strut{} }}%
      \csname LTb\endcsname
      \put(8662,3580){\makebox(0,0){\strut{}f090-PA6}}%
    }%
    \gplgaddtomacro\gplbacktext{%
      \csname LTb\endcsname
      \put(8132,767){\makebox(0,0)[r]{\strut{} }}%
      \csname LTb\endcsname
      \put(8132,1223){\makebox(0,0)[r]{\strut{} }}%
      \csname LTb\endcsname
      \put(8132,1680){\makebox(0,0)[r]{\strut{} }}%
      \csname LTb\endcsname
      \put(8132,2136){\makebox(0,0)[r]{\strut{} }}%
      \csname LTb\endcsname
      \put(8514,527){\makebox(0,0){\strut{}0.9}}%
      \csname LTb\endcsname
      \put(8865,527){\makebox(0,0){\strut{}0.95}}%
      \csname LTb\endcsname
      \put(9216,527){\makebox(0,0){\strut{}1}}%
      \csname LTb\endcsname
      \put(9567,527){\makebox(0,0){\strut{}1.05}}%
      \csname LTb\endcsname
      \put(9919,527){\makebox(0,0){\strut{}1.1}}%
    }%
    \gplgaddtomacro\gplfronttext{%
      \csname LTb\endcsname
      \put(8057,1565){\rotatebox{-270.00}{\makebox(0,0){\strut{}}}}%
      \csname LTb\endcsname
      \put(9216,167){\makebox(0,0){\strut{} }}%
      \csname LTb\endcsname
      \put(8662,2125){\makebox(0,0){\strut{}f150-PA6}}%
    }%
    \gplgaddtomacro\gplbacktext{%
    }%
    \gplgaddtomacro\gplfronttext{%
      \csname LTb\endcsname
      \put(2088,4056){\makebox(0,0)[r]{\strut{}Uranus, all}}%
      \csname LTb\endcsname
      \put(4601,4056){\makebox(0,0)[r]{\strut{}Uranus best fit, all}}%
      \csname LTb\endcsname
      \put(7113,4056){\makebox(0,0)[r]{\strut{}Uranus, per season}}%
      \csname LTb\endcsname
      \put(9626,4056){\makebox(0,0)[r]{\strut{}\nebulaone, all}}%
    }%
    \gplbacktext
    \put(0,0){\includegraphics[width={511.00bp},height={216.00bp}]{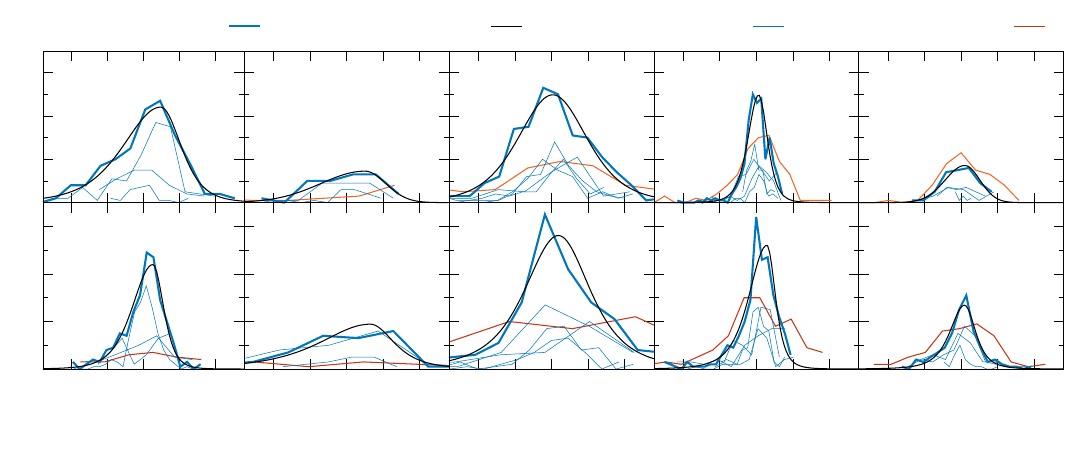}}%
    \gplfronttext
  \end{picture}%
\endgroup
}
    \caption{Distributions of light curve fluxes for all frequency--arrays. 
    All Uranus observations (heavy blue line) are used for the principal uncertainty measurement by fitting a skewed Student's $t$ distribution (black line). 
    Distributions from individual seasons are shown for reference (light blue) and show overall agreement with the full distribution, though in some cases there are too few data to get a meaningful estimate, which is why we combine all seasons for our error estimate. 
    Data from observations of the planetary nebula \nebulaone are also shown; these are not available for f150--PA1, and for several other frequency--arrays the data are not numerous enough to get a precise measurement of the distribution.}
    \label{fig:responsivity_all_hist}
\end{figure*}

\begin{figure*}
    {\footnotesize\sffamily
\begingroup
  \makeatletter
  \providecommand\color[2][]{%
    \GenericError{(gnuplot) \space\space\space\@spaces}{%
      Package color not loaded in conjunction with
      terminal option `colourtext'%
    }{See the gnuplot documentation for explanation.%
    }{Either use 'blacktext' in gnuplot or load the package
      color.sty in LaTeX.}%
    \renewcommand\color[2][]{}%
  }%
  \providecommand\includegraphics[2][]{%
    \GenericError{(gnuplot) \space\space\space\@spaces}{%
      Package graphicx or graphics not loaded%
    }{See the gnuplot documentation for explanation.%
    }{The gnuplot epslatex terminal needs graphicx.sty or graphics.sty.}%
    \renewcommand\includegraphics[2][]{}%
  }%
  \providecommand\rotatebox[2]{#2}%
  \@ifundefined{ifGPcolor}{%
    \newif\ifGPcolor
    \GPcolortrue
  }{}%
  \@ifundefined{ifGPblacktext}{%
    \newif\ifGPblacktext
    \GPblacktexttrue
  }{}%
  \let\gplgaddtomacro\g@addto@macro
  \gdef\gplbacktext{}%
  \gdef\gplfronttext{}%
  \makeatother
  \ifGPblacktext
    \def\colorrgb#1{}%
    \def\colorgray#1{}%
  \else
    \ifGPcolor
      \def\colorrgb#1{\color[rgb]{#1}}%
      \def\colorgray#1{\color[gray]{#1}}%
      \expandafter\def\csname LTw\endcsname{\color{white}}%
      \expandafter\def\csname LTb\endcsname{\color{black}}%
      \expandafter\def\csname LTa\endcsname{\color{black}}%
      \expandafter\def\csname LT0\endcsname{\color[rgb]{1,0,0}}%
      \expandafter\def\csname LT1\endcsname{\color[rgb]{0,1,0}}%
      \expandafter\def\csname LT2\endcsname{\color[rgb]{0,0,1}}%
      \expandafter\def\csname LT3\endcsname{\color[rgb]{1,0,1}}%
      \expandafter\def\csname LT4\endcsname{\color[rgb]{0,1,1}}%
      \expandafter\def\csname LT5\endcsname{\color[rgb]{1,1,0}}%
      \expandafter\def\csname LT6\endcsname{\color[rgb]{0,0,0}}%
      \expandafter\def\csname LT7\endcsname{\color[rgb]{1,0.3,0}}%
      \expandafter\def\csname LT8\endcsname{\color[rgb]{0.5,0.5,0.5}}%
    \else
      \def\colorrgb#1{\color{black}}%
      \def\colorgray#1{\color[gray]{#1}}%
      \expandafter\def\csname LTw\endcsname{\color{white}}%
      \expandafter\def\csname LTb\endcsname{\color{black}}%
      \expandafter\def\csname LTa\endcsname{\color{black}}%
      \expandafter\def\csname LT0\endcsname{\color{black}}%
      \expandafter\def\csname LT1\endcsname{\color{black}}%
      \expandafter\def\csname LT2\endcsname{\color{black}}%
      \expandafter\def\csname LT3\endcsname{\color{black}}%
      \expandafter\def\csname LT4\endcsname{\color{black}}%
      \expandafter\def\csname LT5\endcsname{\color{black}}%
      \expandafter\def\csname LT6\endcsname{\color{black}}%
      \expandafter\def\csname LT7\endcsname{\color{black}}%
      \expandafter\def\csname LT8\endcsname{\color{black}}%
    \fi
  \fi
    \setlength{\unitlength}{0.0500bp}%
    \ifx\gptboxheight\undefined%
      \newlength{\gptboxheight}%
      \newlength{\gptboxwidth}%
      \newsavebox{\gptboxtext}%
    \fi%
    \setlength{\fboxrule}{0.5pt}%
    \setlength{\fboxsep}{1pt}%
    \definecolor{tbcol}{rgb}{1,1,1}%
\begin{picture}(10220.00,3600.00)%
    \gplgaddtomacro\gplbacktext{%
      \csname LTb\endcsname
      \put(793,809){\makebox(0,0)[r]{\strut{}$0$}}%
      \csname LTb\endcsname
      \put(793,1315){\makebox(0,0)[r]{\strut{}$0.05$}}%
      \csname LTb\endcsname
      \put(793,1821){\makebox(0,0)[r]{\strut{}$0.1$}}%
      \csname LTb\endcsname
      \put(793,2327){\makebox(0,0)[r]{\strut{}$0.15$}}%
      \csname LTb\endcsname
      \put(793,2834){\makebox(0,0)[r]{\strut{}$0.2$}}%
      \csname LTb\endcsname
      \put(793,3340){\makebox(0,0)[r]{\strut{}$0.25$}}%
      \csname LTb\endcsname
      \put(1357,708){\rotatebox{45.00}{\makebox(0,0)[r]{\strut{}f150-PA1}}}%
      \csname LTb\endcsname
      \put(2282,708){\rotatebox{45.00}{\makebox(0,0)[r]{\strut{}f150-PA2}}}%
      \csname LTb\endcsname
      \put(3208,708){\rotatebox{45.00}{\makebox(0,0)[r]{\strut{}f090-PA3}}}%
      \csname LTb\endcsname
      \put(4133,708){\rotatebox{45.00}{\makebox(0,0)[r]{\strut{}f150-PA3}}}%
      \csname LTb\endcsname
      \put(5059,708){\rotatebox{45.00}{\makebox(0,0)[r]{\strut{}f150-PA4}}}%
      \csname LTb\endcsname
      \put(5984,708){\rotatebox{45.00}{\makebox(0,0)[r]{\strut{}f220-PA4}}}%
      \csname LTb\endcsname
      \put(6910,708){\rotatebox{45.00}{\makebox(0,0)[r]{\strut{}f090-PA5}}}%
      \csname LTb\endcsname
      \put(7835,708){\rotatebox{45.00}{\makebox(0,0)[r]{\strut{}f150-PA5}}}%
      \csname LTb\endcsname
      \put(8761,708){\rotatebox{45.00}{\makebox(0,0)[r]{\strut{}f090-PA6}}}%
      \csname LTb\endcsname
      \put(9686,708){\rotatebox{45.00}{\makebox(0,0)[r]{\strut{}f150-PA6}}}%
    }%
    \gplgaddtomacro\gplfronttext{%
      \csname LTb\endcsname
      \put(9348,3124){\makebox(0,0)[r]{\strut{}Skewed Student's $t$, Uranus, all seasons}}%
      \csname LTb\endcsname
      \put(9348,2884){\makebox(0,0)[r]{\strut{}Skewed Student's $t$, Uranus, per season}}%
      \csname LTb\endcsname
      \put(9348,2645){\makebox(0,0)[r]{\strut{}Normal, Uranus, all seasons}}%
      \csname LTb\endcsname
      \put(195,2074){\rotatebox{-270.00}{\makebox(0,0){\strut{}$\epsilon_R$}}}%
    }%
    \gplbacktext
    \put(0,0){\includegraphics[width={511.00bp},height={180.00bp}]{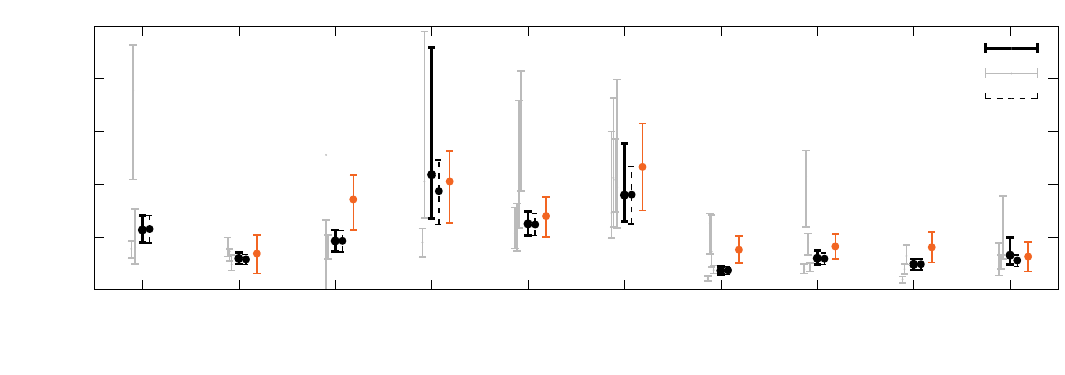}}%
    \gplfronttext
  \end{picture}%
\endgroup
}
    \caption{Estimates of the responsivity error from best-fit widths of the normalised distributions of the Uranus and \nebulaone light curves, corrected for the map-based uncertainty as per Equation~\ref{eq:distribution_correction}. 
    Errorbars are obtained from bootstrap resampling (see text). 
    The results based on the skewed Student's $t$ distribution (heavy black lines) are used as the main estimate for the responsivity uncertainty $\eta_{R,a}$ (see Table~\ref{tab:error_summary}. 
    They are similar to those based on the normal distribution (dashed black line). 
    Thin grey lines show results when individual seasons of data are fit. 
    They exhibit significant scatter, but in some seasons there are few points in the light curves, so we consider the width of the full, all-season light curves to be more reliable. 
    Finally, results based on a normal-distribution fit to \nebulaone are shown in orange for comparison; note that there were no observations of \nebulaone with f150--PA1.}
    \label{fig:responsivity_err_all}
\end{figure*}

\subsection{Responsivity Uncertainty Estimates from Uranus and \nebulaone}\label{app:uranus_responsivity}

Our light curves for Uranus were made with a specialised planet map-making code suitable for bright objects.
The procedure, described in detail in \citeauthor{lungu/etal:2022}~(\citeyear{lungu/etal:2022}; see also \citealt{naess/etal:2025}), involves estimating the map noise from a region beyond a $12'$ disc centred on the planet to best recover the signal within the $12'$ disc.
We reject maps if: (1) the hits map is zero at the location of the planet; (2) Uranus is $\le 15'$ from the edge of the observing region; (3) the map pixel noise at the location of the planet is $> 4000\,\upmu\mathrm{K}$ (in CMB temperature units); or (3) the rms of the map within a $6'$-radius region after masking the planet is $> 1.6$ the mean pixel noise within that same region.
Here, `pixel noise' is the uncertainty in a given pixel determined during map making, and is approximately inversely proportional to the square root of the number of hits.
The third criterion rejects very noisy observations, and the fourth rejects observations where the map noise estimate described above has failed (since the noise around the planet should be nearly Gaussian, by design).
The flux is then extracted with a matched filter in the same way as described in Sec.~\ref{ssec:matched_filtering}, and normalised using the square of the Earth--Uranus distance to an effective distance of 19\,AU.

As explained in Section~\ref{ssec:responsivity_err}, we model the responsivity uncertainty by fitting the distribution of fluxes with a skewed Student's $t$ distribution of \citet{hansen/etal:1994}, which has the following form:
\begin{equation}
    g_s(f) = \begin{cases}
        bc \left[1 + \frac{1}{\eta_s - 2}\left(\frac{bz + a}{1 - \lambda_s}\right)^2\right]^{-(\eta_s + 1)/2} & z < -a/b, \\
        bc \left[1 + \frac{1}{\eta_s - 2}\left(\frac{bz + a}{1 + \lambda_s}\right)^2\right]^{-(\eta_s + 1)/2} & z \ge -a/b,
    \end{cases} \\
\end{equation}
where
\begin{eqnarray}
    z &=& \frac{f - \mu_s}{\sigma_s}, \\
    c &=& \frac{\Gamma\!\left(\frac{\eta_s + 1}{2}\right)}{\sqrt{\pi\left(\eta_s - 2\right)}\,\Gamma\!\left(\frac{\eta_s}{2}\right)}, \\
    a &=& 4 \lambda_s c \left(\frac{\eta_s - 2}{\eta_s - 1}\right), \\
    b &=& \sqrt{1 + 3\lambda_s^2 - a^2}.
\end{eqnarray}
The four parameters determining the distribution are $\mu_s$ (mean), $\sigma_s$ (width), $\eta_s$ (heaviness of the tails), $\lambda_s$ (amount of asymmetry); $\Gamma(x)$ is the usual gamma function. Allowed values for the tail heaviness are $2 < \eta_s < \infty$---if $\eta_s \le 2$ the variance is undefined, and as $\eta_s \rightarrow \infty$ the distribution reduces to the normal distribution if $\lambda_s = 0$---and allowed values for the skewness are $-1 < \lambda_s < 1$, where $\lambda_s = 0$ indicates perfect symmetry. 
Under these conditions, \citet{hansen/etal:1994} shows that this is a proper density function; i.e., in addition to being continuous it has finite normalisation ($\int_{-\infty}^{\infty} g_s(x) = 1$).

For each frequency--array and for each of Uranus and \nebulaone, we divide the light curve by its mean value to obtain a distribution centred on unity, and then obtain the best fit of $g_s(f)$ to this distribution using the Python \texttt{arch} package. 
To estimate the uncertainty of the fit parameters, we use the bootstrap method (i.e., randomly resampling the data with replacement; \citealt[][\S15.6]{press/etal:1992}) with \responsivitynumbootstrap iterations, and report the range of the 68th percentile as our fit uncertainties.  
For comparison, we also fit a normal distribution, with width $\sigma_n$, also using the \texttt{arch} package and bootstrapped uncertainties. 
These fits are done on the full light curves spanning all available observing seasons, though it is possible, in principle, that the noise properties of a frequency--array could change between observing seasons due to changes in the instrument such as receiver upgrades or mirror refocussing. 
We therefore also run the fits on individual seasons as well, but since some seasons have too few data points to obtain reliable fits, we use the full light curves for the main results. 
In some bootstrap iterations, the skewed distribution fit fails to converge. 
This is more common for the fits to \nebulaone, which has fewer, noisier data, where it affects \bootstraptypicalfailure of the iterations (with f090--PA3 being an outlier with a \bootstrapmaximumfailure failure rate). 
We discard these failed fits from our results.

In addition to noise from the uncertainty in the responsivity, the light curves contain noise from the match-filtered maps, $\unc{f_{\mathrm{map},i}}$. 
The best-fit width of the distribution contains contributions of both these uncertainties. 
Ignoring the gain and \Planck-based uncertainties (since they are fully covariant across a season), Equation~\ref{eq:flux_covariance} suggests that these two sources of error approximately add in quadrature. 
To obtain an estimate for the responsivity uncertainty, we therefore correct for the presence of the map-based uncertainty using the mean map flux uncertainty, $\overline{\err{f}}_{\mathrm{map},i}$, normalised by the mean flux $\overline{f_i}$:
\begin{equation}\label{eq:distribution_correction}
    \epsilon_R = \sqrt{\sigma^2 - \left(\frac{\overline{\err{f}}_{\mathrm{map},i}}{\bar{f_i}}\right)^2},
\end{equation}
where $\sigma$ is either $\sigma_s$ or $\sigma_n$, as the case may be. We estimate the error on $\epsilon_R$ by adding the error on $\sigma$ and the normalised standard deviation of $\err{f_{\mathrm{map}, i}}$ in quadrature. In the case of Uranus, $\sigma \gg \overline{\err{f}}_{\mathrm{map},i} / \bar{f_i}$ so the correction is negligible, but it is significant for \nebulaone.

Best-fitting results are provided in Table~\ref{tab:responsivity_err} and plotted in Figure~\ref{fig:responsivity_all_hist}, and derived responsivity uncertainty estimates are visualised in Figure~\ref{fig:responsivity_err_all}. Note that no observations of \nebulaone were made when PA1 was installed.\footnote{The other, dimmer, planetary nebula in our sample, \nebulatwo, also had no observations with PA1, or with PA3, so adding it to the analysis would not have filled in this gap.}
Several features of the results deserve comment:
\begin{enumerate}
    \item The best-fitting widths of the skewed Student's $t$ and normal distributions, $\sigma_s$ and $\sigma_n$, respectively, are the same for the Uranus data, with the exception of the relatively noisy f150--PA3. 
    We therefore adopt the skewed Student's $t$ width for our estimate of $\epsilon_R$ and note that it can be used even if one is approximating the uncertainties as normally distributed.
    \item All of the frequency--array distributions from the Uranus light curves are significantly non-normal, with the exception of f090--PA6.
    \item The distribution widths from \nebulaone are consistent with those from Uranus, but in several cases are ${\sim}1\sigma$ larger (f090--PA3, f090--PA5, f150--PA5, f090--PA6). 
    It is not clear what the explanation for this is, if it is real.
    \item A visual inspection of Figure~\ref{fig:responsivity_all_hist} shows that the skewed Student's $t$ distributions represent the Uranus data well, and so we suggest that they could be suitable for detailed noise modelling of the light curves if that is needed. 
    However, we note that the best fitting tail heaviness, $\eta_s$, and asymmetry, $\lambda_s$, values from \nebulaone are often in tension with those from Uranus. We attribute this to the lower quality of the nebula data, which are lower signal to noise and in some cases have few data points. 
\end{enumerate}

\begin{table*}
    \caption{Best-fitting distribution parameters to responsivity calibrator light curves}
    {\tablefont\begin{tabular}{c|r|rrr|r|r|rrr|r}
  \toprule
  & \multicolumn{5}{c|}{Uranus} & \multicolumn{5}{c}{\nebulaone} \\
  & \multicolumn{1}{c|}{$N$} & \multicolumn{3}{c|}{Skewed Student's $t$} & \multicolumn{1}{c|}{Normal} & \multicolumn{1}{c|}{$N$} & \multicolumn{3}{c|}{Skewed Student's $t$} & Normal \\
  & \multicolumn{1}{c|}{} & $\epsilon_R$ & $\eta_s$ & \multicolumn{1}{c|}{$\lambda_s$} & \multicolumn{1}{c|}{$\epsilon_R$} & \multicolumn{1}{c|}{} & $\epsilon_R$ & $\eta_s$ & \multicolumn{1}{c|}{$\lambda_s$} & $\epsilon_R$\\
\hline
  f150--PA1 & 233 &    $0.06_{+0.01}^{+0.01}$ &        $5_{-1}^{+4}$ & $-0.30_{-0.07}^{+0.08}$ &    $0.06_{+0.01}^{+0.01}$ &   0 &                  --- &                     --- &                       --- &                       --- \\
  f150--PA2 & 275 & $0.030_{+0.005}^{+0.006}$ &        $5_{-1}^{+3}$ & $-0.31_{-0.08}^{+0.07}$ & $0.029_{+0.005}^{+0.005}$ &  28 & $0.03_{+0.02}^{+0.02}$ &                     --- &       $0.0_{-0.5}^{+0.3}$ &    $0.03_{+0.02}^{+0.02}$ \\
  f090--PA3 &  52 &    $0.05_{+0.01}^{+0.01}$ &                  --- &    $-0.4_{-0.2}^{+0.1}$ &    $0.05_{+0.01}^{+0.01}$ &  17 & $0.08_{+0.03}^{+0.02}$ &          $10_{-2}^{+2}$ &                    $-1.0$ &    $0.09_{+0.03}^{+0.02}$ \\
  f150--PA3 &  58 &    $0.11_{+0.04}^{+0.12}$ & $2.8_{-0.7}^{+30.0}$ &    $-0.4_{-0.2}^{+0.4}$ &    $0.09_{+0.03}^{+0.03}$ &  10 & $0.10_{+0.04}^{+0.03}$ &        $13_{-1}^{+234}$ &             $1_{-2}^{-0}$ &    $0.10_{+0.04}^{+0.03}$ \\
  f150--PA4 & 317 &    $0.06_{+0.01}^{+0.01}$ &        $5_{-1}^{+2}$ & $-0.01_{-0.08}^{+0.07}$ &    $0.06_{+0.01}^{+0.01}$ &  84 & $0.07_{+0.02}^{+0.02}$ &                     --- &      $-0.3_{-0.2}^{+0.1}$ &    $0.07_{+0.02}^{+0.02}$ \\
  f220--PA4 & 231 &    $0.09_{+0.03}^{+0.05}$ &  $2.8_{-0.5}^{+1.2}$ & $-0.03_{-0.12}^{+0.08}$ &    $0.09_{+0.03}^{+0.03}$ &  90 & $0.12_{+0.04}^{+0.04}$ &                     --- &      $-0.6_{-0.1}^{+0.1}$ &    $0.12_{+0.04}^{+0.04}$ \\
  f090--PA5 & 315 & $0.018_{+0.004}^{+0.004}$ &        $5_{-1}^{+2}$ & $-0.10_{-0.09}^{+0.08}$ & $0.018_{+0.004}^{+0.004}$ & 155 & $0.04_{+0.01}^{+0.02}$ &     $3.0_{-0.5}^{+1.2}$ &      $-0.3_{-0.1}^{+0.1}$ &    $0.04_{+0.01}^{+0.01}$ \\
  f150--PA5 & 335 & $0.030_{+0.006}^{+0.007}$ &  $3.7_{-0.6}^{+1.0}$ & $-0.36_{-0.08}^{+0.07}$ & $0.029_{+0.006}^{+0.005}$ & 150 & $0.04_{+0.01}^{+0.01}$ &        $13_{-6}^{+136}$ &      $-0.3_{-0.2}^{+0.1}$ &    $0.04_{+0.01}^{+0.01}$ \\
  f090--PA6 &  66 & $0.024_{+0.005}^{+0.005}$ &                  --- &    $-0.1_{-0.2}^{+0.2}$ & $0.024_{+0.006}^{+0.005}$ &  90 & $0.04_{+0.01}^{+0.02}$ &     $3.3_{-0.8}^{+2.2}$ &      $-0.1_{-0.2}^{+0.2}$ &    $0.04_{+0.01}^{+0.01}$ \\
  f150--PA6 & 137 & $0.033_{+0.009}^{+0.017}$ &  $2.9_{-0.7}^{+1.7}$ & $-0.14_{-0.09}^{+0.10}$ & $0.028_{+0.006}^{+0.005}$ &  88 & $0.03_{+0.01}^{+0.02}$ &           $6_{-2}^{+9}$ &      $-0.2_{-0.2}^{+0.2}$ &    $0.03_{+0.01}^{+0.01}$
\end{tabular}
}
    \begin{tabnote}
      The number of points in the light curve is indicated in the $N$ column. 
      Some best-fitting values for $\eta_s$ are large ($> 20$) and also have large uncertainties, indicating that these distributions do not have significant tails: these are indicated with a dash (---). \nebulaone was not observed when PA1 was installed, so no fit is available for f150--PA1
    \end{tabnote}
    \label{tab:responsivity_err}
\end{table*}

\subsection{Gain Uncertainty Estimates from Array Comparison}\label{app:gain_array_comparison}

\begin{figure*}
    {\footnotesize\sffamily
\begingroup
  \makeatletter
  \providecommand\color[2][]{%
    \GenericError{(gnuplot) \space\space\space\@spaces}{%
      Package color not loaded in conjunction with
      terminal option `colourtext'%
    }{See the gnuplot documentation for explanation.%
    }{Either use 'blacktext' in gnuplot or load the package
      color.sty in LaTeX.}%
    \renewcommand\color[2][]{}%
  }%
  \providecommand\includegraphics[2][]{%
    \GenericError{(gnuplot) \space\space\space\@spaces}{%
      Package graphicx or graphics not loaded%
    }{See the gnuplot documentation for explanation.%
    }{The gnuplot epslatex terminal needs graphicx.sty or graphics.sty.}%
    \renewcommand\includegraphics[2][]{}%
  }%
  \providecommand\rotatebox[2]{#2}%
  \@ifundefined{ifGPcolor}{%
    \newif\ifGPcolor
    \GPcolortrue
  }{}%
  \@ifundefined{ifGPblacktext}{%
    \newif\ifGPblacktext
    \GPblacktexttrue
  }{}%
  \let\gplgaddtomacro\g@addto@macro
  \gdef\gplbacktext{}%
  \gdef\gplfronttext{}%
  \makeatother
  \ifGPblacktext
    \def\colorrgb#1{}%
    \def\colorgray#1{}%
  \else
    \ifGPcolor
      \def\colorrgb#1{\color[rgb]{#1}}%
      \def\colorgray#1{\color[gray]{#1}}%
      \expandafter\def\csname LTw\endcsname{\color{white}}%
      \expandafter\def\csname LTb\endcsname{\color{black}}%
      \expandafter\def\csname LTa\endcsname{\color{black}}%
      \expandafter\def\csname LT0\endcsname{\color[rgb]{1,0,0}}%
      \expandafter\def\csname LT1\endcsname{\color[rgb]{0,1,0}}%
      \expandafter\def\csname LT2\endcsname{\color[rgb]{0,0,1}}%
      \expandafter\def\csname LT3\endcsname{\color[rgb]{1,0,1}}%
      \expandafter\def\csname LT4\endcsname{\color[rgb]{0,1,1}}%
      \expandafter\def\csname LT5\endcsname{\color[rgb]{1,1,0}}%
      \expandafter\def\csname LT6\endcsname{\color[rgb]{0,0,0}}%
      \expandafter\def\csname LT7\endcsname{\color[rgb]{1,0.3,0}}%
      \expandafter\def\csname LT8\endcsname{\color[rgb]{0.5,0.5,0.5}}%
    \else
      \def\colorrgb#1{\color{black}}%
      \def\colorgray#1{\color[gray]{#1}}%
      \expandafter\def\csname LTw\endcsname{\color{white}}%
      \expandafter\def\csname LTb\endcsname{\color{black}}%
      \expandafter\def\csname LTa\endcsname{\color{black}}%
      \expandafter\def\csname LT0\endcsname{\color{black}}%
      \expandafter\def\csname LT1\endcsname{\color{black}}%
      \expandafter\def\csname LT2\endcsname{\color{black}}%
      \expandafter\def\csname LT3\endcsname{\color{black}}%
      \expandafter\def\csname LT4\endcsname{\color{black}}%
      \expandafter\def\csname LT5\endcsname{\color{black}}%
      \expandafter\def\csname LT6\endcsname{\color{black}}%
      \expandafter\def\csname LT7\endcsname{\color{black}}%
      \expandafter\def\csname LT8\endcsname{\color{black}}%
    \fi
  \fi
    \setlength{\unitlength}{0.0500bp}%
    \ifx\gptboxheight\undefined%
      \newlength{\gptboxheight}%
      \newlength{\gptboxwidth}%
      \newsavebox{\gptboxtext}%
    \fi%
    \setlength{\fboxrule}{0.5pt}%
    \setlength{\fboxsep}{1pt}%
    \definecolor{tbcol}{rgb}{1,1,1}%
\begin{picture}(3600.00,3600.00)%
    \gplgaddtomacro\gplbacktext{%
      \csname LTb\endcsname
      \put(793,719){\makebox(0,0)[r]{\strut{}$0.9$}}%
      \csname LTb\endcsname
      \put(793,1102){\makebox(0,0)[r]{\strut{}$0.95$}}%
      \csname LTb\endcsname
      \put(793,1485){\makebox(0,0)[r]{\strut{}$1$}}%
      \csname LTb\endcsname
      \put(793,1868){\makebox(0,0)[r]{\strut{}$1.05$}}%
      \csname LTb\endcsname
      \put(793,2251){\makebox(0,0)[r]{\strut{}$1.1$}}%
      \csname LTb\endcsname
      \put(793,2634){\makebox(0,0)[r]{\strut{}$1.15$}}%
      \csname LTb\endcsname
      \put(793,3017){\makebox(0,0)[r]{\strut{}$1.2$}}%
      \csname LTb\endcsname
      \put(793,3400){\makebox(0,0)[r]{\strut{}$1.25$}}%
      \csname LTb\endcsname
      \put(1152,479){\makebox(0,0){\strut{}$58000$}}%
      \csname LTb\endcsname
      \put(2445,479){\makebox(0,0){\strut{}$58500$}}%
    }%
    \gplgaddtomacro\gplfronttext{%
      \csname LTb\endcsname
      \put(245,2059){\rotatebox{-270.00}{\makebox(0,0){\strut{}Ratio, f090-PA5/f090-PA6}}}%
      \csname LTb\endcsname
      \put(2186,179){\makebox(0,0){\strut{}MJD}}%
      \csname LTb\endcsname
      \put(2186,3160){\makebox(0,0){\strut{}ACT~J0455.8$-$4615}}%
    }%
    \gplbacktext
    \put(0,0){\includegraphics[width={180.00bp},height={180.00bp}]{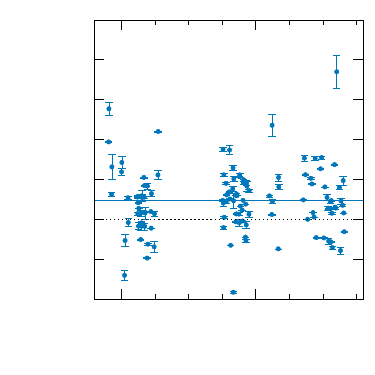}}%
    \gplfronttext
  \end{picture}%
\endgroup
\begingroup
  \makeatletter
  \providecommand\color[2][]{%
    \GenericError{(gnuplot) \space\space\space\@spaces}{%
      Package color not loaded in conjunction with
      terminal option `colourtext'%
    }{See the gnuplot documentation for explanation.%
    }{Either use 'blacktext' in gnuplot or load the package
      color.sty in LaTeX.}%
    \renewcommand\color[2][]{}%
  }%
  \providecommand\includegraphics[2][]{%
    \GenericError{(gnuplot) \space\space\space\@spaces}{%
      Package graphicx or graphics not loaded%
    }{See the gnuplot documentation for explanation.%
    }{The gnuplot epslatex terminal needs graphicx.sty or graphics.sty.}%
    \renewcommand\includegraphics[2][]{}%
  }%
  \providecommand\rotatebox[2]{#2}%
  \@ifundefined{ifGPcolor}{%
    \newif\ifGPcolor
    \GPcolortrue
  }{}%
  \@ifundefined{ifGPblacktext}{%
    \newif\ifGPblacktext
    \GPblacktexttrue
  }{}%
  \let\gplgaddtomacro\g@addto@macro
  \gdef\gplbacktext{}%
  \gdef\gplfronttext{}%
  \makeatother
  \ifGPblacktext
    \def\colorrgb#1{}%
    \def\colorgray#1{}%
  \else
    \ifGPcolor
      \def\colorrgb#1{\color[rgb]{#1}}%
      \def\colorgray#1{\color[gray]{#1}}%
      \expandafter\def\csname LTw\endcsname{\color{white}}%
      \expandafter\def\csname LTb\endcsname{\color{black}}%
      \expandafter\def\csname LTa\endcsname{\color{black}}%
      \expandafter\def\csname LT0\endcsname{\color[rgb]{1,0,0}}%
      \expandafter\def\csname LT1\endcsname{\color[rgb]{0,1,0}}%
      \expandafter\def\csname LT2\endcsname{\color[rgb]{0,0,1}}%
      \expandafter\def\csname LT3\endcsname{\color[rgb]{1,0,1}}%
      \expandafter\def\csname LT4\endcsname{\color[rgb]{0,1,1}}%
      \expandafter\def\csname LT5\endcsname{\color[rgb]{1,1,0}}%
      \expandafter\def\csname LT6\endcsname{\color[rgb]{0,0,0}}%
      \expandafter\def\csname LT7\endcsname{\color[rgb]{1,0.3,0}}%
      \expandafter\def\csname LT8\endcsname{\color[rgb]{0.5,0.5,0.5}}%
    \else
      \def\colorrgb#1{\color{black}}%
      \def\colorgray#1{\color[gray]{#1}}%
      \expandafter\def\csname LTw\endcsname{\color{white}}%
      \expandafter\def\csname LTb\endcsname{\color{black}}%
      \expandafter\def\csname LTa\endcsname{\color{black}}%
      \expandafter\def\csname LT0\endcsname{\color{black}}%
      \expandafter\def\csname LT1\endcsname{\color{black}}%
      \expandafter\def\csname LT2\endcsname{\color{black}}%
      \expandafter\def\csname LT3\endcsname{\color{black}}%
      \expandafter\def\csname LT4\endcsname{\color{black}}%
      \expandafter\def\csname LT5\endcsname{\color{black}}%
      \expandafter\def\csname LT6\endcsname{\color{black}}%
      \expandafter\def\csname LT7\endcsname{\color{black}}%
      \expandafter\def\csname LT8\endcsname{\color{black}}%
    \fi
  \fi
    \setlength{\unitlength}{0.0500bp}%
    \ifx\gptboxheight\undefined%
      \newlength{\gptboxheight}%
      \newlength{\gptboxwidth}%
      \newsavebox{\gptboxtext}%
    \fi%
    \setlength{\fboxrule}{0.5pt}%
    \setlength{\fboxsep}{1pt}%
    \definecolor{tbcol}{rgb}{1,1,1}%
\begin{picture}(2160.00,3600.00)%
    \gplgaddtomacro\gplbacktext{%
      \csname LTb\endcsname
      \put(491,479){\makebox(0,0){\strut{}$0.96$}}%
      \csname LTb\endcsname
      \put(901,479){\makebox(0,0){\strut{}$0.98$}}%
      \csname LTb\endcsname
      \put(1310,479){\makebox(0,0){\strut{}$1$}}%
      \csname LTb\endcsname
      \put(1720,479){\makebox(0,0){\strut{}$1.02$}}%
      \csname LTb\endcsname
      \put(2129,479){\makebox(0,0){\strut{}$1.04$}}%
    }%
    \gplgaddtomacro\gplfronttext{%
      \csname LTb\endcsname
      \put(296,2059){\rotatebox{-270.00}{\makebox(0,0){\strut{}AGN Index}}}%
      \csname LTb\endcsname
      \put(1310,179){\makebox(0,0){\strut{}Median Ratio, f090-PA5/f090-PA6}}%
    }%
    \gplbacktext
    \put(0,0){\includegraphics[width={108.00bp},height={180.00bp}]{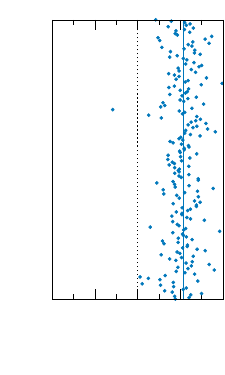}}%
    \gplfronttext
  \end{picture}%
\endgroup
\begingroup
  \makeatletter
  \providecommand\color[2][]{%
    \GenericError{(gnuplot) \space\space\space\@spaces}{%
      Package color not loaded in conjunction with
      terminal option `colourtext'%
    }{See the gnuplot documentation for explanation.%
    }{Either use 'blacktext' in gnuplot or load the package
      color.sty in LaTeX.}%
    \renewcommand\color[2][]{}%
  }%
  \providecommand\includegraphics[2][]{%
    \GenericError{(gnuplot) \space\space\space\@spaces}{%
      Package graphicx or graphics not loaded%
    }{See the gnuplot documentation for explanation.%
    }{The gnuplot epslatex terminal needs graphicx.sty or graphics.sty.}%
    \renewcommand\includegraphics[2][]{}%
  }%
  \providecommand\rotatebox[2]{#2}%
  \@ifundefined{ifGPcolor}{%
    \newif\ifGPcolor
    \GPcolortrue
  }{}%
  \@ifundefined{ifGPblacktext}{%
    \newif\ifGPblacktext
    \GPblacktexttrue
  }{}%
  \let\gplgaddtomacro\g@addto@macro
  \gdef\gplbacktext{}%
  \gdef\gplfronttext{}%
  \makeatother
  \ifGPblacktext
    \def\colorrgb#1{}%
    \def\colorgray#1{}%
  \else
    \ifGPcolor
      \def\colorrgb#1{\color[rgb]{#1}}%
      \def\colorgray#1{\color[gray]{#1}}%
      \expandafter\def\csname LTw\endcsname{\color{white}}%
      \expandafter\def\csname LTb\endcsname{\color{black}}%
      \expandafter\def\csname LTa\endcsname{\color{black}}%
      \expandafter\def\csname LT0\endcsname{\color[rgb]{1,0,0}}%
      \expandafter\def\csname LT1\endcsname{\color[rgb]{0,1,0}}%
      \expandafter\def\csname LT2\endcsname{\color[rgb]{0,0,1}}%
      \expandafter\def\csname LT3\endcsname{\color[rgb]{1,0,1}}%
      \expandafter\def\csname LT4\endcsname{\color[rgb]{0,1,1}}%
      \expandafter\def\csname LT5\endcsname{\color[rgb]{1,1,0}}%
      \expandafter\def\csname LT6\endcsname{\color[rgb]{0,0,0}}%
      \expandafter\def\csname LT7\endcsname{\color[rgb]{1,0.3,0}}%
      \expandafter\def\csname LT8\endcsname{\color[rgb]{0.5,0.5,0.5}}%
    \else
      \def\colorrgb#1{\color{black}}%
      \def\colorgray#1{\color[gray]{#1}}%
      \expandafter\def\csname LTw\endcsname{\color{white}}%
      \expandafter\def\csname LTb\endcsname{\color{black}}%
      \expandafter\def\csname LTa\endcsname{\color{black}}%
      \expandafter\def\csname LT0\endcsname{\color{black}}%
      \expandafter\def\csname LT1\endcsname{\color{black}}%
      \expandafter\def\csname LT2\endcsname{\color{black}}%
      \expandafter\def\csname LT3\endcsname{\color{black}}%
      \expandafter\def\csname LT4\endcsname{\color{black}}%
      \expandafter\def\csname LT5\endcsname{\color{black}}%
      \expandafter\def\csname LT6\endcsname{\color{black}}%
      \expandafter\def\csname LT7\endcsname{\color{black}}%
      \expandafter\def\csname LT8\endcsname{\color{black}}%
    \fi
  \fi
    \setlength{\unitlength}{0.0500bp}%
    \ifx\gptboxheight\undefined%
      \newlength{\gptboxheight}%
      \newlength{\gptboxwidth}%
      \newsavebox{\gptboxtext}%
    \fi%
    \setlength{\fboxrule}{0.5pt}%
    \setlength{\fboxsep}{1pt}%
    \definecolor{tbcol}{rgb}{1,1,1}%
\begin{picture}(3600.00,3600.00)%
    \gplgaddtomacro\gplbacktext{%
      \csname LTb\endcsname
      \put(1510,846){\makebox(0,0)[r]{\strut{}f150-PA5-f150-PA6}}%
      \csname LTb\endcsname
      \put(1510,1101){\makebox(0,0)[r]{\strut{}f150-PA4-f150-PA6}}%
      \csname LTb\endcsname
      \put(1510,1355){\makebox(0,0)[r]{\strut{}f150-PA4-f150-PA5}}%
      \csname LTb\endcsname
      \put(1510,1610){\makebox(0,0)[r]{\strut{}f150-PA2-f150-PA3}}%
      \csname LTb\endcsname
      \put(1510,1864){\makebox(0,0)[r]{\strut{}f150-PA1-f150-PA3}}%
      \csname LTb\endcsname
      \put(1510,2119){\makebox(0,0)[r]{\strut{}f150-PA1-f150-PA2}}%
      \csname LTb\endcsname
      \put(1510,2373){\makebox(0,0)[r]{\strut{}f090-PA5-f090-PA6}}%
      \csname LTb\endcsname
      \put(1611,479){\makebox(0,0){\strut{}$0.92$}}%
      \csname LTb\endcsname
      \put(2170,479){\makebox(0,0){\strut{}$0.96$}}%
      \csname LTb\endcsname
      \put(2730,479){\makebox(0,0){\strut{}$1$}}%
      \csname LTb\endcsname
      \put(3290,479){\makebox(0,0){\strut{}$1.04$}}%
    }%
    \gplgaddtomacro\gplfronttext{%
      \csname LTb\endcsname
      \put(3283,2272){\makebox(0,0){\tiny ALMA}}%
      \csname LTb\endcsname
      \put(2371,3364){\makebox(0,0)[r]{\strut{}All}}%
      \csname LTb\endcsname
      \put(2371,3124){\makebox(0,0)[r]{\strut{}s14}}%
      \csname LTb\endcsname
      \put(2371,2884){\makebox(0,0)[r]{\strut{}s15}}%
      \csname LTb\endcsname
      \put(2371,2645){\makebox(0,0)[r]{\strut{}s16}}%
      \csname LTb\endcsname
      \put(3121,3364){\makebox(0,0)[r]{\strut{}s17}}%
      \csname LTb\endcsname
      \put(3121,3124){\makebox(0,0)[r]{\strut{}s18}}%
      \csname LTb\endcsname
      \put(3121,2884){\makebox(0,0)[r]{\strut{}s19}}%
      \csname LTb\endcsname
      \put(3121,2645){\makebox(0,0)[r]{\strut{}s20}}%
      \csname LTb\endcsname
      \put(2288,179){\makebox(0,0){\strut{}Median of Median AGN Ratios}}%
    }%
    \gplbacktext
    \put(0,0){\includegraphics[width={180.00bp},height={180.00bp}]{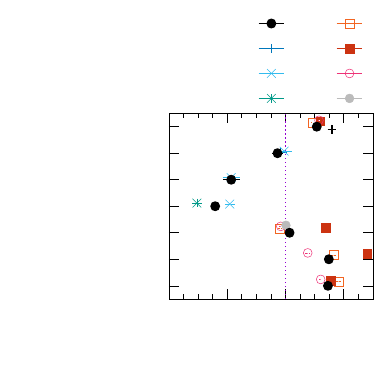}}%
    \gplfronttext
  \end{picture}%
\endgroup
}
    \caption{Gain uncertainty probes using array ratios. 
    \textit{Left:} An example ratio of two light curves: the f090-PA5 and f090-PA6 arrays are compared for ACT~J0455.8$-$4615. 
    Each array has been colour corrected to 95\,GHz based on its measured band centre (Table~\ref{table:pa-bandcentre}). 
    Although there is scatter, the median value is $>1$ (thick, horizontal blue line). 
    \textit{Centre:} The median ratio of f090-PA5 and f090-PA6 for each AGN in the sample, as dots. 
    The vertical line is the median of the medians. 
    \textit{Right:} The median of median ratios for all pairs of arrays observing at the same frequency. 
    Error bars, only visible in some of the points because of their small sizes, are $\mathrm{MADs} / \sqrt{N_{\mathrm{AGN}}}$ (see text for the definition of $\mathrm{MADs}$).
    The black point labelled `ALMA' by the f090-PA5/f090-PA6 ratio uses the data from the relative flux calibration with ALMA reported in Table~\ref{tab:alma_calibration} and is shown for comparison.}
    \label{fig:compare_array_freq}
\end{figure*}

Although blazars cannot be used as calibrators in the same manner as Uranus and bright planetary nebulae since they are highly variable, they can be used in a limited way by comparing different arrays. 
Let $f_{s,a,i}$ and $f_{s,b,i}$ be light curves of some source, $s$, taken by two different detector frequency--arrays $a$ and $b$; $i$ is the time index as usual.
After discarding any times $i$ at which only one of the two arrays observed the source, we can construct the light curve of their ratios:
\begin{equation}\label{eq:light_curve_ratio}
    r_{s,a,b,i} = \frac{f_{s,a,i}}{f_{s,b,i}},
\end{equation}
In practice, before taking the ratio, we colour correct each light curve from its array bandcentre (see Table~\ref{table:pa-bandcentre}) to nominal frequencies 95.0, 148.0 or 225.0\,GHz using a spectral index of $-0.53$ (see Section~\ref{sec:alma_crosscorr}). 
Inserting Equation~\ref{eq:flux_model} into Equation~\ref{eq:light_curve_ratio} and keeping only linear terms, we have:
\begin{equation}
    r_{s,a,b,i} = \frac{\tilde{f}_{s,a,i}}{\tilde{f}_{s,b,i}}\left[
                  1 + \left(\frac{\err{x_{ai}}}{x_{ai}} - \frac{\err{x_{bi}}}{x_{bi}}\right) + 
                  \left(\frac{\err{g_a}}{g_a} - \frac{\err{g_b}}{g_b}\right) +
                  \left(\frac{\err{R_{ai}}}{R_{ai}} - \frac{\err{R_{bi}}}{R_{bi}}\right)\right].
\end{equation}
where $\tilde{f}$ is the intrinsic flux (as opposed to the measured flux). 
As usual, we assume that the gain error is constant. 
Assuming that the errors $\err{x_{ai}}$ and $\err{R_{ai}}$ are random with a mean value of zero, their contributions average to zero if one averages over all times a source $s$ was observed:
\begin{equation}
   \langle r_{s,a,b,i}\rangle_{\!_i} = \left\langle\frac{\tilde{f}_{s,a,i}}{\tilde{f}_{s,b,i}}\right\rangle_{\!\!i}\left(1 + \frac{\err{g_a}}{g_a} - \frac{\err{g_b}}{g_b}\right),
\end{equation}
where $\langle\cdot\rangle_{\!_k}$ denotes the average over index $k$. 
With PA1--6 we have $N_{\mathrm{arr}} = 10$ array-frequency combinations (see Table~\ref{table:pa-bandcentre}), for a total of $N_{\mathrm{arr\_pair}} = 45$ possible $(a,b)$ combinations. 
There are $N_{\mathrm{freq\_pair}} = 3$ combinations of different frequencies---(f090, f150), (f090, f220) and (f150, f220)---for which $\langle\tilde{f}_{s,a,i}/\tilde{f}_{s,b,i}\rangle_{\!_i} \neq 1$. 
Thus, in principle one can solve the system of $N_{\mathrm{AGN}}\times N_{\mathrm{arr\_pair}}$ equations and for $N_{\mathrm{arr}}$ gain errors $\err{g_a}/g_a$ and $N_{\mathrm{AGN}} \times N_{\mathrm{freq\_pair}}$ mean flux ratios $\langle\tilde{f}_{s,a,i}/\tilde{f}_{s,b,i}\rangle_{\!\!_i}$. 
Another approach could be to also average over all AGN,
\begin{equation}\label{eq:compare_array_all_agn}
   \langle r_{s,a,b,i}\rangle_{\!_{i,s}} = \left\langle\frac{\tilde{f}_{s,a,i}}{\tilde{f}_{s,b,i}}\right\rangle_{\!\!i,s}\left(1 + \frac{\err{g_a}}{g_a} - \frac{\err{g_b}}{g_b}\right),
\end{equation}
and solve for $N_{\mathrm{arr\_pairs}}$ equations for $N_{\mathrm{arr}}$ gain errors and only $N_{\mathrm{freq\_pair}}$ mean flux ratios. 
In the former scheme, one would depend on an approximation that the spectral index of each source was constant in time, and in the second, that all sources have equal spectral indices. 
We investigated both of these schemes using synthetic light curves, and while we found solutions that reasonably replicated our measured $\langle r_{s,a,b,i}\rangle_{\!_{i,s}}$, it was not able to accurately recover the individual errors $\err{g_a}/g_a$. 
We defer further investigation to future study, but our preliminary investigation suggests that the system of equations is not sufficiently constrained due to the lack of overlap between PA1--3 and PA4--6 (see Figure~\ref{fig:act_timeline}); if one omits cross-frequency pairs and only uses pairs at the same frequency, then it is formally unconstrained (7 equations for 9 unknowns). 
While we cannot use this method for this paper, it would be worth investigating for the Large Aperture Telescope of the Simons Observatory given its large number of detector arrays \citep{so_collaboration:2019,so_collaboration:2025}.

Without being able to solve for the individual $\err{g_a}/g_a$ values, and without any independent and precise measurement of the spectral indices for each of the AGN, we can only approximate the gain uncertainties by examining $\langle r_{s,a,b,i}\rangle_{\!_{i,s}}$ (Equation~\ref{eq:compare_array_all_agn}) for pairs having the same nominal frequency. 
Figure~\ref{fig:compare_array_freq} shows the median of the median AGN ratio: for each AGN, we construct the light curve of the ratio of two frequency--arrays (left panel), and compute the median ratio (middle panel). 
The median of the median of all the AGN gives us our final ratio for a given frequency--array pair, with errorbars computed as $\mathrm{MADs} / \sqrt{N_{\mathrm{AGN}}}$ (right panel); here, $\mathrm{MADs}$ is the median absolute deviation (MAD) multiplied by $1.4826$, the factor that scales the MAD to one standard deviation for a normal distribution. 
We also show the ratio obtained in the ALMA relative correlation analysis for f090 (Table~\ref{tab:alma_calibration}) in this graph. 
Finally, we have done this analysis for individual seasons in addition to all seasons, since the gains can plausibly change from season to season due to changes to the beam from mirror refocussing (the $\delta_{S_iS_j}$ term in Equation~\ref{eq:flux_covariance}).  
From the right panel of Figure~\ref{fig:compare_array_freq} we can make a few observations:
\begin{enumerate}
    \item The error bars are subpercent-level; in other words, this technique gives a precise measurement of array gain calibration mismatches.
    \item The relative gains change significantly from season to season, with 2016 and 2018 having the biggest discrepancies.
    \item The f090 relative gain error inferred from the ALMA relative gain calibration is slightly larger (3\% vs. 2\%), but is reassuringly similar. Nonetheless, with our computed uncertainties it is still ${\sim}3\sigma$ different. This could indicate that the standard error (i.e., error on the mean) is not a good estimate of the precision of these measurements (an observation in tension with Point 1 above).
    \item Some arrays appear to have excellent relative calibration: f150-PA1 and f150-PA2; f150-PA4 and f150-PA5. PA3 and PA6 are therefore likely miscalibrated, although we do not have enough data to make a firm conclusion: it could simply be statistics.
\end{enumerate}

Given these results, the question is how to use them to estimate our gain uncertainties.
It should be noted that the gain errors probed here, $\err{g_a} / g_a$, are distinct from the fractional gain uncertainties, $\unc{\bar{g}_a}$---the former is a single number for each array and season, whereas the latter is a distribution.
Moreover, since we are only able to measure \textit{combinations} of the errors (Equation~\ref{eq:compare_array_all_agn}) we can only make a rough estimate of the fractional gain uncertainties for the individual array-frequencies.
Consulting the right-hand panel of Figure~\ref{fig:compare_array_freq}, we report the uncertainties in Table~\ref{tab:error_summary} as follows:
\begin{itemize}
  \item For \mbox{f090-PA5} and \mbox{f090-PA6}, we take $\unc{\bar{g}} \sim 0.02 / \sqrt{2} \sim 0.02$, i.e., we assume that each contributes equally to their combined uncertainty.
  \item Similarly, for the f150 channels we take $\unc{\bar{g}} \sim 0.04 / \sqrt{2} \sim 0.03$.
  Although, as noted above, it seems possible that most of the error comes from \mbox{f150-PA6}, given that the \mbox{f150-PA4-f150-PA5} error is small, we do not have enough information to conclude this definitively.
  Therefore, we simply assign equal uncertainty to all three of these channels.
  \item We have no measurement for \mbox{f090-PA3}, but since the \mbox{f150-PA1--3} values are similar to the \mbox{f150-PA4--6}, we hazard that \mbox{f090-PA3} is similar to \mbox{f090-PA5} and \mbox{f090-PA6} and adopt their $\unc{\bar{g}}$ estimate for it.
  \item We also have no measurement for \mbox{f220-PA4} and attempt no guess.
\end{itemize}
\vspace{-20pt}
\section[]{List of Sources and Variability Properties}\label{app:list}

Table~\ref{tab:agn_table} lists the sources in our sample together with variability measurements of their light curves. The source-type labels distinguish objects cross-matched with the \BZCAT\ catalogue from other radio-selected sources and the two identified planetary nebulae. Absence from \BZCAT does not, by itself, establish a non-blazar classification.

The sources without a \BZCAT counterpart include several types of objects, such as the nearby radio galaxies NGC~1218 (\mbox{ACT-S~J1243.9+1622}) and M87 (\mbox{ACT-S~J1230.8+1223}) and the broad-line radio galaxy Pictor~A (\mbox{ACT-S~J0519.7$-$4546}; \citealt{Fukazawa2015,Hardcastle2016}). 
Other notable sources are the lobe-dominated quasar 3C~275.1 (\mbox{ACT-S~J1243.9+1622}) and the FR~II broad-line radio galaxy 3C~287.1 (\mbox{ACT-S~J1332.8+0200}; \citealt{Reddy2023}). The sample also contains the young radio source 4C~+12.50 (\mbox{ACT-S~J1347.5+1217}), hosted by an ultraluminous infrared galaxy with ionised-gas outflows \citep{Holt2011}, and the compact steep-spectrum quasar 3C~138 (\mbox{ACT-S~J0521.1+1638}; \citealt{Shen2005}). Optical spectroscopy of PMN~J0710$-$3850 (\mbox{ACT-S~J0710.7$-$3850}) indicates a LINER/Seyfert-1-like spectrum \citep{Nkundabakura2012}.

Some sources without a \BZCAT match have published blazar classifications: 4C~+14.06 (\mbox{ACT-S~J0129.9+1446}) and PMN~J0634$-$2335 (\mbox{ACT-S~J0634.9$-$2335}) are identified as FSRQ \citep{SMMAN2026,Foschini2022}, while PKS~2346$-$498 (\mbox{ACT-S~J2349.4$-$4932}) has a galaxy-dominated blazar (BZG) classification and a spectroscopic redshift of $z=0.163$ \citep{GarciaPerez2023}.
The generic label `AGN' therefore does not exclude a blazar interpretation and is retained where a more specific classification is unavailable or where the table follows the catalogue-based convention. Finally, IC~418 (\mbox{ACT-S~J0527.4$-$1241}) and NGC~6572 (\mbox{ACT-S~J1812.1+0651}) are Galactic planetary nebulae rather than AGN \citep{Casassus2007}.

\begin{table*}[p]
  \caption{List of AGN with their Variability Properties}
  {\tablefont\footnotesize  \begin{tabular}{cc|cc|ccc|ccc}
  \toprule
  Name & Alt. Name & Obj. Type$^{\rm a}$ & Class$^{\rm b}$ & \multicolumn{3}{c|}{$V_{\mathrm{rms}}$} & \multicolumn{3}{c}{SF Slope $a$ (day$^{-1}$)} \\
  & & & & f090 & f150 & f220 & f090 & f150 & f220 \\
\hline
  ACT-S~J0006.2$-$0623 & PKS~0003$-$066              & blazar & BL Lac    &   0.24 &   0.35 &   0.22 &   0.34 &   0.26 &   0.23 \\
  ACT-S~J0010.5$+$1724 & 4C~+17.04                   & blazar & FSRQ      &   0.21 &   0.29 &   0.24 &   0.26 &   0.20 &   0.13 \\
  ACT-S~J0030.2$-$4224 & PKS~0027$-$426              & blazar & FSRQ      &   0.37 &   0.32 &   0.47 &   0.27 &   0.23 &   0.15 \\
  ACT-S~J0038.2$-$2459 & PKS~0035$-$252              & blazar & FSRQ      &   0.21 &   0.29 &   0.22 &   0.51 &   0.48 &   0.29 \\
  ACT-S~J0049.9$-$5738 & PKS~0047$-$579              & blazar & FSRQ      &   0.19 &   0.22 &   0.24 &   0.31 &   0.32 &   0.19 \\
  ACT-S~J0051.1$-$0650 & PKS~0048$-$071              & blazar & FSRQ      &   0.18 &   0.17 &   0.20 &   0.26 &   0.12 &   0.49 \\
  ACT-S~J0051.1$-$4226 & PKS~0048$-$427              & blazar & FSRQ      &   0.22 &   0.30 &   0.17 &   0.46 &   0.27 &   0.14 \\
  ACT-S~J0058.7$-$5659 & PKS~0056$-$572              & blazar & unknown   &   0.14 &   0.18 &   0.15 &   0.46 &   0.35 &   0.14 \\
  ACT-S~J0106.7$-$4034 & PKS~0104$-$408              & blazar & FSRQ      &   0.15 &   0.14 &   0.12 &   0.39 &   0.35 &   0.13 \\
  ACT-S~J0108.6$+$0134 & 4C~+01.02                   & blazar & FSRQ      &   0.27 &   0.26 &   0.35 &   0.40 &   0.39 &   0.50 \\
  ACT-S~J0116.2$-$1136 & PKS~0113$-$118              & blazar & FSRQ      &  0.096 &   0.11 &   0.14 &   0.25 &   0.22 &   0.30 \\
  ACT-S~J0118.9$-$2141 & PKS~0116$-$219              & blazar & FSRQ      &   0.51 &   0.56 &   0.59 &   0.39 &   0.40 &   0.17 \\
  ACT-S~J0120.5$-$2701 & PKS~0118$-$272              & blazar & BL Lac    &   0.14 &   0.14 &   0.19 &   0.26 &   0.13 &   0.17 \\
  ACT-S~J0121.6$+$1149 & PKS~0119+11                 & blazar & FSRQ      &  0.085 &  0.094 &   0.17 &   0.23 &   0.18 &   0.26 \\
  ACT-S~J0121.9$+$0422 & PKS~0119+041                & blazar & FSRQ      &   0.19 &   0.23 &   0.25 &   0.29 &   0.30 &   0.15 \\
  ACT-S~J0125.4$-$0005 & PKS~0122$-$00               & blazar & FSRQ      &   0.22 &   0.17 &   0.40 &   0.17 &   0.10 &   0.13 \\
  ACT-S~J0129.9$+$1446 & 4C~+14.06                   & AGN & ---       &   0.18 &   0.20 &   0.25 &   0.14 &   0.15 &   0.10 \\
  ACT-S~J0132.7$-$1654 & PKS~0130$-$17               & blazar & FSRQ      &   0.26 &   0.28 &   0.29 &   0.34 &   0.30 &   0.30 \\
  ACT-S~J0133.0$-$5200 & PKS~0131$-$522              & blazar & unknown   &  0.096 &   0.12 &   0.12 &   0.40 &   0.40 &   0.20 \\
  ACT-S~J0137.6$-$2430 & PKS~0135$-$247              & blazar & FSRQ      &   0.45 &   0.45 &   0.57 &   0.49 &   0.37 &   0.26 \\
  ACT-S~J0141.4$-$0928 & PKS~0139$-$09               & blazar & BL Lac    &   0.45 &   0.36 &   0.31 &   0.27 &   0.31 &   0.23 \\
  ACT-S~J0145.0$-$2733 & PKS~0142$-$278              & blazar & FSRQ      &   0.30 &   0.36 &   0.37 &   0.61 &   0.53 &   0.24 \\
  ACT-S~J0153.1$-$3310 & PKS~0150$-$334              & blazar & FSRQ      &   0.22 &   0.25 &   0.41 &   0.30 &   0.24 &   0.11 \\
  ACT-S~J0204.8$+$1514 & 4C~+15.05                   & blazar & unknown   &   0.14 &   0.16 &   0.25 &   0.21 &   0.19 &   0.35 \\
  ACT-S~J0204.9$-$1701 & PKS~0202$-$17               & blazar & FSRQ      &   0.24 &   0.25 &   0.32 &   0.71 &   0.59 &   0.31 \\
  ACT-S~J0210.7$-$5100 & PKS~0208$-$512              & blazar & unknown   &   0.34 &   0.36 &   0.45 &   0.59 &   0.58 &   0.48 \\
  ACT-S~J0211.2$+$1051 & 5BZB~J0211+1051             & blazar & BL Lac    &   0.40 &   0.38 &   0.48 &   0.61 &   0.53 &   0.21 \\
  ACT-S~J0217.2$+$0837 & 5BZB~J0217+0837             & blazar & BL Lac    &   0.29 &   0.30 &   0.31 &   0.50 &   0.41 &   0.24 \\
  ACT-S~J0217.7$+$0144 & PKS~0215+015                & blazar & FSRQ      &   0.37 &   0.31 &   0.38 &   0.58 &   0.55 &   0.42 \\
  ACT-S~J0224.4$+$0659 & 4C~+06.11                   & blazar & FSRQ      &   0.27 &   0.34 &   0.27 &   0.45 &   0.44 &   0.30 \\
  ACT-S~J0231.7$+$1322 & 4C~+13.14                   & blazar & FSRQ      &   0.15 &   0.31 &   0.22 &   0.33 &   0.30 &   0.22 \\
  ACT-S~J0238.6$+$1636 & PKS~0235+164                & blazar & BL Lac    &   0.38 &   0.41 &   0.42 &   0.43 &   0.53 &   0.22 \\
  ACT-S~J0241.0$-$0815 & NGC~1052                    & blazar & unknown   &   0.24 &   0.23 &   0.27 &   0.20 &   0.17 &   0.15 \\
  ACT-S~J0246.0$-$4651 & PKS~0244$-$470              & blazar & FSRQ      &   0.37 &   0.44 &   0.50 &   0.53 &   0.44 &   0.25 \\
  ACT-S~J0253.4$-$5441 & PKS~0252$-$549              & blazar & FSRQ      &   0.15 &   0.20 &   0.21 &   0.43 &   0.34 &   0.29 \\
  ACT-S~J0259.4$+$0747 & PKS~0256+075                & blazar & FSRQ      &   0.23 &   0.24 &   0.24 &   0.65 &   0.55 &   0.21 \\
  ACT-S~J0308.4$+$0406 & NGC~1218~(3C~78)            & AGN & ---       &  0.074 &  0.100 &  0.089 &   0.12 &   0.10 &   0.11 \\
  ACT-S~J0309.0$+$1029 & PKS~0306+102                & blazar & FSRQ      &  0.093 &  0.098 &   0.11 &   0.36 &   0.43 &   0.22 \\
  ACT-S~J0309.9$-$6058 & PKS~0308$-$611              & blazar & FSRQ      &  0.081 &   0.12 &   0.23 &   0.47 &   0.42 &   0.22 \\
  ACT-S~J0334.2$-$4008 & PKS~0332$-$403              & blazar & BL Lac    &   0.61 &   0.59 &   0.64 &   0.64 &   0.51 &   0.29 \\
  ACT-S~J0339.5$-$0146 & PKS~0336$-$01               & blazar & FSRQ      &   0.42 &   0.43 &   0.39 &   0.39 &   0.52 &   0.20 \\
  ACT-S~J0348.6$-$1610 & PKS~0346$-$163              & blazar & BL Lac    &  0.098 &   0.12 &   0.15 &   0.13 &   0.12 &   0.16 \\
  ACT-S~J0348.6$-$2749 & PKS~0346$-$27               & blazar & FSRQ      &   0.27 &   0.37 &   0.28 &   0.66 &   0.60 &   0.42 \\
  ACT-S~J0403.9$-$3605 & PKS~0402$-$362              & blazar & FSRQ      &   0.45 &   0.48 &   0.55 &   0.68 &   0.67 &   0.40 \\
  ACT-S~J0405.5$-$1308 & PKS~0403$-$13               & blazar & FSRQ      &   0.14 &   0.12 &   0.28 &   0.18 &   0.14 &   0.50 \\
  ACT-S~J0406.9$-$3826 & PKS~0405$-$385              & blazar & unknown   &   0.20 &   0.24 &   0.27 &   0.58 &   0.58 &   0.14
  \botrule
\end{tabular}
}
  \begin{tabnote}
    \noindent $^{\rm a}$If the source is cross-matched with the \BZCAT catalogue the type is `blazar', otherwise it is labelled `AGN' or planetary `nebula'. Note that the `AGN' label does not preclude objects from being blazars that are omitted from \BZCAT: see Appendix~\ref{app:list}. \\
    \noindent $^{\rm b}$Classification of blazar type, for objects cross-matched to the \BZCAT catalogue; see Table~\ref{tab:source_classification} for meaning of the classification abbreviations.
  \end{tabnote}
  \label{tab:agn_table}
\end{table*}
\addtocounter{table}{-1}
\begin{table*}[p]
  \caption{\textit{Continued.}}
  {\tablefont\footnotesize  \begin{tabular}{cc|cc|ccc|ccc}
  \toprule
  Name & Alt. Name & Obj. Type & Class & \multicolumn{3}{c|}{$V_{\mathrm{rms}}$} & \multicolumn{3}{c}{SF Slope $a$ (day$^{-1}$)} \\
  & & & & f090 & f150 & f220 & f090 & f150 & f220 \\
\hline
  ACT-S~J0407.4$+$0742 & 5BZB~J0407+0742             & blazar & BL Lac    &   0.29 &   0.35 &   0.24 &   0.37 &   0.32 &   0.21 \\
  ACT-S~J0407.8$-$1211 & PKS~0405$-$12               & blazar & unknown   &   0.15 &   0.18 &   0.14 &   0.22 &   0.31 &   0.39 \\
  ACT-S~J0416.0$-$2056 & PKS~0413$-$21               & blazar & unknown   &   0.13 &   0.17 &   0.20 &   0.19 &   0.19 &   0.10 \\
  ACT-S~J0423.2$-$0120 & PKS~0420$-$01               & blazar & FSRQ      &   0.66 &   0.70 &   0.60 &   0.56 &   0.42 &   0.38 \\
  ACT-S~J0424.6$-$3756 & PKS~0422$-$380              & blazar & FSRQ      &  0.087 &   0.12 &   0.13 &   0.34 &   0.29 &   0.21 \\
  ACT-S~J0426.6$+$0518 & PKS~0423+051                & blazar & FSRQ      &   0.48 &   0.52 &   0.62 &   0.34 &   0.37 &   0.15 \\
  ACT-S~J0428.6$-$3756 & PKS~0426$-$380              & blazar & BL Lac    &   0.28 &   0.31 &   0.26 &   0.62 &   0.52 &   0.27 \\
  ACT-S~J0433.1$+$0521 & 3C~120                      & blazar & unknown   &   0.28 &   0.28 &   0.32 &   0.70 &   0.64 &   0.44 \\
  ACT-S~J0433.5$-$6030 & PKS~0432$-$606              & blazar & FSRQ      &   0.31 &   0.41 &   0.47 &   0.54 &   0.33 &   0.17 \\
  ACT-S~J0440.2$-$4333 & PKS~0438$-$43               & blazar & FSRQ      &   0.27 &   0.44 &   0.29 &   0.47 &   0.47 &   0.22 \\
  ACT-S~J0442.6$-$0017 & PKS~0440$-$00               & blazar & FSRQ      &   0.43 &   0.52 &   0.65 &   0.61 &   0.52 &   0.33 \\
  ACT-S~J0453.2$-$2807 & PKS~0451$-$28               & blazar & FSRQ      &   0.23 &   0.24 &   0.31 &   0.40 &   0.37 &   0.26 \\
  ACT-S~J0455.8$-$4615 & PKS~0454$-$46               & blazar & FSRQ      &   0.18 &   0.23 &   0.22 &   0.40 &   0.30 &   0.22 \\
  ACT-S~J0457.0$-$2324 & PKS~0454$-$234              & blazar & FSRQ      &   0.32 &   0.33 &   0.35 &   0.52 &   0.40 &   0.23 \\
  ACT-S~J0501.2$-$0159 & 4C~$-$02.19                 & blazar & FSRQ      &   0.29 &   0.31 &   0.37 &   0.38 &   0.49 &   0.46 \\
  ACT-S~J0505.3$+$0459 & PKS~0502+049                & blazar & FSRQ      &   0.28 &   0.36 &   0.31 &   0.47 &   0.49 &   0.18 \\
  ACT-S~J0509.4$+$0541 & 5BZB~J0509+0541             & blazar & BL Lac    &   0.48 &   0.52 &   0.47 &   0.81 &   0.81 &   0.24 \\
  ACT-S~J0510.0$+$1800 & PKS~0507+17                 & blazar & FSRQ      &   0.22 &   0.24 &   0.27 &   0.38 &   0.37 &   0.38 \\
  ACT-S~J0515.7$-$4556 & PKS~0514$-$459              & blazar & FSRQ      &   0.39 &   0.44 &   0.46 &   0.69 &   0.76 &   0.23 \\
  ACT-S~J0519.7$-$4546 & Pictor~A                    & AGN & ---       &   0.17 &   0.17 &   0.18 &   0.27 &   0.36 &   0.24 \\
  ACT-S~J0522.9$-$3627 & PKS~0521$-$36               & blazar & unknown   &   0.19 &   0.21 &   0.23 &   0.71 &   0.54 &   0.40 \\
  ACT-S~J0525.1$-$2338 & 5BZQ~J0525$-$2338           & blazar & FSRQ      &   0.12 &   0.15 &   0.20 &   0.28 &   0.20 &   0.15 \\
  ACT-S~J0526.2$-$4830 & PKS~0524$-$485              & blazar & FSRQ      &   0.48 &   0.52 &   0.55 &   0.56 &   0.54 &   0.34 \\
  ACT-S~J0527.4$-$1241 & IC~418                      & nebula & ---       &  0.026 &    0.0 &  0.078 &   0.15 &   0.19 &   0.14 \\
  ACT-S~J0527.5$+$0331 & PKS~B0524+034               & blazar & BL Lac    &   0.29 &   0.26 &   0.23 &   0.61 &   0.32 &   0.13 \\
  ACT-S~J0530.9$+$1331 & PKS~0528+134                & blazar & FSRQ      &   0.28 &   0.34 &   0.35 &   0.39 &   0.48 &   0.35 \\
  ACT-S~J0532.6$+$0732 & 5BZQ~J0532+0732             & blazar & FSRQ      &   0.24 &   0.28 &   0.26 &   0.44 &   0.47 &   0.35 \\
  ACT-S~J0538.8$-$4405 & PKS~0537$-$441              & blazar & BL Lac    &   0.59 &   0.60 &   0.73 &   0.46 &   0.45 &   0.24 \\
  ACT-S~J0539.9$-$2839 & PKS~0537$-$286              & blazar & FSRQ      &   0.31 &   0.41 &   0.38 &   0.52 &   0.34 &   0.20 \\
  ACT-S~J0550.1$-$5732 & PKS~0549$-$575              & blazar & FSRQ      &   0.15 &   0.17 &   0.24 &   0.34 &   0.11 &   0.14 \\
  ACT-S~J0552.8$+$0313 & PKS~0550+032                & AGN & ---       &   0.15 &   0.16 &   0.19 &   0.24 &   0.13 &   0.22 \\
  ACT-S~J0604.4$-$4225 & PKS~0602$-$424              & blazar & FSRQ      &   0.43 &   0.44 &   0.45 &   0.52 &   0.36 &   0.19 \\
  ACT-S~J0607.9$-$0834 & PKS~0605$-$08               & blazar & FSRQ      &   0.23 &   0.24 &   0.32 &   0.30 &   0.23 &   0.30 \\
  ACT-S~J0608.9$-$2220 & PKS~0606$-$223              & blazar & FSRQ      &   0.15 &   0.23 &   0.25 &   0.28 &   0.14 &   0.20 \\
  ACT-S~J0609.6$-$1541 & PKS~0607$-$15               & blazar & FSRQ      &   0.26 &   0.27 &   0.31 &   0.46 &   0.36 &  0.060 \\
  ACT-S~J0629.3$-$1959 & PKS~0627$-$199              & blazar & BL Lac    &   0.17 &   0.21 &   0.13 &   0.37 &   0.30 &   0.27 \\
  ACT-S~J0634.9$-$2335 & PMN~J0634$-$2335            & AGN & ---       &   0.15 &   0.16 &   0.22 &   0.30 &   0.18 &   0.27 \\
  ACT-S~J0648.2$-$3044 & PKS~0646$-$306              & blazar & FSRQ      &   0.44 &   0.45 &   0.50 &   0.55 &   0.58 &   0.20 \\
  ACT-S~J0648.4$-$1744 & 5BZQ~J0648$-$1744           & blazar & FSRQ      &   0.18 &   0.21 &   0.24 &   0.87 &   0.85 &   0.93 \\
  ACT-S~J0650.4$-$1637 & PKS~0648$-$16               & AGN & ---       &   0.28 &   0.40 &   0.27 &   0.25 &   0.19 &   0.54 \\
  ACT-S~J0701.5$-$4634 & PKS~0700$-$465              & blazar & FSRQ      &   0.35 &   0.35 &   0.32 &   0.37 &   0.37 &   0.34 \\
  ACT-S~J0702.7$-$1951 & 5BZB~J0702$-$1951           & blazar & BL Lac    &   0.12 &   0.11 &   0.13 &   0.23 &   0.58 &   0.18 \\
  ACT-S~J0710.7$-$3850 & PMN~J0710$-$3850            & AGN & ---       &   0.32 &   0.33 &   0.35 &   0.53 &   0.56 &   0.30 \\
  ACT-S~J0725.2$+$1425 & 4C~+14.23                   & blazar & FSRQ      &   0.19 &   0.24 &   0.21 &   0.53 &   0.31 &   0.14 \\
  ACT-S~J0725.8$-$0054 & PKS~0723$-$008              & blazar & unknown   &   0.21 &   0.22 &   0.21 &   0.51 &   0.52 &   0.22 \\
  ACT-S~J0739.3$+$0137 & PKS~0736+01                 & blazar & FSRQ      &   0.45 &   0.47 &   0.55 &   0.62 &   0.63 &   0.46
  \botrule
\end{tabular}
}
\end{table*}
\addtocounter{table}{-1}
\begin{table*}[p]
  \caption{\textit{Continued.}}
  {\tablefont\footnotesize  \begin{tabular}{cc|cc|ccc|ccc}
  \toprule
  Name & Alt. Name & Obj. Type & Class & \multicolumn{3}{c|}{$V_{\mathrm{rms}}$} & \multicolumn{3}{c}{SF Slope $a$ (day$^{-1}$)} \\
  & & & & f090 & f150 & f220 & f090 & f150 & f220 \\
\hline
  ACT-S~J0750.8$+$1231 & PKS~0748+126                & blazar & FSRQ      &   0.16 &   0.18 &   0.21 &   0.22 &   0.18 &   0.35 \\
  ACT-S~J0757.1$+$0956 & PKS~0754+100                & blazar & BL Lac    &   0.15 &   0.14 &   0.13 &   0.30 &   0.21 &   0.15 \\
  ACT-S~J0811.4$+$0146 & PKS~0808+019                & blazar & BL Lac    &   0.39 &   0.42 &   0.40 &   0.41 &   0.27 &   0.19 \\
  ACT-S~J0825.8$+$0309 & PKS~0823+033                & blazar & BL Lac    &   0.29 &   0.29 &   0.30 &   0.39 &   0.37 &   0.19 \\
  ACT-S~J0831.8$+$0429 & PKS~0829+046                & blazar & BL Lac    &   0.38 &   0.40 &   0.36 &   0.58 &   0.52 &   0.37 \\
  ACT-S~J0839.8$+$0104 & PKS~0837+012                & blazar & FSRQ      &   0.24 &   0.26 &   0.21 &   0.35 &   0.29 &   0.14 \\
  ACT-S~J0840.7$+$1312 & 3C~207                      & blazar & unknown   &   0.10 &   0.12 &   0.12 &   0.10 &   0.21 &  0.080 \\
  ACT-S~J0854.8$+$2006 & OJ~287                      & blazar & BL Lac    &   0.18 &   0.20 &   0.15 &   0.47 &   0.43 &   0.25 \\
  ACT-S~J0909.1$+$0121 & 4C~+01.24                   & blazar & FSRQ      &   0.21 &   0.29 &   0.19 &   0.31 &   0.26 &   0.11 \\
  ACT-S~J1025.9$+$1253 & 5BZQ~J1025+1253             & blazar & FSRQ      &   0.40 &   0.51 &   0.41 &   0.29 &   0.26 &   0.23 \\
  ACT-S~J1028.5$-$0237 & 5BZQ~J1028$-$0236           & blazar & FSRQ      &   0.39 &   0.39 &   0.42 &   0.49 &   0.38 &   0.27 \\
  ACT-S~J1038.7$+$0512 & PKS~1036+054                & blazar & FSRQ      &   0.22 &   0.28 &   0.19 &   0.26 &   0.28 &   0.10 \\
  ACT-S~J1041.2$+$0610 & 4C~+06.41                   & blazar & FSRQ      &   0.29 &   0.33 &   0.44 &   0.22 &   0.26 &   0.16 \\
  ACT-S~J1045.2$+$1735 & TXS~1042+178                & AGN & ---       &   0.14 &   0.13 &   0.12 &   0.12 &   0.32 &   0.18 \\
  ACT-S~J1058.4$+$0133 & 4C~+01.28                   & blazar & unknown   &   0.28 &   0.30 &   0.25 &   0.30 &   0.37 &   0.23 \\
  ACT-S~J1118.9$+$1234 & 4C~+12.39                   & blazar & FSRQ      &   0.12 &   0.13 &   0.12 &   0.13 &   0.12 &   0.35 \\
  ACT-S~J1207.6$-$0106 & PKS~1205$-$008              & blazar & FSRQ      &   0.24 &   0.26 &   0.25 &   0.31 &   0.33 &   0.19 \\
  ACT-S~J1217.9$-$0029 & PKS~1215$-$002              & blazar & BL Lac    &   0.21 &   0.25 &   0.18 &   0.19 &   0.19 &   0.11 \\
  ACT-S~J1222.3$+$0413 & 4C~+04.42                   & blazar & FSRQ      &   0.38 &   0.41 &   0.47 &   0.59 &   0.50 &   0.41 \\
  ACT-S~J1224.8$+$0330 & 4C~+03.23                   & blazar & FSRQ      &   0.31 &   0.44 &   0.24 &   0.36 &   0.27 &   0.18 \\
  ACT-S~J1224.9$+$2122 & 4C~+21.35                   & blazar & FSRQ      &   0.31 &   0.43 &   0.41 &   0.29 &   0.12 &   0.27 \\
  ACT-S~J1229.1$+$0203 & 3C~273                      & blazar & FSRQ      &   0.20 &   0.27 &   0.24 &   0.35 &   0.26 &   0.39 \\
  ACT-S~J1230.8$+$1223 & M87                         & AGN & ---       &  0.058 &  0.051 &  0.032 &   0.20 &   0.20 &   0.16 \\
  ACT-S~J1239.4$+$0730 & PKS~1236+077                & blazar & unknown   &   0.24 &   0.32 &   0.20 &   0.14 &   0.17 &  0.050 \\
  ACT-S~J1239.5$+$0443 & 5BZQ~J1239+0443             & blazar & FSRQ      &   0.31 &   0.34 &   0.36 &   0.35 &   0.28 &   0.21 \\
  ACT-S~J1243.9$+$1622 & 3C~275.1                    & AGN & ---       &   0.20 &   0.26 &   0.22 &   0.18 &   0.24 &   0.10 \\
  ACT-S~J1332.8$+$0200 & 3C~287.1                    & AGN & ---       &   0.15 &   0.20 &   0.18 &   0.21 &   0.23 &   0.20 \\
  ACT-S~J1347.5$+$1217 & 4C~+12.50                   & AGN & ---       &  0.084 &   0.10 &   0.45 &   0.14 &   0.14 &   0.14 \\
  ACT-S~J1357.0$+$1919 & 4C~+19.44                   & blazar & FSRQ      &   0.29 &   0.30 &   0.49 &   0.21 &   0.13 &   0.23 \\
  ACT-S~J1415.9$+$1320 & PKS~1413+135                & blazar & unknown   &   0.32 &   0.41 &   0.33 &   0.58 &   0.60 &   0.25 \\
  ACT-S~J1446.5$+$1721 & BZQ~J1446+1721              & blazar & FSRQ      &   0.38 &   0.39 &   0.56 &   0.25 &   0.19 &   0.18 \\
  ACT-S~J1504.4$+$1029 & PKS~1502+106                & blazar & FSRQ      &   0.60 &   0.62 &   0.72 &   0.77 &   0.41 &   0.37 \\
  ACT-S~J1516.6$+$0014 & 4C~+00.56                   & blazar & BL Lac GD &  0.092 &   0.13 &   0.16 &   0.25 &   0.18 &   0.16 \\
  ACT-S~J1549.4$+$0237 & PKS~1546+027                & blazar & FSRQ      &   0.13 &   0.17 &   0.17 &   0.26 &   0.31 &   0.28 \\
  ACT-S~J1550.5$+$0527 & 4C~+05.64                   & blazar & FSRQ      &   0.18 &   0.17 &   0.20 &   0.14 &   0.23 &   0.12 \\
  ACT-S~J1608.7$+$1029 & 4C~+10.45                   & blazar & FSRQ      &   0.33 &   0.35 &   0.41 &   0.36 &   0.28 &   0.26 \\
  ACT-S~J1658.1$+$0741 & PKS~1655+077                & blazar & FSRQ      &   0.17 &   0.19 &   0.20 &   0.31 &   0.22 &   0.23 \\
  ACT-S~J1719.2$+$1745 & PKS~1717+177                & blazar & BL Lac    &  0.087 &   0.13 &   0.15 &   0.22 &   0.19 &   0.20 \\
  ACT-S~J1728.4$+$0427 & PKS~1725+044                & blazar & FSRQ      &   0.27 &   0.26 &   0.26 &   0.43 &   0.36 &   0.24 \\
  ACT-S~J1743.9$-$0349 & PKS~1741$-$03               & blazar & FSRQ      &   0.21 &   0.29 &   0.38 &   0.56 &   0.51 &    0.0 \\
  ACT-S~J1751.5$+$0939 & 4C~+09.57                   & blazar & BL Lac    &   0.27 &   0.26 &   0.26 &   0.54 &   0.47 &   0.39 \\
  ACT-S~J1802.7$-$3940 & 5BZQ~J1802$-$3940           & blazar & FSRQ      &   0.22 &   0.25 &   0.29 &   0.61 &   0.33 &   0.38 \\
  ACT-S~J1809.9$-$4552 & PKS~1806$-$458              & blazar & unknown   &   0.24 &   0.29 &   0.34 &   0.59 &   0.47 &   0.51 \\
  ACT-S~J1812.1$+$0651 & NGC~6572                    & nebula & ---       &  0.036 &  0.045 &  0.030 &   0.20 &   0.25 &   0.67 \\
  ACT-S~J1822.1$+$1600 & TXS~1819+159                & AGN & ---       &   0.32 &   0.30 &   0.37 &   0.16 &   0.18 &   0.30
  \botrule
\end{tabular}
}
\end{table*}
\addtocounter{table}{-1}
\begin{table*}[p]
  \caption{\textit{Continued.}}
  {\tablefont\footnotesize  \begin{tabular}{cc|cc|ccc|ccc}
  \toprule
  Name & Alt. Name & Obj. Type & Class & \multicolumn{3}{c|}{$V_{\mathrm{rms}}$} & \multicolumn{3}{c}{SF Slope $a$ (day$^{-1}$)} \\
  & & & & f090 & f150 & f220 & f090 & f150 & f220 \\
\hline
  ACT-S~J1829.2$-$5813 & PKS~1824$-$582              & blazar & FSRQ      &   0.35 &   0.33 &   0.35 &   0.67 &   0.64 &   0.24 \\
  ACT-S~J1833.6$-$2103 & PKS~1830$-$21               & blazar & FSRQ      &   0.50 &   0.56 &   0.56 &   0.16 &   0.36 &   0.37 \\
  ACT-S~J1911.1$-$2006 & PKS~B1908$-$201             & blazar & FSRQ      &   0.18 &   0.20 &   0.23 &   0.40 &   0.43 &   0.17 \\
  ACT-S~J1924.8$-$2914 & PKS~B1921$-$293             & blazar & FSRQ      &   0.15 &   0.12 &   0.14 &   0.37 &   0.33 &   0.23 \\
  ACT-S~J1937.2$-$3958 & PKS~1933$-$400              & blazar & unknown   &   0.33 &   0.32 &   0.38 &   0.55 &   0.38 &   0.26 \\
  ACT-S~J1939.4$-$1525 & PKS~1936$-$15               & blazar & FSRQ      &  0.096 &   0.11 &   0.20 &   0.17 &   0.20 &   0.14 \\
  ACT-S~J1951.7$-$0509 & BZQ~J1951$-$0509            & blazar & FSRQ      &   0.28 &   0.29 &   0.32 &   0.34 &   0.28 &   0.12 \\
  ACT-S~J1957.9$-$3845 & PKS~1954$-$388              & blazar & FSRQ      &   0.51 &   0.53 &   0.66 &   0.56 &   0.44 &    1.1 \\
  ACT-S~J2000.7$-$1325 & 5BZQ~J2000$-$1325           & blazar & FSRQ      &   0.14 &   0.14 &   0.11 &   0.30 &   0.27 &   0.41 \\
  ACT-S~J2000.9$-$1748 & PKS~1958$-$179              & blazar & FSRQ      &   0.29 &   0.31 &   0.32 &   0.58 &   0.58 &   0.40 \\
  ACT-S~J2002.6$+$1501 & TXS~2000+148                & AGN & ---       &   0.20 &   0.23 &   0.30 &   0.27 &   0.23 &   0.19 \\
  ACT-S~J2011.2$-$1546 & PKS~2008$-$159              & blazar & FSRQ      &   0.21 &   0.27 &   0.37 &   0.40 &   0.47 &   0.20 \\
  ACT-S~J2024.5$-$3253 & PKS~2021$-$330              & blazar & FSRQ      &   0.18 &   0.19 &   0.19 &   0.50 &   0.43 &   0.16 \\
  ACT-S~J2025.6$-$0735 & PKS~2023$-$07               & blazar & FSRQ      &   0.27 &   0.34 &   0.32 &   0.60 &   0.58 &   0.26 \\
  ACT-S~J2050.1$+$0407 & PKS~2047+039                & blazar & BL Lac    &   0.12 &   0.14 &   0.17 &   0.26 &   0.24 &   0.16 \\
  ACT-S~J2051.5$+$1743 & PKS~2049+175                & blazar & unknown   &   0.13 &   0.16 &   0.17 &   0.19 &   0.20 &   0.10 \\
  ACT-S~J2056.2$-$4714 & PKS~2052$-$47               & blazar & FSRQ      &   0.37 &   0.43 &   0.52 &   0.62 &   0.51 &   0.50 \\
  ACT-S~J2101.6$+$0341 & PKS~2059+034                & blazar & FSRQ      &   0.12 &   0.18 &   0.14 &   0.58 &   0.37 &   0.25 \\
  ACT-S~J2123.7$+$0535 & PKS~2121+053                & blazar & FSRQ      &   0.17 &   0.18 &   0.20 &   0.48 &   0.33 &   0.22 \\
  ACT-S~J2131.5$-$1207 & PKS~2128$-$12               & blazar & FSRQ      &   0.16 &   0.17 &   0.18 &   0.43 &   0.17 &   0.31 \\
  ACT-S~J2134.1$-$0153 & PKS~2131$-$021              & blazar & BL Lac    &   0.14 &   0.19 &   0.15 &   0.35 &   0.26 &   0.17 \\
  ACT-S~J2136.6$+$0041 & PKS~2134+004                & blazar & FSRQ      &  0.070 &  0.094 &   0.14 &   0.28 &   0.36 &   0.16 \\
  ACT-S~J2139.0$+$1423 & PKS~2136+141                & blazar & FSRQ      &   0.16 &   0.17 &   0.29 &   0.13 &   0.17 &   0.14 \\
  ACT-S~J2146.3$-$1525 & PKS~2143$-$156              & blazar & FSRQ      &   0.28 &   0.30 &   0.39 &   0.49 &   0.41 &   0.32 \\
  ACT-S~J2147.1$+$0929 & PKS~2144+092                & blazar & FSRQ      &   0.37 &   0.42 &   0.44 &   0.57 &   0.48 &   0.25 \\
  ACT-S~J2148.0$+$0657 & 4C~+06.69                   & blazar & FSRQ      &   0.14 &   0.21 &   0.23 &   0.43 &   0.48 &   0.25 \\
  ACT-S~J2151.9$-$3027 & PKS~2149$-$306              & blazar & FSRQ      &   0.28 &   0.34 &   0.38 &   0.50 &   0.66 &   0.29 \\
  ACT-S~J2158.1$-$1501 & PKS~2155$-$152              & blazar & FSRQ      &   0.32 &   0.34 &   0.41 &   0.52 &   0.51 &   0.25 \\
  ACT-S~J2203.4$+$1725 & PKS~2201+171                & blazar & FSRQ      &   0.23 &   0.32 &   0.29 &   0.35 &   0.33 &   0.16 \\
  ACT-S~J2206.1$-$1835 & PKS~2203$-$18               & blazar & FSRQ      &  0.025 &  0.034 &    0.0 &   0.11 &  0.080 &  0.070 \\
  ACT-S~J2207.7$-$5346 & PKS~2204$-$54               & blazar & FSRQ      &   0.20 &   0.25 &   0.24 &   0.40 &   0.28 &   0.17 \\
  ACT-S~J2211.4$-$1328 & PKS~2208$-$137              & blazar & unknown   &   0.39 &   0.43 &   0.53 &   0.76 &   0.80 &   0.62 \\
  ACT-S~J2218.8$-$0335 & 4C~$-$03.79                 & blazar & FSRQ      &   0.40 &   0.41 &   0.50 &   0.38 &   0.30 &   0.19 \\
  ACT-S~J2225.7$-$0457 & 3C~446                      & blazar & FSRQ      &  0.094 &   0.11 &   0.16 &   0.26 &   0.28 &   0.11 \\
  ACT-S~J2229.6$-$0832 & PKS~2227$-$08               & blazar & FSRQ      &   0.27 &   0.32 &   0.32 &   0.63 &   0.54 &   0.34 \\
  ACT-S~J2230.9$-$4416 & PKS~2227$-$445              & blazar & FSRQ      &   0.39 &   0.41 &   0.42 &   0.46 &   0.42 &   0.26 \\
  ACT-S~J2232.6$+$1143 & 4C~+11.69                   & blazar & FSRQ      &   0.41 &   0.47 &   0.52 &   0.47 &   0.38 &   0.38 \\
  ACT-S~J2235.2$-$4835 & PKS~2232$-$488              & blazar & FSRQ      &   0.17 &   0.22 &   0.20 &   0.41 &   0.31 &   0.23 \\
  ACT-S~J2236.5$-$1433 & PKS~2233$-$148              & blazar & BL Lac    &   0.29 &   0.29 &   0.27 &   0.60 &   0.61 &   0.36 \\
  ACT-S~J2246.3$-$1206 & PKS~2243$-$123              & blazar & FSRQ      &   0.23 &   0.26 &   0.28 &   0.31 &   0.36 &   0.18 \\
  ACT-S~J2258.1$-$2758 & PKS~2255$-$282              & blazar & FSRQ      &   0.33 &   0.43 &   0.39 &   0.71 &   0.53 &   0.33 \\
  ACT-S~J2301.1$-$0158 & PKS~B2258$-$022             & blazar & FSRQ      &   0.25 &   0.42 &   0.25 &   0.45 &   0.49 &   0.20 \\
  ACT-S~J2303.0$-$1841 & PKS~2300$-$18               & blazar & unknown   &   0.26 &   0.25 &   0.20 &   0.21 &   0.13 &   0.12 \\
  ACT-S~J2315.7$-$5018 & PKS~2312$-$505              & blazar & BL Lac    &   0.44 &   0.34 &   0.31 &   0.43 &   0.37 &   0.43 \\
  ACT-S~J2320.7$+$0513 & PKS~2318+049                & blazar & FSRQ      &   0.24 &   0.30 &   0.35 &   0.39 &   0.27 &   0.22
  \botrule
\end{tabular}
}
\end{table*}
\addtocounter{table}{-1}
\begin{table*}[p]
  \caption{\textit{Continued.}}
  {\tablefont\footnotesize  \begin{tabular}{cc|cc|ccc|ccc}
  \toprule
  Name & Alt. Name & Obj. Type & Class & \multicolumn{3}{c|}{$V_{\mathrm{rms}}$} & \multicolumn{3}{c}{SF Slope $a$ (day$^{-1}$)} \\
  & & & & f090 & f150 & f220 & f090 & f150 & f220 \\
\hline
  ACT-S~J2323.5$-$0317 & PKS~2320$-$035              & blazar & FSRQ      &   0.30 &   0.26 &   0.39 &   0.42 &   0.30 &   0.27 \\
  ACT-S~J2327.5$+$0940 & PKS~2325+093                & blazar & FSRQ      &   0.35 &   0.35 &   0.37 &   0.70 &   0.67 &   0.39 \\
  ACT-S~J2328.3$-$4035 & PKS~2325$-$408              & blazar & FSRQ      &   0.24 &   0.27 &   0.27 &   0.42 &   0.29 &   0.20 \\
  ACT-S~J2329.2$-$4730 & PKS~2326$-$477              & blazar & FSRQ      &   0.25 &   0.24 &   0.19 &   0.48 &   0.42 &   0.22 \\
  ACT-S~J2330.5$-$3724 & PKS~2327$-$376              & blazar & BL Lac    &   0.28 &   0.25 &   0.20 &   0.37 &   0.35 &   0.25 \\
  ACT-S~J2333.9$-$2343 & PKS~2331$-$240              & blazar & unknown   &   0.19 &   0.22 &   0.23 &   0.60 &   0.40 &   0.19 \\
  ACT-S~J2334.2$+$0736 & 5BZQ~J2334+0736             & blazar & FSRQ      &   0.20 &   0.21 &   0.23 &   0.43 &   0.35 &   0.27 \\
  ACT-S~J2336.5$-$4115 & PKS~2333$-$415              & blazar & FSRQ      &   0.43 &   0.42 &   0.39 &   0.32 &   0.15 &   0.13 \\
  ACT-S~J2345.2$-$1555 & 5BZQ~J2345$-$1555           & blazar & FSRQ      &   0.35 &   0.38 &   0.37 &   0.40 &   0.37 &   0.16 \\
  ACT-S~J2346.6$+$0930 & 4C~+09.74                   & blazar & FSRQ      &   0.28 &   0.31 &   0.34 &   0.20 &   0.14 &   0.27 \\
  ACT-S~J2348.0$-$1631 & PKS~2345$-$16               & blazar & FSRQ      &   0.22 &   0.21 &   0.23 &   0.40 &   0.41 &   0.36 \\
  ACT-S~J2349.3$+$0534 & BZB~J2349+0534              & blazar & FSRQ      &   0.24 &   0.54 &   0.29 &   0.40 &   0.28 &   0.26 \\
  ACT-S~J2357.8$-$5311 & PKS~2355$-$534              & blazar & FSRQ      &   0.14 &   0.17 &   0.17 &   0.36 &   0.33 &   0.17 \\
  ACT-S~J2358.1$-$1020 & PKS~2355$-$106              & blazar & FSRQ      &   0.38 &   0.42 &   0.53 &   0.36 &   0.29 &   0.16 \\
  ACT-S~J1540.8$+$1447 & 4C~+14.60                   & blazar & BL Lac    &   0.42 &   0.34 &   0.42 &   0.30 &   0.22 &   0.31 \\
  ACT-S~J1720.5$-$0058 & 3C~353                      & AGN & ---       &  0.071 &  0.029 &   0.26 &   0.14 &   0.25 &   0.15 \\
  ACT-S~J2223.3$-$3137 & PKS~2220$-$318              & AGN & ---       &   0.33 &   0.30 &   0.30 &   0.34 &   0.19 &   0.25 \\
  ACT-S~J2248.6$-$3235 & PKS~2245$-$328              & blazar & FSRQ      &   0.42 &   0.43 &   0.57 &   0.35 &   0.24 &   0.16 \\
  ACT-S~J2349.4$-$4932 & PKS~2346$-$498              & AGN & ---       &   0.33 &   0.34 &   0.26 &   0.33 &   0.15 &   0.31 \\
  ACT-S~J0012.9$-$3954 & PKS~0010$-$401              & blazar & BL Lac    &   0.40 &   0.39 &    0.0 &   0.16 &   0.18 &   0.25 \\
  ACT-S~J0231.1$-$4746 & 5BZQ~J0231$-$4746           & blazar & FSRQ      &   0.25 &   0.26 &   0.29 &   0.39 &   0.24 &   0.20 \\
  ACT-S~J0521.1$+$1638 & 3C~138                      & AGN & ---       &  0.090 &  0.090 &   0.18 &   0.13 &   0.27 &   0.18 \\
  ACT-S~J0612.4$-$3138 & PKS~0610$-$316              & blazar & FSRQ      &   0.35 &   0.34 &   0.33 &   0.60 &   0.37 &   0.37
  \botrule
\end{tabular}
}
\end{table*}

\end{appendix}

\end{document}